\documentclass[a4paper,11pt]{article}
\usepackage{jheppub}
\usepackage{lineno}
\usepackage{mathrsfs}
\usepackage{amsmath}
\usepackage{amssymb}
\usepackage{graphicx}
\usepackage{booktabs}
\usepackage{multirow}
\usepackage{color}
\usepackage{slashed}
\usepackage{rotating}
\usepackage{pdflscape}
\usepackage{siunitx}
\allowdisplaybreaks
\title{\boldmath Four-body $B$ meson semileptonic decays to $P$-wave light meson pairs in the perturbative QCD approach}
\author[a]{Chao-Qi Zhang,}
\author[b]{Da-Cheng Yan,}
\author[c]{Zhou Rui,}
\author[a]{Zhi-Peng Xing,}
\author[a,1]{Ya Li,\note{Corresponding author.}}
\author[d,2]{Hsiang-nan Li,\note{Corresponding author.}}
\author[a,3]{and Rui-Lin Zhu\note{Corresponding author.}}
\affiliation[a]{Department of Physics and Institute of Theoretical Physics, Nanjing Normal University, Nanjing 210023, Jiangsu, China}
\affiliation[b]{School of Mathematics and Physics, Changzhou University, Changzhou 213164, Jiangsu, China}
\affiliation[c]{Department of Physics, Yantai University, Yantai 264005, China}
\affiliation[d]{Institute of Physics, Academia Sinica, Taipei, Taiwan 115, Republic of China}
\emailAdd{cqzhang@nnu.edu.cn}
\emailAdd{yandac@126.com}
\emailAdd{jindui1127@126.com}
\emailAdd{zpxing@nnu.edu.cn}
\emailAdd{liyakelly@163.com}
\emailAdd{hnli@phys.sinica.edu.tw}
\emailAdd{rlzhu@njnu.edu.cn}
\abstract{We investigate the four-body flavor-changing-neutral-current decays $B\to P_1P_2\ell^+\ell^-$ in the perturbative QCD (PQCD) approach, where the $P$-wave meson pairs $P_1P_2$ denote $\pi\pi$, $K\pi$ and $K\bar{K}$. The $B\to P_1P_2$ form factors associated with the vector, axial-vector, tensor and pseudotensor $b\to q$ transitions, $q=d,s$, are calculated in the region of low dilepton invariant mass squared $q^2$ using two-meson distribution amplitudes that incorporate finite widths of intermediate resonances. A two-variable parametrization in terms of $q^2$ and the meson-pair invariant mass squared $s$ is  fit to the PQCD results, and extrapolated to high $q^2$. The form factors obtained in the entire phase space are then employed to predict differential and integrated branching fractions, lepton-flavor-universality ratios which account for lepton-mass and threshold effects at low $q^2$, direct $CP$ asymmetries and angular observables in different $q^2$ bins. Significant deviations from existent data for some angular observables are noticed. Our predictions can be tested in future measurements at LHCb and Belle II.}
\begin{document}
\maketitle
\flushbottom
\section{Introduction}\label{sec:sec1}
Rare semileptonic $B$ meson decays resulting from the flavor-changing-neutral-current (FCNC) transitions $b\to q\ell^+\ell^-$, with $q=d,s$, are forbidden at tree level in the Standard Model (SM) and arise only through loop-induced processes, such that they are exceptionally sensitive to potential new-physics (NP) effects~\cite{Buchalla:1995vs,Misiak:1999yg}. The SM demands identical electroweak gauge couplings for the three generations of leptons, a property referred to as the lepton flavor universality (LFU). Hence, ratios of branching fractions with muon and electron final states
probe NP unambiguously, since a substantial part of hadronic uncertainties cancels. 
Away from the regions around the photon pole and charmonium resonances, and without enhanced lepton-mass effects, the above ratios in the SM are close to unity after taking into account QED corrections~\cite{Ali:1999mm,Beneke:2001at,Chen:2001ri,Ali:2006ew,Bobeth:2008ij,Altmannshofer:2008dz}. Experimentally, the involved branching fractions are measured over the same interval of the dilepton invariant mass squared $q^2$. Early measurements of $B\to K^{(*)}\ell^+\ell^-$ and related modes motivated extensive studies, because several central values lay below the SM expectations~\cite{LHCb:2014vgu,LHCb:2017avl,LHCb:2019hip,LHCb:2021trn,LHCb:2021lvy,Belle:2016fev,Belle:2019oag}. The later LHCb combinations and the dedicated $B_s^0\to\phi\ell^+\ell^-$ survey are compatible with the SM within uncertainties~\cite{LHCb:2022qnv,LHCb:2024rto}, substantially weakening the earlier signals for NP, and  calling for higher precision. 

Complementary sensitivity to NP is also provided by angular observables in the $b\to q\ell^+\ell^-$ decays. For instance, measurements of the differential branching fractions and angular observables in $B\to K^*(\to K\pi)\mu^+\mu^-$ and $B_s^0\to\phi(\to K^+K^-)\mu^+\mu^-$ have imposed stringent tests of the SM~\cite{LHCb:2014cxe,LHCb:2015wdu,LHCb:2016ykl,LHCb:2021zwz,LHCb:2021xxq,LHCb:2015svh,LHCb:2020lmf,LHCb:2020gog,ATLAS:2018gqc,CMS:2015bcy,CMS:2017rzx}. Measurements were also carried out for the FCNC baryonic channel $\Lambda_b^0\to\Lambda\mu^+\mu^-$~\cite{LHCb:2015tgy}. A notable example of the tensions is the $P_5'$ observable in mesonic channels, for which LHCb reported the first local deviation~\cite{LHCb:2013ghj}. The local deviations of $2.5\sigma$ and $2.9\sigma$ in the $q^2$ intervals $[4.0,6.0]~\mathrm{GeV}^2$ and $[6.0,8.0]~\mathrm{GeV}^2$, respectively, in the later analysis~\cite{LHCb:2020lmf} are lower than $2.8\sigma$ and $3.0\sigma$ in the previous one~\cite{LHCb:2015svh}. Despite the smaller local deviations, the later analysis manifests a slightly increased overall tension with the SM.
 
The vector resonances $V=\rho(770), K^*(892)$ and $\phi(1020)$ are reconstructed from the $\pi\pi$, $K\pi$ and $K\bar{K}$ final states, respectively, in the $B\to V\ell^+\ell^-$ measurements. These channels are thus classified as the four-body decays $B\to P_1P_2\ell^+\ell^-$ depicted in Fig.~\ref{fig:angle}. Their amplitudes depend on both the dilepton invariant mass squared $q^2$ and the meson-pair invariant mass squared $s=(p_1+p_2)^2$. The $s$ dependence is crucial for describing the finite widths of the resonances and the interactions between the two final-state mesons. The conventional formalism treats the processes as $B\to V\ell^+\ell^-\to P_1P_2\ell^+\ell^-$ with the $B\to V$ transition form factors~\cite{Bharucha:2015bzk,Gao:2019lta,Gao:2024vql,Gubernari:2022hxn,Horgan:2013pva} followed by the $V\to P_1P_2$ splitting. This treatment may be an appropriate approximation for a narrow resonance, but does not fully account for the meson-pair invariant-mass distribution. The $B\to P_1P_2$ transition form factors, like $B\to\pi\pi$ and $B\to K\pi$, have been derived using light-cone sum rules~\cite{Cheng:2017smj,Cheng:2017sfk,Cheng:2019hpq,Descotes-Genon:2019bud}. The angular distributions of two-meson final states were investigated in~\cite{Matias:2012xw,Wang:2015paa,Gratrex:2015hna,Alguero:2021yus}. 

We will deduce the $B\to P_1P_2$ transition form factors as functions of $q^2$ and $s$ in the perturbative QCD (PQCD) framework. The PQCD approach based on the $k_\mathrm{T}$ factorization retains transverse momenta of partons in hard kernels. The resultant Sudakov and threshold resummations suppress soft contributions from endpoint regions of parton momentum fractions~\cite{Keum:2000wi,Keum:2000ph,Lu:2000em,Sterman:1986fn,Sterman:1986aj,Li:2001ay}, justifying perturbative evaluations. In the present study the dominant nonperturbative dynamics in a collimated meson pair, including its final-state interactions, is factorized into $s$-dependent timelike form factors~\cite{Grozin:1983tt,Grozin:1986at,Muller:1994ses,Diehl:1998dk,Diehl:2000uv,Polyakov:1998ze,Pire:2002ut} in two-meson distribution amplitudes (DAs), which take into account the finite widths of the intermediate resonances. 
The $B\to P_1P_2$ transition form factors are then formulated as convolutions of hard kernels with the $B$-meson wave function and two-meson DAs. 
Two-meson DAs have been applied to the PQCD analyses of quasi-two-body and four-body hadronic $B$ meson decays~\cite{Wang:2016rlo,Rui:2018hls,Li:2019pzx,Li:2019hnt,Rui:2021kbn,Yan:2023yvx}, and their $P$-wave components were extracted in a global fit recently ~\cite{Yan:2025ocu}. The results pave the way for extending the PQCD formalism to FCNC decays~\cite{Wang:2012ab,Jin:2020jtu} beyond the narrow-width approximation.

This work addresses the form factors involved in the $b\to(d,s)\ell^+\ell^-$ decays for the $P$-wave $\pi\pi$, $K\pi$ and $K\bar{K}$ pairs. We encode their $q^2$ and $s$ dependencies in a two-variable parametrization, and fit it to the PQCD predictions at low $q^2$. The constructed form factors which allow the extrapolation to high $q^2$ are then employed to compute the differential and integrated branching fractions, LFU ratios, direct CP asymmetries and angular observables of the four-body FCNC decays in various $q^2$ bins. It will be shown that most of our predictions agree with  existent data, except those associated with some angular observables, which deserve more thorough investigation.

The remainder of the paper is organized as follows. Section~\ref{sec:sec2} elucidates the theoretical framework based on the $k_\mathrm{T}$ factorization, the definitions of the $B\to P_1P_2$ form factors, and the effective Hamiltonian for the $b\to(d,s)\ell^+\ell^-$ transitions, followed by the expressions for the differential decay rates and angular distributions of the four-body semileptonic decays $B\to P_1P_2\ell^+\ell^-$. Section~\ref{sec:sec3} presents input parameters and numerical outcomes for the form factors, and illustrates their fits and extrapolations in the $q^2$ and $s$ domain. Section~\ref{sec:sec4} applies the constructed form factors to the calculations of the branching fractions and angular observables in $B\to P_1P_2\ell^+\ell^-$,  and discusses their implication. Section~\ref{sec:sec5} summarizes our findings. Appendices collect the light-cone distribution amplitudes, the explicit PQCD factorization formulas, the fitted covariance matrices, plots for the $q^2$ and $s$ dependencies of the form factors, and predictions for the angular observables.
\section{Theoretical framework}\label{sec:sec2}
\subsection{\texorpdfstring{$k_\mathrm{T}$}{kT} factorization}\label{sec:kT}
We work in the $B$-meson rest frame and parametrize the $B$ meson, two-meson pair $P_1P_2$  and lepton pair momenta in the light-cone coordinates as
\begin{align}
    p_B=\frac{m_B}{\sqrt{2}}(1,1,\mathbf{0}_\mathrm{T}),\quad
    p=\frac{m_B}{\sqrt{2}}(f^-,f^+,\mathbf{0}_\mathrm{T}),\quad 
    q=\frac{m_B}{\sqrt{2}}(g^+,g^-,\mathbf{0}_\mathrm{T}),
\end{align}
where $m_B$ is the $B$ meson mass. The kinematic factors $f^{\pm}$ and $g^{\pm}$ are given by
\begin{align}
    f^{\pm}&=\frac{1}{2}\left[1+\eta_1-\eta_2\pm\sqrt{(1-\eta_1+\eta_2)^2-4\eta_2}\right],\notag\\
    g^{\pm}&=\frac{1}{2}\left[1-\eta_1+\eta_2\pm\sqrt{(1-\eta_1+\eta_2)^2-4\eta_2}\right],
\end{align}
with $\eta_i=\omega_i^2/m_B^2$, $\omega_1^2=p^2$  ($\omega_2^2=q^2$) being the invariant mass squared of the meson (lepton) pair. As mentioned before,  transverse momenta of valence quarks are kept in the PQCD approach based on the $k_\mathrm{T}$ factorization. Therefore, we choose the spectator momenta $k_1$ in the $B$ meson and $k_2$ in the meson pair as
\begin{align}
    k_1=\left(x_1p_B^+,0,\mathbf{k}_{1\mathrm{T}}\right),\quad 
    k_2=\left(0,x_2p^-,\mathbf{k}_{2\mathrm{T}}\right),
\end{align}
where $x_i$ and  $\mathbf{k}_{i\mathrm{T}}$ represent the parton longitudinal momentum fractions and transverse momenta, respectively. 
For the meson and lepton pairs, we introduce the longitudinal and transverse polarization vectors
\begin{align}
    \epsilon_p^L=\frac{1}{\sqrt{2\eta_1}}(-f^-,f^+,\mathbf{0}_\mathrm{T}),\quad
    \epsilon_q^L=\frac{1}{\sqrt{2\eta_2}}(g^+,-g^-,\mathbf{0}_\mathrm{T}),\quad
    \epsilon_p^T=\epsilon_{q}^T=(0,0,\mathbf{1}_\mathrm{T}),
\end{align}
which satisfy the normalization conditions $\epsilon_{p}^2=\epsilon_{q}^2=-1$ and the orthogonality $\epsilon_{p}\cdot p=\epsilon_{q}\cdot q=0$.

The individual momenta $p_{1,2}$ in the meson pair and $q_{1,2}$ in the lepton pair are then given by~\cite{Rui:2021kbn}
\begin{align}
    p_1&=\left(\frac{m_B}{\sqrt{2}}\left(1-\zeta_1+\frac{r_{P_1}-r_{P_2}}{2\eta_1}\right)f^-,
    \frac{m_B}{\sqrt{2}}\left(\zeta_1+\frac{r_{P_1}-r_{P_2}}{2\eta_1}\right)f^+,
    -\mathbf{p}_\mathrm{T}\right),\notag\\
    p_2&=\left(\frac{m_B}{\sqrt{2}}\left(\zeta_1-\frac{r_{P_1}-r_{P_2}}{2\eta_1}\right)f^-,
    \frac{m_B}{\sqrt{2}}\left(1-\zeta_1-\frac{r_{P_1}-r_{P_2}}{2\eta_1}\right)f^+,
    \mathbf{p}_\mathrm{T}\right),\notag\\
    q_1&=\left(\frac{m_B}{\sqrt{2}}\left(\zeta_2+\frac{r_{\ell_1}-r_{\ell_2}}{2\eta_2}\right)g^+,
    \frac{m_B}{\sqrt{2}}\left(1-\zeta_2+\frac{r_{\ell_1}-r_{\ell_2}}{2\eta_2}\right)g^-,
    \mathbf{q}_\mathrm{T}\right),\notag\\
    q_2&=\left(\frac{m_B}{\sqrt{2}}\left(1-\zeta_2-\frac{r_{\ell_1}-r_{\ell_2}}{2\eta_2}\right)g^+,
    \frac{m_B}{\sqrt{2}}\left(\zeta_2-\frac{r_{\ell_1}-r_{\ell_2}}{2\eta_2}\right)g^-,
    -\mathbf{q}_\mathrm{T}\right),
\end{align}
with the ratios $r_i\equiv m_i^2/m_B^2$, $i\in\{P_1,P_2,\ell_1,\ell_2\}$, where $m_i$ denotes the mass of the final-state particle $i$. The variable $\zeta_1$ ($\zeta_2$) stands for the longitudinal meson (lepton) momentum fraction up to corrections from the final-state masses,
\begin{align}\label{eq:fspmf}
    \frac{p_{1}^-}{p^-}=\zeta_1+\frac{r_{P_1}-r_{P_2}}{2\eta_1},\quad
    \frac{q_{1}^+}{q^+}=\zeta_2+\frac{r_{\ell_1}-r_{\ell_2}}{2\eta_2}.
\end{align}
The magnitudes of the transverse momenta $\mathbf{p}_\mathrm{T}$ and $\mathbf{q}_\mathrm{T}$,
\begin{align}
    |\mathbf{p}_\mathrm{T}|^2=\omega_1^2[\zeta_1(1-\zeta_1)+\alpha_1],\quad
    |\mathbf{q}_\mathrm{T}|^2=\omega_2^2[\zeta_2(1-\zeta_2)+\alpha_2],
\end{align}
are specified by the on-shell conditions of the final states with the mass-dependent factors 
\begin{align}\label{eq:alphai}
    \alpha_1=\frac{(r_{P_1}-r_{P_2})^2}{4\eta_i^2}-\frac{r_{P_1}+r_{P_2}}{2\eta_1},\quad
    \alpha_2=\frac{(r_{\ell_1}-r_{\ell_2})^2}{4\eta_i^2}-\frac{r_{\ell_1}+r_{\ell_2}}{2\eta_2}.
\end{align}

\begin{figure}[htbp]
    \centering
    \includegraphics[width=0.75\linewidth]{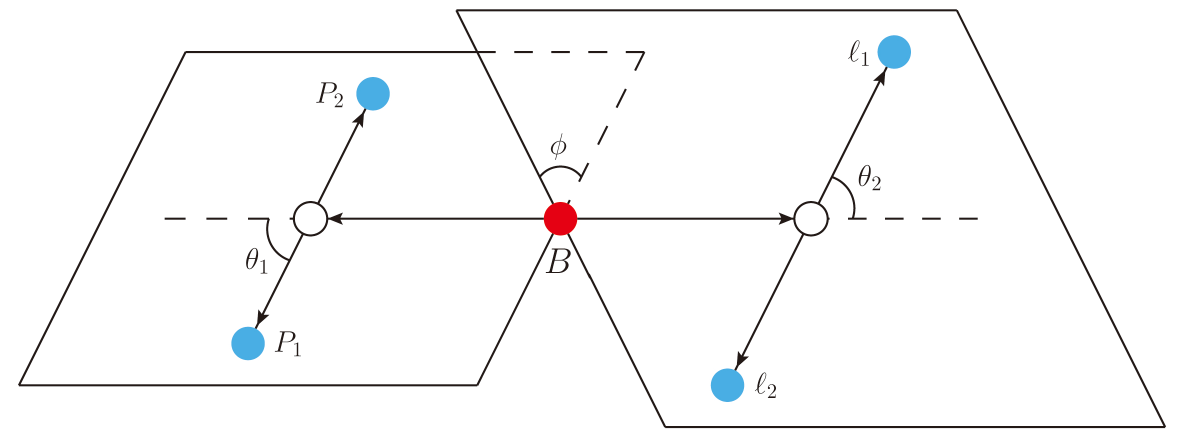}
    \caption{Definitions of the polar angles $\theta_1$ and $\theta_2$ and the azimuthal angle $\phi$ between the two decay planes in the $B\to P_1P_2\ell_1\ell_2$ decay.}
    \label{fig:angle}
\end{figure}

The decay kinematics can be equivalently described by using a set of angular variables: the polar angles $\theta_{1,2}$ defined in the respective rest frames of the meson and lepton pairs, and the azimuthal angle $\phi$ between their decay planes as indicated in Figure~\ref{fig:angle}. The relation between the momentum fractions $\zeta_i$ and the polar angles $\theta_i$,
\begin{align}\label{theta-zeta}
    2\zeta_i-1=\sqrt{1+4\alpha_i}\cos\theta_i,
\end{align}
requires that $\zeta_i$ be bounded by
\begin{align}
    \zeta_i\in\left[\frac{1-\sqrt{1+4\alpha_i}}{2},\frac{1+\sqrt{1+4\alpha_i}}{2}\right].
\end{align}

\begin{figure}[htbp]
    \centering
    \includegraphics[width=0.6\linewidth]{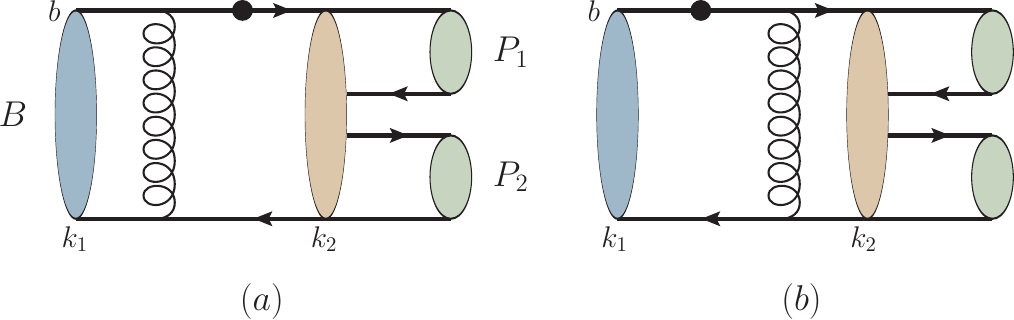}
    \caption{Leading-order Feynman diagrams for the $B\to P_1P_2$ transition. The symbol $\bullet$ marks the weak interaction vertex.}
    \label{fig:feynman}
\end{figure}

The $B \to P_1P_2$ transition amplitude is factorized in the PQCD approach as 
\begin{align}
    \mathcal{A}=\Phi_B\otimes H\otimes\Phi_{P_1P_2}\otimes e^{-S}\otimes S_t,
\end{align}
where the hard kernel $H$ is derived from the Feynman diagrams in Figure~\ref{fig:feynman}, the universal $B$ meson wave function $\Phi_B$ absorbs the soft dynamics in the process, and the two-meson DA $\Phi_{P_1P_2}$ contains both resonant and nonresonant interactions between the two collimated mesons. The expressions of $\Phi_B$ and $\Phi_{P_1P_2}$ can be found in Appendix~\ref{sec:A}. The Sudakov factors $e^{-S}$ and $S_t$ from the $k_\mathrm{T}$ and threshold resummations  suppress effectively contributions from large impact parameters and from endpoints of momentum fractions~\cite{Sterman:1986fn,Sterman:1986aj,Li:2001ay}, respectively, justifying the perturbative framework.
The PQCD formulas for the considered form factors are gathered in Appendix~\ref{sec:B}.
\subsection{Definition of \texorpdfstring{$B\to P_1P_2$}{B to P1 P2} form factors}
A general Lorentz decomposition of the $B\to P_1P_2$ hadronic matrix elements of various currents is written as~\cite{Cheng:2017smj,Descotes-Genon:2019bud}
\begin{align}\label{eq:ffs}
    i\langle P_1(p_1)P_2(p_2)|\bar{q}\gamma^\mu b|B(p_B)\rangle
    &=F_\perp v^\mu_\perp,\notag\\
    -i\langle P_1(p_1)P_2(p_2)|\bar{q}\gamma^\mu\gamma_5b|B(p_B)\rangle
    &=F_tv^\mu_t+F_0v^\mu_0+F_\|v^\mu_\|,\notag\\
    \langle P_1(p_1)P_2(p_2)|\bar{q}\sigma^{\mu\nu}q_\nu b|B(p_B)\rangle
    &=F_\perp^Tv^\mu_\perp,\notag\\
    \langle P_1(p_1)P_2(p_2)|\bar{q}\sigma^{\mu\nu}q_\nu\gamma_5b|B(p_B)\rangle
    &=F_0^Tv^\mu_0+F_\|^Tv^\mu_\|,
\end{align}
in terms of the normalized basis vectors
\begin{align}\label{eq:pt0pp}
    v^\mu_t&=\frac{q^\mu}{\sqrt{q^2}},\quad
    v^\mu_\|=\frac{1}{\sqrt{p^2}}\left[\bar{p}^\mu
    -\frac{4(q\cdot p)(q\cdot\bar{p})}{\lambda(m_B^2,\omega_1^2,\omega_2^2)}p^\mu
    +\frac{4p^2(q\cdot\bar{p})}{\lambda(m_B^2,\omega_1^2,\omega_2^2)}q^\mu\right],\notag\\
    v^\mu_0&=\frac{2\sqrt{q^2}}{\sqrt{\lambda(m_B^2,\omega_1^2,\omega_2^2)}}
    \left[p^\mu-\frac{q\cdot p}{q^2}q^\mu\right],\quad
    v^\mu_\perp=\frac{2}{\sqrt{p^2}\sqrt{\lambda(m_B^2,\omega_1^2,\omega_2^2)}}
    i\epsilon^{\mu\nu\rho\sigma}q_\nu p_{\rho}\bar{p}_{\sigma},
\end{align} $\lambda(m_B^2,\omega_1^2,\omega_2^2)$ being the Källén function $\lambda (a,b,c)= a^2+b^2+c^2-2(ab+ac+bc)$. We have introduced the auxiliary momentum vector $\bar{p}^\mu$, 
\begin{align}
    \bar{p}^\mu=\left(1-\frac{\Delta m^2}{p^2}\right)p_1^\mu
    -\left(1+\frac{\Delta m^2}{p^2}\right)p_2^\mu,
\end{align}
with $\Delta m^2\equiv p_1^2-p_2^2=m_{P_1}^2-m_{P_2}^2$. 
The $B\to P_1P_2$ transition form factors $F$ in Eq.~(\ref{eq:ffs}) are functions of the kinematic invariants $p^2$, $q^2$ and $q\cdot\bar{p}$. 

Contracting the vector, axial-vector, and tensor matrix elements with appropriate Lorentz projectors, we obtain the following relations, which allow the independent extraction of each form factor from the $B \to P_1 P_2$ hadronic matrix elements,
\begin{align}
    i\langle P_1(p_1)P_2(p_2)|\bar{q}\slashed{v}_\perp b|B(p_B)\rangle
    &=v^2_\perp F_\perp=4[\zeta_1(1-\zeta_1)+\alpha_1]F_\perp,\notag\\
    -i\langle P_1(p_1)P_2(p_2)|\bar{q}\slashed{v}_\|\gamma_5b|B(p_B)\rangle
    &=v_{\|}^2F_{\|}=-4[\zeta_1(1-\zeta_1)+\alpha_1]F_{\|},\notag\\
    -i\langle P_1(p_1)P_2(p_2)|\bar{q}\slashed{v}_t\gamma_5b|B(p_B)\rangle
    &=v_t^2F_t=F_t,\notag\\
    -i\langle P_1(p_1)P_2(p_2)|\bar{q}\slashed{v}_0\gamma_5b|B(p_B)\rangle
    &=v_0^2F_0=-F_0,\notag\\
    \langle P_1(p_1)P_2(p_2)|\bar{q}\sigma^{\mu\nu}v_{\perp\mu}q_\nu b|B(p_B)\rangle
    &=v^2_\perp F_\perp^T=4[\zeta_1(1-\zeta_1)+\alpha_1]F_\perp^T,\notag\\
    \langle P_1(p_1)P_2(p_2)|\bar{q}\sigma^{\mu\nu}v_{\|\mu}q_\nu\gamma_5b|B(p_B)\rangle
    &=v_{\|}^2F_{\|}^T=-4[\zeta_1(1-\zeta_1)+\alpha_1]F_{\|}^T,\notag\\
    \langle P_1(p_1)P_2(p_2)|\bar{q}\sigma^{\mu\nu}v_{0\mu}q_\nu\gamma_5b|B(p_B)\rangle
    &=v_0^2F_0^T=-F_0^T.
\end{align}
The isolation of the individual form factors is attributed to the orthogonality of the chosen Lorentz-covariant basis. 
\subsection{Effective Hamiltonian for \texorpdfstring{$b\to(d,s)\ell^+\ell^-$}{b to qll}}
\begin{figure}[htbp]
    \centering
    \includegraphics[width=0.8\linewidth]{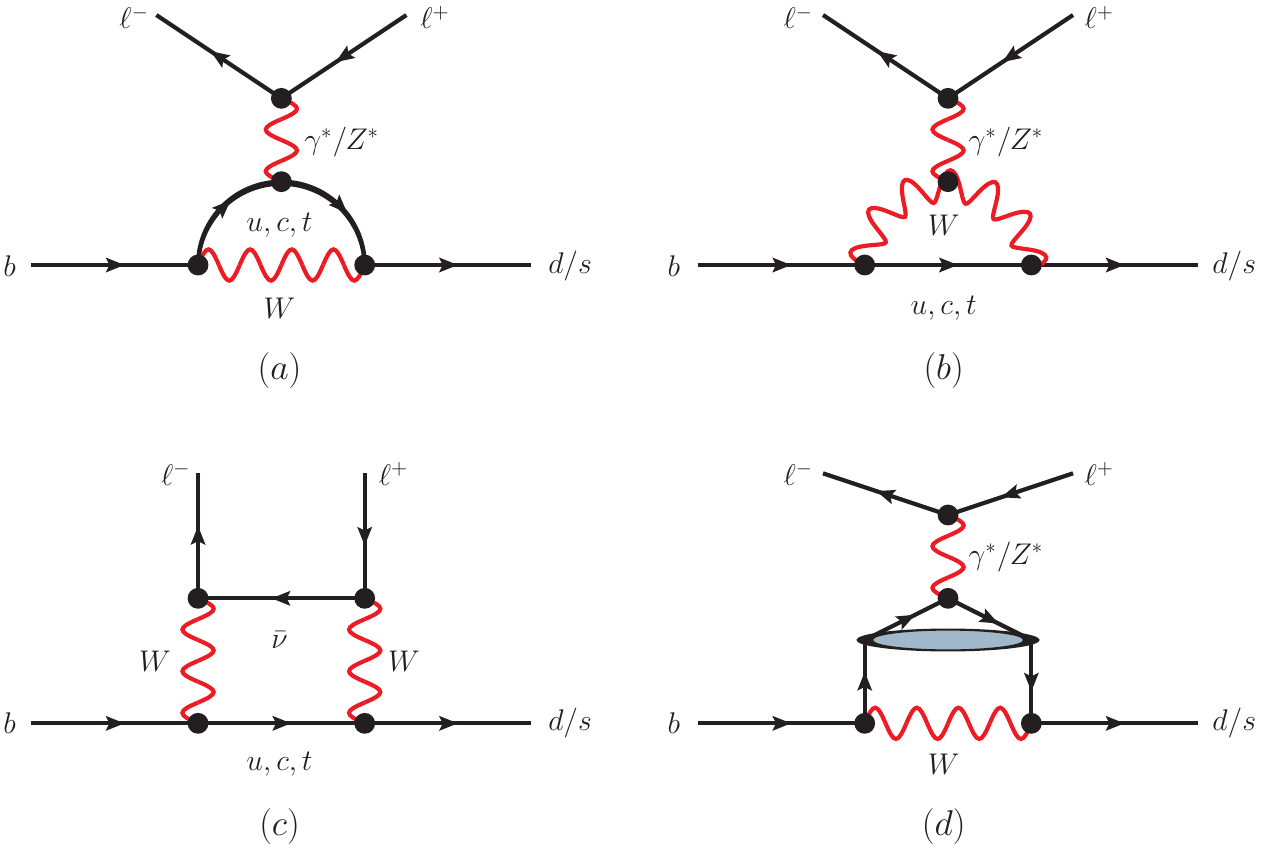}
    \caption{Feynman diagrams contributing to the FCNC transitions $b\to d/s\ell^+\ell^-$ in the SM, where the red wavy lines denote the gauge bosons. (a) and (b) are the electroweak penguin diagrams, (c) is the $W$-box diagram, and (d) is the penguin diagram which includes long-distance effects from hadronic resonances marked by the blue blob.}
    \label{fig:loop}
\end{figure}

The effective Hamiltonian for the FCNC transition $b\to(d,s)\ell^+\ell^-$ is given by~\cite{Buchalla:1995vs,Jin:2020jtu}
\begin{align}
    \mathcal{H}_{\mathrm{eff}}=&-\frac{G_F}{\sqrt{2}}V_{tb}V_{tq}^*
    \Bigg\{C_1(\mu)\mathcal{O}_1^c(\mu)+C_2(\mu)\mathcal{O}_2^c(\mu)
    +\sum_{i=3}^{10}{C}_i(\mu){\mathcal{O}}_i(\mu)\notag\\
    &+\lambda_u\big[C_1(\mu)(\mathcal{O}_1^c(\mu)-\mathcal{O}^u_1(\mu))
    +C_2(\mu)\left(\mathcal{O}_2^c(\mu)-\mathcal{O}^u_2(\mu)\right)\big]\Bigg\},\label{effh}
\end{align}
where $G_F=1.16638\times10^{-5}\text{GeV}^{-2}$ is the Fermi coupling constant, $\lambda_u= (V_{ub}V^*_{uq})/(V_{tb}V_{tq}^*)$ is the ratio of the CKM matrix elements with $q=d,s$, $C_i(\mu)$ are the Wilson coefficients at the renormalization scale $\mu$, and $\mathcal{O}_i(\mu)$ are the four-fermion operators. The four-fermion operators are constructed from Figure~\ref{fig:loop}, among which $\mathcal{O}^{c,u}_{1,2}$ are  categorized as the current-current operators,
\begin{align}
    {\mathcal{O}}^c_{1}&=(\bar{q}_{\alpha}c_{\beta})_{V-A}(\bar{c}_{\beta}b_{\alpha})_{V-A},\quad
    {\mathcal{O}}^c_{2}= (\bar{q}_{\alpha}c_{\alpha})_{V-A}(\bar{c}_{\beta}b_{\beta})_{V-A},\notag\\
    {\mathcal{O}}^u_{1}&=(\bar{q}_{\alpha}u_{\beta})_{V-A}(\bar{u}_{\beta}b_{\alpha})_{V-A},\quad
    {\mathcal{O}}^u_{2}= (\bar{q}_{\alpha}u_{\alpha})_{V-A}(\bar{u}_{\beta}b_{\beta})_{V-A},
\end{align}
$\mathcal{O}_{3-6}$ as the QCD penguin operators,
\begin{align}
    {\mathcal{O}}_{3}&=(\bar{q}_{\alpha}b_{\alpha})_{V-A}\sum_q(\bar{q}'_{\beta}q'_{\beta})_{V-A},\quad
    {\mathcal{O}}_{4}= (\bar{q}_{\alpha}b_{\beta})_{V-A}\sum_q(\bar{q}'_{\beta}q'_{\alpha})_{V-A},\notag\\
    {\mathcal{O}}_{5}&=(\bar{q}_{\alpha}b_{\alpha})_{V-A}\sum_q(\bar{q}'_{\beta}q'_{\beta})_{V+A},\quad
    {\mathcal{O}}_{6}= (\bar{q}_{\alpha}b_{\beta})_{V-A}\sum_q(\bar{q}'_{\beta}q'_{\alpha})_{V+A},
\end{align}
$\mathcal{O}_{7,8}$ as the electromagnetic and chromomagnetic dipole operators,
\begin{align}
    {\mathcal{O}}_{7}=\frac{em_b}{8\pi^2}\bar{q}\sigma^{\mu\nu}(1+\gamma_5)bF_{\mu\nu},\quad
    {\mathcal{O}}_{8}=\frac{gm_b}{8\pi^2}\bar{q}\sigma^{\mu\nu}T^a(1+\gamma_5)bG^a_{\mu\nu},
\end{align}
and $\mathcal{O}_{9,10}$ as the semileptonic operators,
\begin{align}
    {\mathcal{O}}_{9}=\frac{\alpha_{\mathrm{em}}}{2\pi}
    (\bar{q}\gamma^{\mu}(1-\gamma_5)b)(\bar\ell\gamma_{\mu}\ell),\quad
    {\mathcal{O}}_{10}=\frac{\alpha_{\mathrm{em}}}{2\pi}
    (\bar{q}\gamma^{\mu}(1-\gamma_5)b)(\bar\ell\gamma_{\mu}\gamma_5\ell).
\end{align}
In the above definitions $m_b$ is the running $b$-quark mass in the $\overline{\rm MS}$ scheme, the $T^a$ are the generators of the $SU(3)_C$ group,  $F_{\mu\nu}$ and $G_{\mu\nu}$ are the electromagnetic and chromomagnetic field tensors, respectively, and $\alpha_{em}$ is the electromagnetic coupling.

The dominant contributions to the $b\to(d,s)\ell^+\ell^-$ decays arise from the $\mathcal{O}_{7}$ and $\mathcal{O}_{9,10}$ operators, along with the ${\mathcal{O}}^{u,c}_{1,2}$ operators, which
induce long-distance effects originating from real $u\bar{u}$, $d\bar{d}$, and $c\bar{c}$ intermediate states. They materialize as physical resonances, i.e., light vector mesons ($\rho,\omega,\phi$) and the $J/\psi$ charmonium family in Figure~\ref{fig:loop}(d), which couple to the final-state lepton pair via virtual photons. These effects, associated with a vector current, are conventionally grouped into the $q^2$-dependent Wilson coefficient ${C}^{\text{eff}}_{9}$. We neglect the  subleading contributions from the chromomagnetic penguin, quark-loop and annihilation diagrams~\cite{Kindra:2018ayz}. Equation~(\ref{effh}) is then compactly recast into
\begin{align}
    \mathcal{H}_\mathrm{eff}=&-\frac{G_F}{2\sqrt{2}}\frac{\alpha_\mathrm{em}}{\pi}V_{tb}V^*_{tq}
    \bigg\{C_9^\mathrm{eff}(\mu,q^2)[\bar{q}\gamma_{\mu}(1-\gamma_5)b][\bar\ell\gamma^{\mu}\ell]
    +C_{10}[\bar{q}\gamma_{\mu}(1-\gamma_5)b][\bar\ell\gamma^{\mu}\gamma_5\ell]\notag\\
    &-2m_bC_7^\mathrm{eff}(\mu)\left[\bar{q}i\sigma_{\mu\nu}\frac{q^\nu}{q^2}(1+\gamma_5)b\right]
    [\bar\ell\gamma^\mu\ell]\bigg\},
\end{align}
with the effective Wilson coefficients $C_7^\mathrm{eff}(\mu)$ and $C_9^\mathrm{eff}(\mu,q^2)$~\cite{Wang:2012ab,Chen:2001zc},
\begin{align}
    C_7^\mathrm{eff}(\mu)=C_7(\mu)+C^{\prime}_{b\to q\gamma}(\mu),\quad
    C_9^\mathrm{eff}(\mu,q^2)=C_9(\mu)+Y_\mathrm{pert}(q^2)+Y_\mathrm{res}(q^2).
\end{align}
The term $C'_{b\to q\gamma}$ is the absorptive part of the $b\to q\gamma$ penguin,
\begin{small}
\begin{align}
    C^{\prime}_{b\to q\gamma}(\mu)=i\alpha_s\left\{\frac{2}{9}\eta^{14/23}
    \left[\frac{x_t\left(x_t^2-5x_t-2\right)}{8\left(x_t-1\right)^3}
    +\frac{3x_t^2\ln{x_t}}{4(x_t-1)^4}-0.1687\right]-0.03C_2(\mu)\right\},
\end{align}
\end{small}
where $\eta=\alpha_s(m_W)/\alpha_s(\mu)$ is the ratio of the strong couplings $\alpha_s$ at the different scales, and $x_t=m_t^2/m_W^2$, $m_t$ ($m_W$) being the top quark ($W$ boson) mass.  
The $Y_\mathrm{pert}(q^2)$ piece in the coefficient $C_9^\mathrm{eff}(\mu,q^2)$ corresponds to the finite part of the soft-gluon emission and the one-loop contributions of the four-quark operators ${\mathcal{O}}_{1}-{\mathcal{O}}_{6}$. The $Y_{\mathrm{res}}(q^2)$ piece incorporates the contributions of the virtual resonances described by the Breit-Wigner (BW) propagators~\cite{Nayek:2018rcq,Lim:1988yu,Ali:1991is,ODonnell:1991cdx}. 

The term $Y_\mathrm{pert}(q^2)$ is expressed explicitly as
\begin{align}
    Y_\mathrm{pert}(q^2)=&\,0.124\omega(\hat{s})+g(\hat{m}_c,\hat{s})C_0
    +\lambda_u\left[g(\hat{m}_c,\hat{s})-g(\hat{m}_u,\hat{s})\right](3C_1+C_2)\notag\\
    &-\frac{1}{2}g(\hat{m}_d,\hat{s})(C_3+3C_4)
    -\frac{1}{2}g(\hat{m}_b,\hat{s})(4C_3+4C_4+3C_5+C_6)\notag\\
    &+\frac{2}{9}(3C_3+C_4 +3C_5+C_6),
    \label{eq:yres}
\end{align}
with $C_0=3C_1+C_2+3C_3+C_4+3C_5+C_6$, $\hat{s}=q^2/m^2_b$ and $\hat{m}_q={m_q}/{m_b}$. The function $\omega(\hat{s})$ represents the soft-gluon correction to the matrix element of $\mathcal{O}_{9}$~\cite{Nayek:2018rcq}, 
\begin{align}
    \omega(\hat{s})=&-\frac{2}{9}\pi^2+\frac{4}{3}\int^{\hat{s}}_0\frac{\ln(1-u)}{u}du-\frac{2}{3}
    \ln(\hat{s})\ln(1-\hat{s})-\frac{5+4\hat{s}}{3(1+2\hat{s})}\ln(1-\hat{s})\notag\\
    &-\frac{2\hat{s}(1+\hat{s})(1-2\hat{s})}{3(1-\hat{s})^2(1+2\hat{s})}\ln(\hat{s})
    +\frac{5+9\hat{s}-6\hat{s}^2}{6(1-\hat{s})(1+2\hat{s})}.
\end{align}
The functions $g(\hat{m}_q,\hat{s})$~\cite{Grinstein:1988me,Buras:1994dj,Khodjamirian:2010vf},
\begin{small}
\begin{align}
    g(\hat{m}_q,\hat{s})=\frac{8}{27}-\frac{8\ln(\hat{m}_q)}{9}+\frac{4x}{9}
    -\frac{2(2+x)\sqrt{|1-x|}}{9}\times
	\begin{cases}
	2\arctan\frac{1}{\sqrt{x-1}}, &x>1 \\
	\ln|\frac{1+\sqrt{1-x}}{1-\sqrt{1-x}}|-i\pi, &x<1
	\end{cases},
\end{align}
\end{small}
describe the one-loop $(q\bar{q})$ contributions to ${\mathcal{O}}_{1}-{\mathcal{O}}_{6}$ with $x=4\hat{m}_q^2/\hat{s}$.
The charm-loop contribution was evaluated in a dispersive approach and treated as a correction to the Wilson coefficient $C_9$ in~\cite{Khodjamirian:2010vf}.  Matching the full dispersion relation to the operator-product-expansion (OPE) result in the region $q^2\ll 4m_c^2$, the authors observed destructive interference between the $J/\psi$ and $\psi(2S)$ contributions. They also emphasized the difficulty of making a trustworthy QCD prediction for the charm loop above the $\psi(2S)$ resonance owing to the interference among multiple charmonium states. 
Neglecting this effect therefore constitutes an additional assumption. 

The term 
\begin{align}
Y_\mathrm{res}(q^2)=&-\frac{3\pi}{\alpha_{\mathrm{em}}^2}
    \Bigg[C_0\sum_{R=J/\psi,\psi\dots}\frac{m_R\mathcal{B}(R\to\ell^+\ell^-)\Gamma_{\mathrm{tot}}^R}
    {q^2-m_R^2+im_R\Gamma_{\mathrm{tot}}^R}\notag\\
    &-\lambda_ug(\hat{m}_u,\hat{s})(3C_1+C_2)
    \sum_{R'=\rho,\omega,\phi}\frac{m_{R'}\mathcal{B}(R'\to\ell^+\ell^-)
    \Gamma_{\mathrm{tot}}^{R'}}{q^2-m_{R'}^2+im_{R'}\Gamma_{\mathrm{tot}}^{R'}}\Bigg],
\end{align}
accounts for the long-distance resonance contributions from the cascade decays $B\to P_1P_2R\to P_1P_2\ell^+\ell^-$, which are parametrized as the BW propagators with the resonance masses $m_R^{(\prime)}$ and decay widths $\Gamma^{R^{(\prime)}}$. 
The resonances covered in this analysis fall into two categories:
\begin{enumerate}
    \item \textit{Light vector resonances $R=\rho,\omega,\phi$ .}
    They can have sizable contributions to the branching fractions and other observables~\cite{Du:2015tda}, so they are relevant to phenomenological studies and typically retained in experimental measurements.
    \item \textit{Vector charmonium states $R_{c\bar{c}}=J/\psi,\ \psi(2S),\ \psi(3770),\ \psi(4040),\ \psi(4160),\ \psi(4415)$}.
    The two lowest-lying states, $J/\psi$ and $\psi(2S)$, lie below the open-charm threshold for $D\bar D$ production and have very narrow widths. Their contributions, invoking a substantial violation of local quark-hadron duality, are omitted in $Y_{\rm res}$ throughout the physical $q^2$ region. The nonresonant contributions are kept and integrated over the full kinematically allowed range. This handling is consistent with the exclusion of these contributions from the measurements of the dilepton invariant-mass spectra. The higher charmonium resonances have broader widths and may overlap, whose contributions are included in $Y_{\rm res}$ for larger-$q^2$ integration.
\end{enumerate}

The LHCb has observed a resonance above $\psi(2S)$ in the $B\to K\mu^+\mu^-$ decay, whose properties match those of a $\psi(4160)$ state~\cite{LHCb:2013ywr}. This observation motivates the inclusion of the corresponding $J^{PC}=1^{--}$ charmonium resonances above the open-charm threshold~\cite{Lu:1997bu}. Table~\ref{tab:table1} summarizes the masses, total widths, and leptonic branching fractions $\mathcal{B}(R\to\ell^+\ell^-)$ of all intermediate resonances considered in the present work. 

\begin{table}[htbp]
    \centering
    \begin{tabular}{cccc}
        \toprule
        $R$ & Mass [GeV] & $\Gamma_{\mathrm{tot}}^R$ [MeV] & ${\mathcal{B}}(R\to\ell^+\ell^-)$ \\
        \midrule
        $\rho(770)$   & $0.775$ & $149.1$ & $4.63\times10^{-5}$ \\
        $\omega(782)$ & $0.782$ & $8.490$ & $7.38\times10^{-5}$ \\
        $\phi(1020)$  & $1.019$ & $4.249$ & $2.92\times10^{-4}$ \\
        \midrule 
        $J/\psi(1S)$  & $3.096$ & $0.093$ & $5.96\times10^{-2}$ \\
        $\psi(2S)$    & $3.686$ & $0.294$ & $7.96\times10^{-3}$ \\
        $\psi(3770)$  & $3.773$ & $27.2$  & $9.60\times10^{-6}$ \\
        $\psi(4040)$  & $4.039$ & $80$    & $1.07\times10^{-5}$ \\
        $\psi(4160)$  & $4.191$ & $70$    & $6.90\times10^{-6}$ \\
        $\psi(4415)$  & $4.421$ & $62$    & $9.40\times10^{-6}$ \\
        \bottomrule
    \end{tabular}
    \caption{The masses, total decay widths and dilepton branching fractions of the light vector mesons and vector charmonium states~\cite{Jin:2020jtu} with $\ell=e,\mu$.}
    \label{tab:table1}
\end{table}
\subsection{Differential decay rates of \texorpdfstring{$B\to P_1P_2\ell^+\ell^-$}{B to P1 P2 ll}}
The four-body phase space has been implemented in the analyses of the $K\to\pi\pi\ell\nu$ decay~\cite{Pais:1968zza}, the semileptonic $\bar{B}\to D(D^*)\pi\ell\nu$ decays~\cite{Cheng:1993ah}, semileptonic baryonic decays~\cite{Geng:2012qn,Cheng:2017qpv} and four-body baryonic decays~\cite{Hsiao:2017nga}. The differential decay width for the $B\to P_1P_2\ell\ell$ decay in the $B$ meson rest frame is written as
\begin{eqnarray}\label{eq:decayrate}
    \frac{d^5\Gamma}{d\Omega}=\frac{k(\omega_1)k(\omega_2)k(\omega_1,\omega_2)}{16(2\pi)^6m_B^2} |\mathcal{A}|^2, 
\end{eqnarray}
where $d\Omega$ with $\Omega\equiv\{\theta_1,\theta_2,\phi,\omega_1,\omega_2\}$ stands for the five-dimensional measure spanned by the three helicity angles and the two invariant masses, and
\begin{eqnarray}
    k(\omega_1,\omega_2)=\frac{\sqrt{[m_B^2-(\omega_1+\omega_2)^2][m_B^2-(\omega_1-\omega_2)^2]}}{2m_B},
\end{eqnarray}
is the momentum of the $P_1P_2$ pair in the $B$ meson rest frame. The  functions $k(\omega)$, 
\begin{eqnarray}
    k(\omega)=\frac{\sqrt{\lambda(\omega^2,m_{P_1}^2,m_{P_2}^2)}}{2\omega},
\end{eqnarray}
are defined in the $P_1P_2$ center-of-mass frame with the Källén function $\lambda (a,b,c)$. It is easy to confirm that Eq.~(\ref{eq:decayrate}) is equivalent to those in~\cite{Geng:2012qn,Hsiao:2017nga} under appropriate variable changes. Replacing the helicity angle $\theta$ by the meson momentum fraction $\zeta$ via Eq.~(\ref{theta-zeta}), we turn Eq.~(\ref{eq:decayrate}) into
\begin{eqnarray}\label{eq:decayrate1}
    \frac{d^5\Gamma}{ds_1ds_2d\zeta_1d\zeta_2d\phi}=\frac{\sqrt{\lambda_B\lambda_H\lambda_L}}
    {2^{13}\pi^6m_B^3s_1s_2\sqrt{1+4\alpha_1}\sqrt{1+4\alpha_2}}|\mathcal{A}|^2,
\end{eqnarray}
with the invariants $s_1=\omega_1^2=p^2$ and $s_2=\omega_2^2=q^2$, and the functions $\lambda_B=\lambda(m_B^2,\omega_1^2,\omega_2^2)$ and $\lambda_{H,L}=\lambda(\omega_{1,2}^2,m^2_{P_1},m^2_{P_2})$. 


The decay amplitude $\mathcal{A}$ in Eq.~(\ref{eq:decayrate1}) reads
\begin{align}
    i\mathcal{A}=\frac{G_F}{\sqrt{2}}\frac{\alpha_\mathrm{em}}{\pi}V_{tb}V^*_{tq}
    \left\{C_9^\mathrm{eff}F_L^\mu L_{V\mu}+C_{10}F_L^\mu L_{A\mu}
    +\frac{2m_bC_7^\mathrm{eff}}{s_2}F^{T\mu}_RL_{V\mu}\right\},
\end{align}
where the form factors are defined through the matrix elements
\begin{align}
    F_L^\mu&=i\langle P_1(p_1)P_2(p_2)|\bar{q}\gamma^\mu P_Lb|B(p_B)\rangle
    =\frac{1}{2}(F_\perp v_\perp^\mu+F_\|v_\|^\mu+F_0v_0^\mu+F_tv_t^\mu),\notag\\
    F^{T\mu}_R&=\langle P_1(p_1)P_2(p_2)|\bar{q}\sigma^{\mu\nu}q_\nu P_Rb|B(p_B)\rangle
    =\frac{1}{2}(F^T_\perp v_\perp^\mu+F^T_\|v_\|^\mu+F^T_0v_0^\mu),
\end{align}
with the vector and axial-vector leptonic currents 
\begin{align}
    L_{V\mu}=\bar{u}_\ell(q_1)\gamma_\mu v_\ell(q_2),\quad
    L_{A\mu}=\bar{u}_\ell(q_1)\gamma_\mu\gamma_5v_\ell(q_2),
\end{align}
respectively. The doubly differential decay width for finite lepton masses is given, after the angular integration, by
\begin{align}
    \frac{d^2\Gamma}{ds_1ds_2}=&\frac{G_F^2\alpha_{\mathrm{em}}^2|V_{tb}V_{tq}^{*}|^2
    \sqrt{\lambda_B\lambda_H\lambda_L}}{9\cdot 2^{13}\pi^7 m_B^3s_1}\notag\\
    &\times\Bigg\{\frac{3-\beta_\ell^2}{2}\left|C_9^{\mathrm{eff}}F_0
    +\frac{2m_bC_7^{\mathrm{eff}}}{s_2}F_0^T\right|^2+\beta_\ell^2|C_{10}|^2|F_0|^2
    +\frac{3}{2}(1-\beta_\ell^2)|C_{10}|^2|F_t|^2\notag\\
    &\qquad+\frac{2\lambda_H}{s_1^2}
    \sum_{i=\parallel,\perp}\left[\frac{3-\beta_\ell^2}{2}\left|C_9^{\mathrm{eff}}F_i
    +\frac{2m_b C_7^{\mathrm{eff}}}{s_2}F_i^T\right|^2+\beta_\ell^2|C_{10}|^2|F_i|^2\right]\Bigg\},
\end{align}
where $\beta_\ell=(1-4m_\ell^2/q^2)^{1/2}$ is the lepton velocity in the dilepton rest frame. The contribution proportional to $|F_t|^2$ is suppressed by $m_\ell^2/q^2$ and diminishes in the $m_\ell\to 0$ limit.

The branching fraction is written as
\begin{align}
    \mathcal{B}=\tau_B\Gamma,\quad \Gamma=\int ds_1ds_2\frac{d^2\Gamma}{ds_1ds_2},
\end{align}
with the lifetime $\tau_B$ of the parent meson. Denoting the rate of the CP-conjugate decay $\bar{B}\to\bar{P}_1\bar{P}_2\ell^+\ell^-$ by $\bar{\Gamma}$, we define the CP-averaged branching fraction as
\begin{align}
    \mathcal{B}^{\mathrm{avg}}=\tau_B\frac{\Gamma+\bar{\Gamma}}{2}.
\end{align}
As stated in the Introduction, the ratio
\begin{align}
    R_{\mu/e}=\frac{\mathcal{B}^{\mathrm{avg}}_\mu}{\mathcal{B}^{\mathrm{avg}}_e},
\end{align}
tests the LFU, which benefits from the cancellation of common normalization factors and substantial reduction of hadronic uncertainties. In the SM, $R_{\mu/e}$ is expected to be close to unity in a region sufficiently far above the dimuon threshold, with departures arising from lepton-mass effects and electromagnetic radiative corrections. Direct CP violation is quantified by the asymmetry
\begin{align}
    A_{\mathrm{CP}}=\frac{\Gamma-\bar\Gamma}{\Gamma+\bar\Gamma}.
\end{align}

The predictions for the three-body branching fractions can be extracted from those for the corresponding resonance-mediated four-body ones in the same dilepton invariant-mass range using the narrow-width approximation
\begin{align}
    \mathcal{B}(B\to V\ell^+\ell^-)\simeq
    \frac{\mathcal{B}\left(B\to V(\to P_1P_2)\ell^+\ell^-\right)}{\mathcal{B}(V\to P_1P_2)}.
\end{align}
The branching fractions of the secondary vector-meson decays are approximated by 
\begin{align}\label{na}
    \mathcal{B}(\rho^+\to\pi^+\pi^0)&=\mathcal{B}(\rho^0\to\pi^+\pi^-)\approx1,\quad
    \mathcal{B}(\phi\to K^+K^-)\approx\frac{1}{2},\notag\\
    \mathcal{B}(K^{*+}\to K^0\pi^+)&=\mathcal{B}(K^{*0}\to K^+\pi^-)
    =\mathcal{B}(\bar{K}^{*0}\to K^-\pi^+)\approx\frac{2}{3}.
\end{align}
These secondary branching fractions will be regarded as fixed inputs, so the uncertainties of the four-body predictions are rescaled by the factors in Eq.~(\ref{na}) without additional contributions from the secondary decays.
\subsection{Angular distributions of \texorpdfstring{$B\to P_1P_2\ell^+\ell^-$}{B to P1 P2 ll}}
The variable transformation in Eq.~(\ref{theta-zeta}) converts the integration of the differential branching fraction in Eq.~(\ref{eq:decayrate1}) over $\zeta$ into that over $\theta$, yielding the differential angular distribution 
\begin{align}
    \frac{d^5\Gamma}{d\omega_1dq^2d\cos\theta_1d\cos\theta_2d\phi}
    =\frac{9}{32\pi}I(\omega_1,q^2,\theta_1,\theta_2,\phi).
\end{align}
The angular dependence is decomposed into
\begin{align}
    I(\omega_1,q^2,\theta_1,\theta_2,\phi)
    =&I_1^s\sin^2\theta_1+I_1^c\cos^2\theta_1
    +\left(I_2^s\sin^2\theta_1+I_2^c\cos^2\theta_1\right)\cos2\theta_2\notag\\
    +&I_3\sin^2\theta_1\sin^2\theta_2\cos2\phi+I_4\sin2\theta_1\sin2\theta_2\cos\phi
    +I_5\sin2\theta_1\sin\theta_2\cos\phi\notag\\
    +&\left(I_6^s\sin^2\theta_1+I_6^c\cos^2\theta_1\right)\cos\theta_2
    +I_7\sin2\theta_1\sin\theta_2\sin\phi\notag\\
    +&I_8\sin2\theta_1\sin2\theta_2\sin\phi+I_9\sin^2\theta_1\sin^2\theta_2\sin2\phi,\label{ang}
\end{align}
where the angular coefficients $I_i$ depend on $\omega_1$ and $q^2$. These arguments will be suppressed below for brevity. We define the left- and right-handed transversity amplitudes
\begin{align}
    \mathcal{A}_i^{L}&=\mathcal{N}\left[(C_9^\mathrm{eff}-C_{10})F_i
    +\frac{2m_bC_7^\mathrm{eff}}{q^2}F_i^T\right],\notag\\
    \mathcal{A}_i^{R}&=\mathcal{N}\left[(C_9^\mathrm{eff}+C_{10})F_i
    +\frac{2m_bC_7^\mathrm{eff}}{q^2}F_i^T\right],
\end{align}
with the normalization factor
\begin{align}
    \mathcal{N}=G_F\alpha_\mathrm{em}V_{tb}V_{tq}^*
    \sqrt{\frac{\sqrt{\lambda_B\lambda_H\lambda_L}}{9\cdot 2^{12}\pi^7m_B^3\omega_1}},
\end{align}
and introduce the rescaled amplitudes
\begin{align}
    A_{\|}=\frac{\sqrt{\lambda_{H}}}{p^2}\mathcal{A}_{\|},\quad
    A_{\perp}=\frac{\sqrt{\lambda_{H}}}{p^2}\mathcal{A}_{\perp},\quad
    A_0=\mathcal{A}_0/\sqrt{2},\quad
    A_t=\mathcal{A}_t/\sqrt{2},
\end{align}
in terms of which the angular coefficients read
\begin{align}
    I_1^s&=\frac{2+\beta_\ell^2}{4}\left(|A_{\|}^L|^2+|A_{\|}^R|^2
    +|A_{\perp}^L|^2+|A_{\perp}^R|^2\right)
    +(1-\beta_\ell^2)\mathrm{Re}\left(A_{\|}^LA_{\|}^{R*}
    +A_{\perp}^LA_{\perp}^{R*}\right),\notag\\
    I_1^c&=|A_0^L|^2+|A_0^R|^2
    +(1-\beta_\ell^2)\left(|A_t^L|^2+|A_t^R|^2\right)
    +2(1-\beta_\ell^2)\mathrm{Re}\left(A_0^LA_0^{R*}
    -A_t^LA_t^{R*}\right),\notag\\
    I_2^s&=\frac{\beta_\ell^2}{4}\left(|A_{\|}^L|^2+|A_{\|}^R|^2
    +|A_{\perp}^L|^2+|A_{\perp}^R|^2\right),\quad
    I_2^c=-\beta_\ell^2\left(|A_0^L|^2+|A_0^R|^2\right),\notag\\
    I_3&=\frac{\beta_\ell^2}{2}\left(|A_{\perp}^L|^2+|A_{\perp}^R|^2
    -|A_{\|}^L|^2-|A_{\|}^R|^2\right),\quad
    I_4=-\frac{\beta_\ell^2}{\sqrt{2}}\left[\mathrm{Re}(A_0^LA_{\|}^{L*})
    +\mathrm{Re}(A_0^RA_{\|}^{R*})\right],\notag\\
    I_5&=-\sqrt{2}\beta_\ell\left[\mathrm{Re}(A_0^LA_{\perp}^{L*})
    -\mathrm{Re}(A_0^RA_{\perp}^{R*})\right],\quad
    I_6^s=2\beta_\ell\left[\mathrm{Re}(A_{\|}^LA_{\perp}^{L*})
    -\mathrm{Re}(A_{\|}^RA_{\perp}^{R*})\right],\notag\\
    I_7&=\sqrt{2}\beta_\ell\left[\mathrm{Im}(A_0^LA_{\|}^{L*})
    -\mathrm{Im}(A_0^RA_{\|}^{R*})\right],\quad
    I_8=\frac{\beta_\ell^2}{\sqrt{2}}\left[\mathrm{Im}(A_0^LA_{\perp}^{L*})
    +\mathrm{Im}(A_0^RA_{\perp}^{R*})\right],\notag\\
    I_9&=\beta_\ell^2\left[\mathrm{Im}(A_{\|}^LA_{\perp}^{L*})
    +\mathrm{Im}(A_{\|}^RA_{\perp}^{R*})\right],
\end{align}
and $I_6^c=0$. For the CP-conjugate decay without neutral meson mixing, we define the angle $\bar{\theta}_1$ using the $\bar P_1$ momentum, and define both the angles $\theta_2$ and $\bar{\theta}_2$ to that of the $\ell^-$ lepton momentum. With these conventions, the angular variables in the original and CP-conjugate decays are related by
\begin{align}
    (\bar\theta_1,\bar\theta_2,\bar\phi)=(\theta_1,\pi-\theta_2,\pi-\phi).
\end{align}
The angular decomposition for the conjugate process is then acquired by replacing the angular coefficients $I_i$ in Eq.~(\ref{ang}) by $\bar{I}_i$ according to  
\begin{align}
    I_i\to\nu_i\bar{I}_i,\quad
    \nu_i=
    \begin{cases}
        +1,&i=1s,1c,2s,2c,3,4,7,\\
        -1,&i=5,6s,6c,8,9.
    \end{cases}
\end{align}
In addition to the factors $\nu_i$ associated with the angular transformation, all weak phases in $\bar{I}_i$ flip sign relative to those in $I_i$, while strong phases maintain their sign. The CP-averaged observables are constructed from the combinations $I_i+\bar{I}_i$, which will be represented by $I_i$ in subsequent discussions for simplicity.



At fixed $\omega_1$ and $q^2$, the single-angle distributions follow by integrating over the other two angles. 
The integration over $\cos\theta_2\in[-1,1]$ and $\phi\in[0,2\pi)$ leads to
\begin{align}
    \frac{d^3\Gamma}{d\omega_1dq^2d\cos\theta_1}
    &=\frac{3}{8}\left[(3I_1^s-I_2^s)\sin^2\theta_1+(3I_1^c-I_2^c)\cos^2\theta_1\right].\label{t1}
\end{align}
Similarly, integration over $\cos\theta_1\in[-1,1]$ and $\phi$ yields
\begin{align}
    \frac{d^3\Gamma}{d\omega_1dq^2d\cos\theta_2}
    =\frac{3}{8}\Big[(2I_1^s+I_1^c)+(2I_2^s+I_2^c)\cos2\theta_2+(2I_6^s+I_6^c)\cos\theta_2\Big].\label{t2}
\end{align}
The azimuthal distribution 
\begin{align}
    \frac{d^3\Gamma}{d\omega_1dq^2d\phi}
    =\frac{1}{2\pi}\Big[\frac{3}{4}(2I_1^s+I_1^c)-\frac{1}{4}(2I_2^s+I_2^c)+I_3\cos2\phi+I_9\sin2\phi\Big],
\end{align}
is obtained by integrating over both polar angles.
To formulate the relevant observables below, we employ the shorthand notation
\begin{align}
    \int X\equiv\int_{\mathcal{R}}d\omega_{1}dq^{2}\,X(\omega_{1},q^{2}),
\end{align}
where $\mathcal{R}$ denotes the selected integration region in the kinematically allowed $(\omega_{1},q^{2})$ domain. The longitudinal polarization fraction of a $P$-wave meson pair is extracted from the $\theta_1$ distribution in Eq.~(\ref{t1}),
\begin{align}\label{eq:FL}
    F_L=\frac{\int(3I_1^c-I_2^c)}{\int(3I_1^c+6I_1^s-I_2^c-2I_2^s)}.
\end{align}
The lepton forward–backward asymmetry $A_{FB}$ is defined as the difference between the rates integrated over the forward and backward hemispheres of $\theta_2$. Equation~(\ref{t2}) then gives 
\begin{align}\label{eq:AFB}
    A_{FB}=\frac{3}{2}\frac{\int(2I_6^s+I_6^c)}{\int(3I_1^c+6I_1^s-I_2^c-2I_2^s)}.
\end{align}
A major source of theoretical uncertainties in these observables arises from the nonperturbative hadronic inputs encoded in the $B\to P_1P_2$ transition form factors. To reduce the sensitivity to these inputs, one constructs optimized observables from suitably normalized combinations of the angular coefficients. The resultant ratios 
\begin{align}\label{eq:PP}
    P_1&=\frac{\int I_3}{\int 2I_2^s},\quad
    P_2=\frac{\int \beta_\ell I_6^s}{\int 8I_2^s},\quad
    P_3=\frac{\int I_9}{\int 4I_2^s},\notag\\
    P_4'&=\frac{-\int I_4}{\hat{I}_2^{cs}},\quad
    P_5'=\frac{-\int \beta_\ell I_5}{2\hat{I}_2^{cs}},\quad
    P_6'=\frac{-\int \beta_\ell I_7}{2\hat{I}_2^{cs}},\quad
    P_8'=\frac{-\int I_8}{\hat{I}_2^{cs}},
\end{align}
with $\hat{I}_2^{cs}=(-\int I_2^c\int I_2^s)^{1/2}$, exploit the correlations among the angular coefficients to suppress common form-factor dependencies, thereby providing theoretically cleaner probes of underlying short-distance dynamics~\cite{Matias:2012xw,Descotes-Genon:2012isb}.
\section{Numerical analysis}\label{sec:sec3}
\subsection{Input parameters}
We use the following input parameters in the numerical analysis. The meson masses $m$ and total decay widths $\Gamma$, expressed in $\mathrm{GeV}$, are taken from~\cite{ParticleDataGroup:2024cfk}:
\begin{align}
    m_{B_u^+}&=5.279,\quad m_{B_d^0}=5.280,\quad m_{B_s^0}=5.367,\notag\\
    m_{\rho}&=0.775,\quad m_{K^*}=0.896,\quad m_{\phi}=1.019,\notag\\
    m_{K^{\pm}}&=0.494,\quad m_{K^0}=0.498,\quad m_{\pi^{\pm}}=0.140,\quad m_{\pi^0}=0.135,\notag\\
    \Gamma_{\rho}&=0.147,\quad \Gamma_{K^*}=0.0473,\quad \Gamma_{\phi}=0.00425.
\end{align}
The lifetimes of the $B$ mesons, expressed in $\mathrm{ps}$, are also taken from~\cite{ParticleDataGroup:2024cfk}:
\begin{align}
    \tau_{B_u^+}&=1.638,\quad \tau_{B_d^0}=1.517,\quad \tau_{B_s^0}=1.516.
\end{align}
The decay constants $f$, expressed in $\mathrm{GeV}$, are taken from~\cite{Yan:2025ocu}:
\begin{align}
    f_{B_u^+}&=0.21,\quad f_{B_d^0}=0.21,\quad f_{B_s^0}=0.24,\notag\\
    f_{\rho}&=0.216,\quad f_{K^*}=0.217,\quad f_{\phi}=0.215,\notag\\
    f_{\rho}^{T}&=0.184,\quad f_{K^*}^{T}=0.185,\quad f_{\phi}^{T}=0.186.
\end{align}
The remaining particle masses, also expressed in $\mathrm{GeV}$, are taken from~\cite{ParticleDataGroup:2024cfk}:
\begin{align}
    m_e&=0.00051,\quad m_{\mu}=0.10566,\quad m_{\tau}=1.77693,\notag\\
    m_c&=1.27,\quad m_b=4.80,\quad m_t=172.57,\quad m_W=80.37.
\end{align}
The dimensionless Wilson coefficients at the scale $\mu=m_b$ are taken from~\cite{Khodjamirian:2012rm,Jin:2020jtu}:
\begin{align}
    C_1&=-0.1750,\quad C_2=1.076,\quad C_3=0.01258,\quad C_4=-0.03279,\quad C_5=0.01112,\notag\\
    C_6&=-0.03634,\quad C_7=-0.3020,\quad C_8=-0.1480,\quad C_9=4.232,\quad C_{10}=-4.410.
\end{align}
For the CKM matrix, we adopt the following dimensionless Wolfenstein parameters~\cite{ParticleDataGroup:2024cfk}:
\begin{align}
    \lambda&=0.22501\pm0.00068,\quad A=0.826^{+0.016}_{-0.015},\notag\\
    \bar{\rho}&=0.1591\pm0.0094,\quad \bar{\eta}=0.3523^{+0.0073}_{-0.0071}.
\end{align}

Three sources of theoretical uncertainties are examined here. The first two originate from the shape parameters $\omega_{B_{(s)}}$ and   the Gegenbauer moments of the two-meson DAs. The third is estimated by varying the hard scale $t$ within the range $0.75t$ to $1.25t$, which mimics the impacts of higher-order QCD corrections. These three uncertainties are added in quadrature to get the total theoretical errors in our predictions.
\subsection{Results for \texorpdfstring{$B\to P_1P_2$}{B to P1 P2} form factors}
The longitudinal form factor contains an overall factor of $\sqrt{q^2}$ or $1/\sqrt{q^2}$, which causes it either to vanish or to diverge in the $q^2\to0$ limit. To circumvent the issue, we consider the redefined form factors
\begin{align}
    F'_0=\sqrt{q^2}F_0,\quad F'_t=\sqrt{q^2}F_t,\quad F_0^{T\prime}=F_0^T/\sqrt{q^2}.
\end{align}
Note that $F_\perp$, $F_\parallel$ and $F_0^{T\prime}$ are dimensionless, whereas $F_0'$, $F_t'$, $F_\perp^T$ and $F_\parallel^T$ bear units of GeV. It is known that the form factors satisfy strict kinematic constraints in the $q^2=0$ limit. As clearly exhibited by the numerical results in Table~\ref{tab:pqcdffs}, the relations between the longitudinal and time-like form factors, $F'_0=F'_t$, and between the tensor form factors, $F_\perp^T=F_\parallel^T$, hold for all decay modes. The strict equality fulfills the requirements in the kinematic limit, and  verifies the numerical consistency in the low $q^2$ region. The transverse and longitudinal form factors, $F_\perp$ and $F_\parallel$, differ only slightly (for instance, $F_\perp\approx 39$, whereas $F_\parallel$ is $32$ in the $B_u^+\to\pi^+\pi^0$ channel). The minor splitting reflects the finite-mass effects from the final states in heavy quark expansion 
at large recoil.

\begin{table}[htbp]
    \small
    \centering
    \renewcommand{\arraystretch}{1.2}
    \begin{tabular}{lccccccc}
    \toprule
    Modes & $F_\perp$ & $F_\parallel$ & $F'_0$ & $F'_t$ & $F_\perp^T$ & $F_\parallel^T$ & $F_0^{T\prime}$ \\
    \midrule
    $B_u^+ \to \pi^+ \pi^0$ & $39^{+11}_{-10}$    & $32^{+11}_{-9}$     & $334^{+65}_{-47}$    & $334^{+65}_{-47}$    & $189^{+55}_{-47}$    & $189^{+55}_{-47}$    & $43^{+8}_{-7}$ \\ 
    $B_u^+ \to K^0 \pi^+$   & $114^{+21}_{-16}$   & $114^{+21}_{-16}$   & $639^{+140}_{-90}$   & $639^{+140}_{-90}$   & $603^{+114}_{-83}$   & $603^{+114}_{-83}$   & $116^{+27}_{-17}$ \\
    $B_d^0 \to \pi^+ \pi^-$ & $27^{+8}_{-6}$      & $23^{+7}_{-7}$      & $236^{+44}_{-34}$    & $236^{+44}_{-34}$    & $134^{+38}_{-34}$    & $134^{+38}_{-34}$    & $30^{+7}_{-4}$ \\
    $B_d^0 \to K^+ \pi^-$   & $113^{+21}_{-15}$   & $114^{+20}_{-16}$   & $644^{+132}_{-90}$   & $644^{+132}_{-90}$   & $602^{+112}_{-81}$   & $602^{+112}_{-81}$   & $117^{+25}_{-17}$ \\
    $B_s^0 \to K^- \pi^+$   & $63^{+16}_{-10}$    & $65^{+15}_{-11}$    & $328^{+89}_{-59}$    & $328^{+89}_{-59}$    & $338^{+78}_{-59}$    & $338^{+78}_{-59}$    & $61^{+16}_{-11}$ \\
    $B_s^0 \to K^+ K^-$     & $905^{+177}_{-120}$ & $906^{+176}_{-120}$ & $1964^{+481}_{-305}$ & $1964^{+481}_{-305}$ & $4780^{+926}_{-629}$ & $4780^{+926}_{-629}$ & $363^{+90}_{-58}$ \\
    \bottomrule
    \end{tabular}
    \caption{Numerical results for the form factors at $q^2=0$ and $\omega_1=m_R$ in six decay modes, where $m_R$ is the mass of the corresponding resonance.}
    \label{tab:pqcdffs}
\end{table}

The comparison of the entries in Table~\ref{tab:pqcdffs} with those from LCSR in the literature reveals consistencies and discrepancies as well.
LCSR predicted the transverse and longitudinal form factors $F_\perp=108\pm62$ and $F_\parallel=117\pm70$ for the $\bar{B}_d^0\to K^-\pi^+$ mode~\cite{Descotes-Genon:2019bud}, which are close to the corresponding values 
in this work, $F_\perp=113_{-15}^{+21}$ and $F_\parallel=114_{-16}^{+20}$ with lower theoretical errors. As to the time-like and tensor components, Ref.~\cite{Descotes-Genon:2019bud} gave $F'_t=498\pm116$ and $F_\perp^T=F_\parallel^T=563\pm333$, and this work presents $F'_t=644_{-90}^{+132}$ and $F_\perp^T=F_\parallel^T=602_{-81}^{+112}$. With the large theoretical uncertainties of the LCSR results, the two approaches maintain reasonable theoretical consistency within $1\sigma$ errors.

The transition form factors are expected to obey the following relations
\begin{align}
    F(B_u^+\to\pi^+\pi^0)&=\sqrt{2}F(B_d^0\to\pi^+\pi^-),\notag\\
    F(B_u^+\to K^0\pi^+)&=F(B_d^0\to K^+\pi^-),
\end{align}
because of the isospin symmetry of light quarks.  The form factors across different channels exhibit excellent isospin symmetry as indicated in Table~\ref{tab:pqcdffs}.
\subsection{Extrapolation of the form factors}
The PQCD calculations of the transition form factors are reliable only in the large recoil (low-$q^2$) region, where the hard gluon exchange mechanism dominates. To assess observables over the entire physical phase space, one must extrapolate the form factors to the high-$q^2$ region~\cite{Rui:2025ajk,Zou:2026angular}. This demands a robust double-variable parametrization that simultaneously accommodates the dependencies on the lepton-pair invariant mass squared $q^2$ and the meson-pair invariant mass $\omega_1$.

For the $q^2$ dependence, we take the BCL parametrization~\cite{Bourrely:2008za}
\begin{align}
    z(q^2)=\frac{\sqrt{t_+-q^2}-\sqrt{t_+-t_0}}{\sqrt{t_+-q^2}+\sqrt{t_+-t_0}},
\end{align}
with
\begin{align}
    t_{\pm}=(m_B\pm\omega_1)^2,\quad t_0=t_+\left(1-\sqrt{1-t_-/t_+}\right).
\end{align}
The form factor can then be expressed as
\begin{align}
    F^\mathrm{fit}(q^2)=\frac{F(0)}{1-q^2/m_\text{pole}^2}
    \Bigg\{1+\sum_{j=1}^{N}a_{j}\big[z(q^2)^j-z(0)^j\big]\Bigg\},
\end{align}
where $F(0)$ represents the form factor at the maximum recoil $q^2=0$ and the value of the pole mass $m_\text{pole}$ is taken from~\cite{Gao:2019lta}. It is found that the $N=1$ fit already yields excellent outcomes, and including the $N=2$ term does not make a significant improvement in the fit quality. We therefore take the reduced one-parameter form with $N=1$, i.e., with the single coefficient $a$. For the $\omega_1$ dependence, we employ the parametrization in terms of the BW propagators.
The combined two-variable form factor is then established as
\begin{align}
    F^\mathrm{fit}_i(\omega_1,q^2)=\frac{F_i(m_R,0)\left\{1+a_{i}\big[z(q^2)-z(0)\big]\right\}}{1-q^2/m_{i,\text{pole}}^2}
     c_i\left|\frac{m_R^2}{m^2_R-\omega_1^2-im_R\Gamma_R(\omega_1^2)}\right|,
\end{align}
for the $K\pi$ and $K\bar{K}$ channels, and
\begin{align}
    F^\mathrm{fit}_i(\omega_1,q^2)=&\frac{F_i(m_\rho,0)\left\{1+a_{i}\big[z(q^2)-z(0)\big]\right\}}{1-q^2/m_{i,\text{pole}}^2}\notag\\
    &\times c_i\left|\frac{m_\rho^2\left[1+d(m_\rho)\Gamma_\rho/m_\rho\right]}
    {m_\rho^2-\omega_1^2+f(\omega_1^2,m_\rho,\Gamma_\rho)-im_\rho\Gamma(\omega_1^2,m_\rho,\Gamma_\rho)}\right|,
\end{align}
for the $\pi\pi$ channel. In the above expressions $F_i(m_R,0)$ is the form factor value evaluated in PQCD at $\omega_1=m_R$ and $q^2=0$. The coefficients $a_i$ govern the leading $z$ dependence, 
whereas $c_i$ rescale the prescribed resonance line shapes. 

In each independent fit of the form factor to the PQCD result, the two dimensionless coefficients $a_i$ and $c_i$ are determined by holding the value $F_i(m_R,0)$, the pole mass, and the resonance parameters fixed. The PQCD inputs are sampled over a two-dimensional grid in $q^2$ and $\omega_1$, as illustrated by the input points in the figures in Appendix~\ref{sec:C}. The input points are treated as being statistically independent, and their asymmetric uncertainties are approximated by symmetric Gaussian errors. 

We perform Bayesian nonlinear least-squares fits, and summarize the fitted parameters in Table~\ref{tab:fit_para}. The covariance matrix for each fit is written, in the parameter basis $(a_i,c_i)$, as
\begin{equation}\label{eq:fit_covariance}
    \Sigma_i
    =
    \begin{pmatrix}
    C_{aa}^{(i)} & C_{ac}^{(i)}\\
    C_{ac}^{(i)} & C_{cc}^{(i)}
    \end{pmatrix}
    =
    \begin{pmatrix}
    \sigma_{a_i}^{2} & \rho_{a_i c_i}\sigma_{a_i}\sigma_{c_i} \\
    \rho_{a_i c_i}\sigma_{a_i}\sigma_{c_i} & \sigma_{c_i}^{2}
    \end{pmatrix},
\end{equation}
whose independent entries are reported in Table~\ref{tab:fit_cov} in Appendix~\ref{sec:C}. Within each fit, the correlations are positive and moderate with $0.18\leq\rho_{a_i c_i}\leq0.37$, which are retained in uncertainty propagation.

\begin{table}[htbp]
    \centering
    \footnotesize
    \setlength{\tabcolsep}{3pt}
    \renewcommand{\arraystretch}{1.2}
    \sisetup{uncertainty-mode=compact,table-align-uncertainty=true,group-digits=false}
    \resizebox{\textwidth}{!}{%
    \begin{tabular}{@{}c
        S[table-format=4.0]
        S[table-format=1.3]
        S[table-format=1.2(2)]
        S[table-format=1.5(2)]
        S[table-format=1.2]
        S[table-format=1.2]
        | c
        S[table-format=4.0]
        S[table-format=1.3]
        S[table-format=1.2(2)]
        S[table-format=1.5(2)]
        S[table-format=1.2]
        S[table-format=1.2]@{}}
        \toprule
        $F_i$ & {$F_i(m_R,0)$} & {$m_{\mathrm{pole}}$} & {$a_i$} & {$c_i$} & {$\rho_{a_ic_i}$} & {$\chi^2/\mathrm{dof}$}
        & $F_i$ & {$F_i(m_R,0)$} & {$m_{\mathrm{pole}}$} & {$a_i$} & {$c_i$} & {$\rho_{a_ic_i}$} & {$\chi^2/\mathrm{dof}$} \\
        \midrule
        \multicolumn{7}{c|}{$B_u^+\to\pi^+\pi^0$} & \multicolumn{7}{c}{$B_u^+\to K^0\pi^+$} \\
        \midrule
        $F_\perp$ & 39 & 5.325 & 0.98(98) & 0.1757(99) & 0.24 & 0.28 & $F_\perp$ & 114 & 5.415 & 0.86(97) & 0.0538(22) & 0.33 & 0.08 \\
        $F_\parallel$ & 32 & 5.724 & 0.95(99) & 0.177(12) & 0.21 & 0.13 & $F_\parallel$ & 114 & 5.829 & 0.82(97) & 0.0545(22) & 0.34 & 0.09 \\
        $F^\prime_0$ & 334 & 5.724 & 1.00(96) & 0.1631(67) & 0.34 & 0.84 & $F^\prime_0$ & 639 & 5.829 & 0.83(97) & 0.0498(22) & 0.28 & 0.99 \\
        $F^\prime_t$ & 334 & 5.279 & 0.87(96) & 0.1669(68) & 0.32 & 0.89 & $F^\prime_t$ & 639 & 5.366 & 0.84(97) & 0.0496(22) & 0.28 & 0.99 \\
        $F_\perp^T$ & 189 & 5.325 & 0.94(98) & 0.177(10) & 0.23 & 0.15 & $F_\perp^T$ & 603 & 5.415 & 0.88(97) & 0.0536(21) & 0.33 & 0.04 \\
        $F_\parallel^T$ & 189 & 5.724 & 0.97(98) & 0.175(10) & 0.23 & 0.14 & $F_\parallel^T$ & 603 & 5.829 & 0.85(97) & 0.0542(21) & 0.33 & 0.05 \\
        $F_0^{T\prime}$ & 43 & 5.724 & 1.01(96) & 0.1705(69) & 0.35 & 1.19 & $F_0^{T\prime}$ & 116 & 5.829 & 0.76(97) & 0.0495(22) & 0.29 & 1.20 \\
        \midrule
        \multicolumn{7}{c|}{$B_d^0\to\pi^+\pi^-$} & \multicolumn{7}{c}{$B_d^0\to K^+\pi^-$} \\
        \midrule
        $F_\perp$ & 27 & 5.325 & 0.99(98) & 0.177(10) & 0.24 & 0.25 & $F_\perp$ & 113 & 5.415 & 0.86(97) & 0.0542(22) & 0.32 & 0.08 \\
        $F_\parallel$ & 23 & 5.724 & 0.87(98) & 0.172(10) & 0.18 & 0.17 & $F_\parallel$ & 114 & 5.829 & 0.82(97) & 0.0545(22) & 0.34 & 0.09 \\
        $F^\prime_0$ & 236 & 5.724 & 1.01(96) & 0.1635(66) & 0.34 & 0.91 & $F^\prime_0$ & 644 & 5.829 & 0.86(97) & 0.0502(23) & 0.28 & 0.91 \\
        $F^\prime_t$ & 236 & 5.279 & 0.90(96) & 0.1679(69) & 0.32 & 0.88 & $F^\prime_t$ & 644 & 5.366 & 0.88(97) & 0.0499(23) & 0.28 & 0.89 \\
        $F_\perp^T$ & 134 & 5.325 & 0.99(98) & 0.176(10) & 0.23 & 0.15 & $F_\perp^T$ & 602 & 5.415 & 0.90(97) & 0.0538(21) & 0.32 & 0.04 \\
        $F_\parallel^T$ & 134 & 5.724 & 0.97(98) & 0.177(10) & 0.24 & 0.15 & $F_\parallel^T$ & 602 & 5.829 & 0.84(97) & 0.0543(21) & 0.33 & 0.05 \\
        $F_0^{T\prime}$ & 30 & 5.724 & 0.51(95) & 0.1657(59) & 0.37 & 1.69 & $F_0^{T\prime}$ & 117 & 5.829 & 0.87(98) & 0.0504(23) & 0.27 & 1.00 \\
        \midrule
        \multicolumn{7}{c|}{$B_s^0\to K^-\pi^+$} & \multicolumn{7}{c}{$B_s^0\to K^+K^-$} \\
        \midrule
        $F_\perp$ & 63 & 5.325 & 0.88(98) & 0.0540(25) & 0.27 & 0.14 & $F_\perp$ & 905 & 5.415 & 0.88(97) & 0.00427(17) & 0.30 & 0.01 \\
        $F_\parallel$ & 65 & 5.724 & 0.90(98) & 0.0549(25) & 0.26 & 0.15 & $F_\parallel$ & 906 & 5.829 & 0.85(97) & 0.00430(17) & 0.30 & 0.02 \\
        $F^\prime_0$ & 328 & 5.724 & 0.89(99) & 0.0488(28) & 0.22 & 0.94 & $F^\prime_0$ & 1964 & 5.829 & 0.86(98) & 0.00415(20) & 0.24 & 0.41 \\
        $F^\prime_t$ & 328 & 5.279 & 0.90(99) & 0.0485(28) & 0.22 & 0.94 & $F^\prime_t$ & 1964 & 5.366 & 0.88(98) & 0.00412(20) & 0.25 & 0.40 \\
        $F_\perp^T$ & 338 & 5.325 & 0.94(98) & 0.0537(27) & 0.25 & 0.08 & $F_\perp^T$ & 4780 & 5.415 & 0.91(97) & 0.00425(17) & 0.30 & 0.01 \\
        $F_\parallel^T$ & 338 & 5.724 & 0.89(98) & 0.0544(26) & 0.27 & 0.09 & $F_\parallel^T$ & 4780 & 5.829 & 0.87(97) & 0.00428(17) & 0.31 & 0.01 \\
        $F_0^{T\prime}$ & 61 & 5.724 & 0.92(99) & 0.0471(27) & 0.22 & 1.01 & $F_0^{T\prime}$ & 363 & 5.829 & 0.82(98) & 0.00418(21) & 0.24 & 0.42 \\
        \bottomrule
    \end{tabular}%
    }
    \caption{PQCD values $F_i(m_R,0)$, pole masses in units of GeV, and fitted dimensionless parameters for the six transition channels, where $\rho\equiv\rho_{a_i c_i}$ is the correlation coefficient. Uncertainties in the last quoted digits are given in the parentheses.}
    \label{tab:fit_para}
\end{table}

The fitted coefficients $c_i$, about $0.17$, $0.05$ and $0.004$ for the $\pi\pi$, $K\pi$ and $K\bar{K}$ channels,  respectively, are more tightly constrained, with relative uncertainties of approximately $5\%$ under the adopted fitting prescription. These uncertainties are conditional on the fixed inputs and resonance parameters. The hierarchy among the above $c_i$ mainly reflects the different peak normalizations of the corresponding resonance line shapes. The similar values of $c_i$ in the $B_u^+$ and $B_d^0$ decays indicate the comparable normalization for the associated form factors, consistent with the approximate isospin relations among the corresponding PQCD inputs.

Appendix~\ref{sec:C} also displays the form-factor profiles: the $q^2$ dependence at $\omega_1=m_R$, the invariant-mass dependence at $q^2=0$, and the joint dependence on both $q^2$ and $\omega_1$. The shaded bands in the one-dimensional plots are obtained by the linear propagation of the correlated uncertainties in $(a_i,c_i)$, which represent conditional fit uncertainties with the PQCD values, pole masses, and resonance parameters being fixed.
\section{Observables for four-body semileptonic decays}\label{sec:sec4}
\subsection{Branching fractions of \texorpdfstring{$B\to P_1P_2\ell^+\ell^-$}{B to P1 P2 ll}}
\begin{table}[htbp]
    \centering
    \setlength{\tabcolsep}{3pt}
    \resizebox{\textwidth}{!}{
    \begin{tabular}{lrrrrrr}
    \toprule
    \multicolumn{1}{c}{Observable} &
    \multicolumn{1}{c}{$[q^2_{\min},4]$} &
    \multicolumn{1}{c}{$[4,8]$} &
    \multicolumn{1}{c}{$[8,12]$} &
    \multicolumn{1}{c}{$[12,16]$} &
    \multicolumn{1}{c}{$[16,q^2_{\max}]$} &
    \multicolumn{1}{c}{Total} \\
    \midrule
    \multicolumn{7}{c}{$B_u^+\to\pi^+\pi^0\ell^+\ell^-$} \\
    \midrule
    \qquad $\mathcal{B}_e\,(10^{-8})$ & $1.55\pm0.09$ & $0.89\pm0.10$ & $1.06\pm0.16$ & $1.20\pm0.25$ & $1.07\pm0.30$ & $5.77\pm0.82$ \\
    \qquad $\mathcal{B}_\mu\,(10^{-8})$ & $0.93\pm0.07$ & $0.89\pm0.10$ & $1.06\pm0.16$ & $1.20\pm0.24$ & $1.07\pm0.30$ & $5.15\pm0.82$ \\
    \qquad $R_{\mu/e}$ & $0.60\pm0.02$ & $1.00\pm0.00$ & $1.00\pm0.00$ & $1.00\pm0.00$ & $1.00\pm0.00$ & $0.89\pm0.02$ \\
    \qquad $A_{\mathrm{CP}}^e(\%)$ & $4.61\pm0.36$ & $4.36\pm0.02$ & $1.28\pm0.01$ & $0.58\pm0.01$ & $0.46\pm0.02$ & $2.35\pm0.19$ \\
    \qquad $A_{\mathrm{CP}}^\mu(\%)$ & $7.42\pm0.32$ & $4.36\pm0.02$ & $1.28\pm0.01$ & $0.58\pm0.01$ & $0.46\pm0.02$ & $2.59\pm0.24$ \\
    \midrule
    \multicolumn{7}{c}{$B_u^+\to K^0\pi^+ \ell^+\ell^-$} \\
    \midrule
    \qquad $\mathcal{B}_e\,(10^{-7})$ & $3.26\pm0.17$ & $1.70\pm0.19$ & $2.07\pm0.28$ & $2.34\pm0.42$ & $1.34\pm0.30$ & $10.70\pm1.24$ \\
    \qquad $\mathcal{B}_\mu\,(10^{-7})$ & $1.68\pm0.12$ & $1.70\pm0.18$ & $2.07\pm0.28$ & $2.34\pm0.42$ & $1.34\pm0.30$ & $9.13\pm1.23$ \\
    \qquad $R_{\mu/e}$ & $0.52\pm0.02$ & $1.00\pm0.00$ & $1.00\pm0.00$ & $1.00\pm0.00$ & $1.00\pm0.00$ & $0.85\pm0.02$ \\
    \qquad $A_{\mathrm{CP}}^e(\%)$ & $-0.16\pm0.02$ & $-0.19\pm0.00$ & $-0.06\pm0.00$ & $-0.03\pm0.00$ & $-0.02\pm0.00$ & $-0.10\pm0.01$ \\
    \qquad $A_{\mathrm{CP}}^\mu(\%)$ & $-0.30\pm0.02$ & $-0.19\pm0.00$ & $-0.06\pm0.00$ & $-0.03\pm0.00$ & $-0.02\pm0.00$ & $-0.11\pm0.01$ \\
    \midrule
    \multicolumn{7}{c}{$B_d^0\to\pi^+\pi^-\ell^+\ell^-$} \\
    \midrule
    \qquad $\mathcal{B}_e\,(10^{-8})$ & $0.72\pm0.04$ & $0.41\pm0.05$ & $0.48\pm0.07$ & $0.55\pm0.11$ & $0.48\pm0.14$ & $2.64\pm0.38$ \\
    \qquad $\mathcal{B}_\mu\,(10^{-8})$ & $0.43\pm0.03$ & $0.41\pm0.05$ & $0.48\pm0.07$ & $0.55\pm0.11$ & $0.48\pm0.14$ & $2.36\pm0.37$ \\
    \qquad $R_{\mu/e}$ & $0.60\pm0.02$ & $1.00\pm0.00$ & $1.00\pm0.00$ & $1.00\pm0.00$ & $1.00\pm0.00$ & $0.89\pm0.02$ \\
    \qquad $A_{\mathrm{CP}}^e(\%)$ & $4.65\pm0.36$ & $4.36\pm0.02$ & $1.28\pm0.01$ & $0.58\pm0.01$ & $0.47\pm0.02$ & $2.38\pm0.19$ \\
    \qquad $A_{\mathrm{CP}}^\mu(\%)$ & $7.49\pm0.32$ & $4.36\pm0.02$ & $1.28\pm0.01$ & $0.58\pm0.01$ & $0.47\pm0.02$ & $2.63\pm0.24$ \\
    \midrule
    \multicolumn{7}{c}{$B_d^0\to K^+\pi^- \ell^+\ell^-$} \\
    \midrule
    \qquad $\mathcal{B}_e\,(10^{-7})$ & $3.12\pm0.16$ & $1.63\pm0.18$ & $1.98\pm0.27$ & $2.23\pm0.40$ & $1.28\pm0.29$ & $10.20\pm1.19$ \\
    \qquad $\mathcal{B}_\mu\,(10^{-7})$ & $1.61\pm0.12$ & $1.63\pm0.18$ & $1.98\pm0.27$ & $2.23\pm0.40$ & $1.28\pm0.29$ & $8.73\pm1.18$ \\
    \qquad $R_{\mu/e}$ & $0.52\pm0.02$ & $1.00\pm0.00$ & $1.00\pm0.00$ & $1.00\pm0.00$ & $1.00\pm0.00$ & $0.85\pm0.02$ \\
    \qquad $A_{\mathrm{CP}}^e(\%)$ & $-0.16\pm0.02$ & $-0.19\pm0.00$ & $-0.06\pm0.00$ & $-0.03\pm0.00$ & $-0.02\pm0.00$ & $-0.10\pm0.01$ \\
    \qquad $A_{\mathrm{CP}}^\mu(\%)$ & $-0.31\pm0.02$ & $-0.19\pm0.00$ & $-0.06\pm0.00$ & $-0.03\pm0.00$ & $-0.02\pm0.00$ & $-0.11\pm0.01$ \\
    \midrule
    \multicolumn{7}{c}{$B_s^0\to K^-\pi^+ \ell^+\ell^-$} \\
    \midrule
    \qquad $\mathcal{B}_e\,(10^{-8})$ & $0.40\pm0.02$ & $0.18\pm0.02$ & $0.24\pm0.03$ & $0.29\pm0.05$ & $0.24\pm0.05$ & $1.34\pm0.16$ \\
    \qquad $\mathcal{B}_\mu\,(10^{-8})$ & $0.20\pm0.02$ & $0.18\pm0.02$ & $0.24\pm0.03$ & $0.29\pm0.05$ & $0.24\pm0.05$ & $1.14\pm0.16$ \\
    \qquad $R_{\mu/e}$ & $0.49\pm0.02$ & $1.00\pm0.00$ & $1.00\pm0.00$ & $1.00\pm0.00$ & $1.00\pm0.00$ & $0.85\pm0.02$ \\
    \qquad $A_{\mathrm{CP}}^e(\%)$ & $2.78\pm0.39$ & $4.25\pm0.04$ & $1.29\pm0.01$ & $0.59\pm0.01$ & $0.50\pm0.01$ & $1.84\pm0.15$ \\
    \qquad $A_{\mathrm{CP}}^\mu(\%)$ & $5.49\pm0.51$ & $4.25\pm0.04$ & $1.29\pm0.01$ & $0.59\pm0.01$ & $0.50\pm0.01$ & $2.14\pm0.18$ \\
    \midrule
    \multicolumn{7}{c}{$B_s^0\to K^+K^-   \ell^+\ell^-$} \\
    \midrule
    \qquad $\mathcal{B}_e\,(10^{-7})$ & $1.18\pm0.06$ & $0.64\pm0.07$ & $0.77\pm0.11$ & $0.86\pm0.15$ & $0.44\pm0.09$ & $3.89\pm0.44$ \\
    \qquad $\mathcal{B}_\mu\,(10^{-7})$ & $0.63\pm0.05$ & $0.64\pm0.07$ & $0.77\pm0.11$ & $0.86\pm0.15$ & $0.44\pm0.09$ & $3.34\pm0.44$ \\
    \qquad $R_{\mu/e}$ & $0.53\pm0.02$ & $1.00\pm0.00$ & $1.00\pm0.00$ & $1.00\pm0.00$ & $1.00\pm0.00$ & $0.86\pm0.02$ \\
    \qquad $A_{\mathrm{CP}}^e(\%)$ & $-0.18\pm0.02$ & $-0.19\pm0.00$ & $-0.06\pm0.00$ & $-0.03\pm0.00$ & $-0.02\pm0.00$ & $-0.10\pm0.01$ \\
    \qquad $A_{\mathrm{CP}}^\mu(\%)$ & $-0.32\pm0.02$ & $-0.19\pm0.00$ & $-0.06\pm0.00$ & $-0.03\pm0.00$ & $-0.02\pm0.00$ & $-0.12\pm0.01$ \\
    \bottomrule
    \end{tabular}
    }
    \caption{The four-body semileptonic decay branching fractions, $R_{\mu/e}$, and direct CP asymmetries integrated over various $q^2$ bins, together with the corresponding total results. The integration ranges of the two-meson invariant masses are chosen as $0.30<m_{\pi\pi}<1.10~\mathrm{GeV}$, $0.75<m_{K\pi}<1.20~\mathrm{GeV}$ and $0.99<m_{K\bar{K}}<1.05~\mathrm{GeV}$.}
    \label{tab:br_4body}
\end{table}
We present our predictions for the branching fractions, lepton-flavor ratios $R_{\mu/e}$, and direct CP asymmetries of the six four-body semileptonic $B$ meson decays in Table~\ref{tab:br_4body}. The results are from the integration over five dilepton invariant-mass bins, with the lower limit set by the physical threshold $q^2_{\min}=4m_\ell^2$ for each lepton species. The meson-pair invariant-mass windows $0.30<m_{\pi\pi}<1.10~\mathrm{GeV}$, $0.75<m_{K\pi}<1.20~\mathrm{GeV}$ and $0.99<m_{K\bar K}<1.05~\mathrm{GeV}$ are chosen to cover the dominant $P$-wave resonances. The total branching fractions exhibit a clear hierarchy: those of the $B_u^+\to K^0\pi^+\ell^+\ell^-$ and $B_d^0\to K^+\pi^-\ell^+\ell^-$ channels reach $10^{-6}$, followed by the $B_s^0\to K^+K^-\ell^+\ell^-$ one at a few times $10^{-7}$, while the two $\pi\pi$ channels and $B_s^0\to K^-\pi^+\ell^+\ell^-$ have branching fractions of order $10^{-8}$. The theoretical uncertainties of the branching fractions increase generally towards larger $q^2$, arriving at about  $30\%$ in the highest bin. The uncertainties of the total branching fractions are roughly $15\%$. 

The largest electron--muon differences come from the lowest $q^2$ bin, where $R_{\mu/e}$ ranges from
$0.49$ to $0.60$ among the six channels.
These differences are mainly driven by the virtual-photon enhancement at low $q^2$ and the different lepton thresholds. The region $4m_e^2<q^2<4m_\mu^2$ is relevant only to the electron mode, while the muon rate is suppressed by phase space near its threshold.
Since the two modes are integrated over different physical domains in this bin, their branching-fraction
ratio need not be close to unity even for lepton-universal interactions.
For $q^2\geq4~\mathrm{GeV}^2$, the ratios in all six channels round to $1.00$ at the quoted precision,
indicating that lepton-mass effects are minor away from the thresholds.
Nevertheless, the lowest bin contributes approximately $30\%$ of the total electron branching fraction, 
and substantially affects the integrated ratios; the total ratios are $0.89\pm0.02$ for the two $\pi\pi$ modes, and $0.85\pm0.02$ for both $B_u^+\to K^0\pi^+\ell^+\ell^-$ and $B_d^0\to K^+\pi^-\ell^+\ell^-$. The two $B_s^0$ modes yield $0.85\pm0.02$ for $K^-\pi^+$ and $0.86\pm0.02$ for $K^+K^-$. The deficits around $15\%$ relative to unity are thus mainly attributed to the lowest bin.

The direct CP asymmetries disclose a distinct channel dependence. The two $\pi\pi$ channels and $B_s^0\to K^-\pi^+\ell^+\ell^-$ have positive total asymmetries. The electron modes in the charged and neutral $B\to \pi\pi$ decays give  $A_{\mathrm{CP}}^e=(2.35\pm0.19)\%$ and $A_{\mathrm{CP}}^e=(2.38\pm0.19)\%$, respectively, and the corresponding muon-mode values are $A_{\mathrm{CP}}^\mu=(2.59\pm0.24)\%$ and $A_{\mathrm{CP}}^\mu=(2.63\pm0.24)\%$. The asymmetries in $B_s^0\to K^-\pi^+\ell^+\ell^-$ are somewhat lower, namely, $(1.84\pm0.15)\%$ for the electron mode and $(2.14\pm0.18)\%$ for the muon mode. In contrast, the other three channels reveal small negative total asymmetries:  $(-0.10\pm0.01)\%$ in all the three electron modes, $(-0.11\pm0.01)\%$ for the two $B\to K\pi$ channels and $(-0.12\pm0.01)\%$ for $B_s^0\to K^+K^-$ in the muon modes. The above pattern indicates that the largest absolute CP asymmetries occur in the two lowest $q^2$ bins and decrease substantially at higher $q^2$. The muon-mode asymmetries are larger in magnitude than their electron counterparts in the lowest bin, whereas the two lepton species give nearly identical results for $q^2\geq4~\mathrm{GeV}^2$. In other words, the lepton-species dependence of the integrated CP asymmetries is also concentrated in the low-$q^2$ region.

In addition, the LHCb measured the  $B_d^0\to\pi^+\pi^-\mu^+\mu^-$ branching fraction~\cite{LHCb:2014yov}, attaining $(2.11\pm0.56)\times10^{-8}$ in the range $0.5<m_{\pi\pi}<1.3~\mathrm{GeV}$ and with muon pairs that do not originate from a resonance. Our prediction $(2.34\pm0.36)\times10^{-8}$ in the same condition is consistent with this measurement. The analysis evinces that our theoretical setup offers a numerically stable description of the semileptonic decays $B\to P_1P_2\ell_1\ell_2$ across the entire physical phase space. The obvious agreement with existing data encourages ongoing and upcoming PQCD applications at the high-luminosity frontier.

\begin{table}[htbp]
  \centering
  \begin{tabular*}{\textwidth}{@{\extracolsep{\fill}}lll@{}}
    \toprule
    Decay mode & Source & $\mathcal B\ [10^{-7}]$ \\
    \midrule
$B_u^+\to\rho^+\mu^+\mu^-$ & \textbf{This work} & $0.515\pm0.082$ \\
 & PDG~\cite{ParticleDataGroup:2026mpi} & $<3.81$ \\
\addlinespace[0.5em]
$B_u^+\to K^{*+}\mu^+\mu^-$ & \textbf{This work} & $13.7\pm1.8$ \\
 & LHCb~\cite{LHCb:2014cxe} & $9.24\pm0.93\pm0.67$ \\
 & Belle~\cite{Belle:2019oag} & $12^{+9}_{-7}\pm2$ \\
 & PDG~\cite{ParticleDataGroup:2026mpi} & $9.6\pm1.0$ \\
\addlinespace[0.5em]
$B_d^0\to\rho^0\mu^+\mu^-$ & \textbf{This work} & $0.236\pm0.037$ \\
 & LHCb~\cite{LHCb:2014yov} & $0.198\pm0.053$ \\
 & PDG~\cite{ParticleDataGroup:2026mpi} & $<4.55$ \\
\addlinespace[0.5em]
$B_d^0\to K^{*0}\mu^+\mu^-$ & \textbf{This work} & $13.1\pm1.8$ \\
 & CDF~\cite{CDF:2011grz} & $10.6\pm1.4\pm0.9$ \\
 & Belle II~\cite{Belle-II:2022fky} & $11.9\pm3.1^{+0.8}_{-0.7}$ \\
 & Belle~\cite{Belle:2019oag} & $19^{+6}_{-5}\pm3$ \\
 & BaBar~\cite{BaBar:2012mrf} & $10.2^{+1.4}_{-1.3}\pm0.5$ \\
 & PDG~\cite{ParticleDataGroup:2026mpi} & $9.4\pm0.5$ \\
\addlinespace[0.5em]
$B_s^0\to\bar{K}^{*0}\mu^+\mu^-$ & \textbf{This work} & $0.171\pm0.024$ \\
 & LHCb~\cite{LHCb:2018rym} & $0.29\pm0.10\pm0.02\pm0.03$ \\
 & PQCD~\cite{Jin:2020jtu} & $0.317^{+0.089}_{-0.071}\pm0.032$ \\
 & PQCD+LQCD~\cite{Jin:2020jtu} & $0.248^{+0.050}_{-0.043}\pm0.025$ \\
 & LCSR~\cite{Kindra:2018ayz} & $0.2849\pm0.0719$ \\
 & LCSR+LQCD~\cite{Kindra:2018ayz} & $0.3356\pm0.0814$ \\
 & CCQM~\cite{Issadykov:2022imz} & $0.236\pm0.057$ \\
 & PDG~\cite{ParticleDataGroup:2026mpi} & $0.29\pm0.11$ \\
\addlinespace[0.5em]
$B_s^0\to\phi\mu^+\mu^-$ & \textbf{This work} & $6.68\pm0.87$ \\
 & CDF~\cite{CDF:2011grz} & $14.4\pm3.3\pm4.6$ \\
 & LHCb~\cite{LHCb:2021zwz} & $8.14\pm0.47$ \\
 & PDG~\cite{ParticleDataGroup:2026mpi} & $8.2\pm0.4$ \\
    \bottomrule
  \end{tabular*}
  \caption{Experimental data and theoretical predictions for the
    branching fractions (in units of $10^{-7}$) of the three-body semileptonic $B$ meson decays, where the uncertainties are
    quoted from the specified references.}
  \label{tab:br_3body_compare}
\end{table}


Table~\ref{tab:br_3body_compare} compares selected theoretical predictions with the three-body branching fractions extracted from the available measurements and PDG values.
\begin{itemize}
    \item The result $(2.36\pm0.37)\times10^{-8}$ for the $B_d^0\to\rho^0\mu^+\mu^-$ branching fraction matches the LHCb data $(1.98\pm0.53)\times10^{-8}$ with a $0.6\sigma$ difference. Those for the charged and neutral $\rho$ modes are below the quoted PDG upper limits: their central values amount to $14\%$ and $5\%$ of the respective bounds, so they impose only weak constraints on the predicted rates.
    \item The central values of the predicted $B_u^+\to K^{*+}\mu^+\mu^-$ and $B_d^0\to K^{*0}\mu^+\mu^-$ branching fractions $(1.37\pm0.18)\times10^{-6}$ and $(1.31\pm0.18)\times10^{-6}$, respectively, exceed the corresponding PDG values by $43\%$ and $39\%$, making about $2.0\sigma$ differences.
    The charged-mode prediction exceeds the LHCb central value by $2.1\sigma$. The neutral-mode outcome is close to the Belle II central value. The larger uncertainties of several individual measurements allow a relatively broad range of this branching fraction.
    \item The result $(1.71\pm0.24)\times10^{-8}$ for $B_s^0\to\bar K^{*0}\mu^+\mu^-$ is $41\%$ below the common central value of the LHCb measurement and the quoted PDG result, i.e., with a $1.1\sigma$ deviation. Our central value also lies below all the theoretical estimates listed in the table. The combinations of their quoted uncertainties imply nominal differences from our prediction ranging from $1.1\sigma$ to $1.9\sigma$.
    \item The result $(6.68\pm0.87)\times10^{-7}$ for  $B_s^0\to\phi\mu^+\mu^-$  is $19\%$ below the PDG central value and $18\%$ below the LHCb one, i.e., with $1.6\sigma$ and $1.5\sigma$ differences, respectively.
\end{itemize}
Hence, the integrated-rate comparison manifests a channel-dependent pattern: the $B_u^+\to K^{*+}$ and $B_d^0\to K^{*0}$ predictions are above the PDG central values, whereas the two $B_s^0$ results are below them. Among the comparisons with the measured rates and PDG values, the largest deviation at $2.1\sigma$ appears between the $B_u^+\to K^{*+}$ outcome and the LHCb data.

\begin{table}[htbp]
    \centering
    \begin{tabular}{lll}
    \toprule
    Modes & Source & $\mathcal{B}[10^{-7}]$ \\
    \midrule
    {$B_u^+\to K^{*+}e^+e^-$}       & This work                            & $2.75\pm0.26$          \\
    {$B_u^+\to K^{*+}\mu^+\mu^-$}   & This work                            & $2.75\pm0.26$          \\
    {$B_u^+\to K^{*+}\ell^+\ell^-$} & PDG~\cite{ParticleDataGroup:2026mpi} & $1.72^{+0.40}_{-0.32}$ \\
    \midrule
    {$B_d^0\to K^{*0}e^+e^-$}       & This work                            & $2.64\pm0.25$          \\
    {$B_d^0\to K^{*0}\mu^+\mu^-$}   & This work                            & $2.63\pm0.25$          \\
    {$B_d^0\to K^{*0}\ell^+\ell^-$} & PDG~\cite{ParticleDataGroup:2026mpi} & $1.74\pm0.11$          \\
    \midrule
    {$B_s^0\to\phi e^+e^-$}         & This work                            & $1.39\pm0.14$          \\
    {$B_s^0\to\phi\mu^+\mu^-$}      & This work                            & $1.38\pm0.14$          \\
    {$B_s^0\to\phi\ell^+\ell^-$}    & PDG~\cite{ParticleDataGroup:2026mpi} & $1.44\pm0.11$          \\
    \bottomrule
    \end{tabular}
    \caption{Experimental data and theoretical predictions for the branching fractions (in units of $10^{-7}$) of the three-body semileptonic $B$ meson decays in the $1.0<q^2<6.0\text{ GeV}^2$ region.}
    \label{tab:br_3body_bins}
\end{table}

Table~\ref{tab:br_3body_bins} collects the partial branching fractions of the three-body semileptonic $B$ meson decays in the interval $1.0<q^2<6.0~\mathrm{GeV}^2$. The electron and muon modes have very similar results: $(2.75\pm0.26)\times10^{-7}$ for $B_u^+\to K^{*+}\ell^+\ell^-$, $(2.64\pm0.25)\times10^{-7}$ and $(2.63\pm0.25)\times10^{-7}$ for $B_d^0\to K^{*0}\ell^+\ell^-$, and $(1.39\pm0.14)\times10^{-7}$ and $(1.38\pm0.14)\times10^{-7}$ for $B_s^0\to\phi\ell^+\ell^-$. The distinctions between the central values listed above are less than $1\%$, implying tiny lepton-mass effects in this $q^2$ interval.

The predicted $B_u^+\to K^{*+}\mu^+\mu^-$ and $B_d^0\to K^{*0}\mu^+\mu^-$ partial branching fractions are $60\%$ and $51\%$ above the corresponding PDG central values, respectively, whereas the $\phi$ prediction is $4\%$ lower. They mark $2.2\sigma$, $3.3\sigma$ and $0.3\sigma$ deviations, respectively, as the quoted uncertainties are combined in quadrature. The upper PDG uncertainty for the  $K^{*+}$ mode is used in the comparison, because our result lies above its central value. The electron-mode comparisons lead to the same deviations. The largest  difference in this interval resides in the $K^{*0}$ channel. The $\phi$ predictions are close to the PDG value.
    
The muon-mode results in Tables~\ref{tab:br_3body_compare} and \ref{tab:br_3body_bins} reveal that the interval $1.0<q^2<6.0~\mathrm{GeV}^2$ accounts for $20.1\%$, $20.1\%$ and $20.7\%$ of the integrated branching fractions for the $K^{*+}$, $K^{*0}$ and $\phi$ modes, respectively. The ratios constructed from the corresponding tabulated PDG central values range from $17.6\%$ to $18.5\%$. The predicted partial-to-total fractions are greater than the corresponding PDG fractions by $2.2\%$, $1.6\%$ and $3.1\%$, respectively.

In summary, the two tables show the agreement with the measured neutral $\rho$ rate and higher $K^*$ predictions relative to the PDG values. The largest difference at $3.3\sigma$ in these branching-fraction comparisons resides in the partial $B_d^0\to K^{*0}\ell^+\ell^-$ rate. The two integrated $B_s^0$ rates are below the experimental data, while the partial $\phi$ rate differs from the PDG one by only $0.3\sigma$.
\subsection{Angular observables of \texorpdfstring{$B\to P_1P_2\ell^+\ell^-$}{B to P1 P2 ll}}
To facilitate comparison with the LHCb and CMS measurements, we derive the angular observables by integrating the invariant masses over the same ranges as those in the corresponding experimental analyses. We neglect the masses of the final-state leptons and exclude long-distance contributions in the vicinity of resonances such as $J/\psi$ and $\psi(2S)$. The observables defined in this work are related to those reported by the LHCb~\cite{LHCb:2025mqb} and CMS~\cite{CMS:2024atz} collaborations through
\begin{align}
    P_{4}'=-2P_{4}^{\prime\,\mathrm{LHCb}},\quad
    P_{5}'=-P_{5}^{\prime\,\mathrm{LHCb}},\quad
    P_{8}'=2P_{8}^{\prime\,\mathrm{LHCb}},\quad
    P_{4,5,6,8}'=-P_{4,5,6,8}^{\prime\,\mathrm{CMS}},
\end{align}
while the definitions of the remaining observables are identical. Tables~\ref{tab:obs_LHCb} and~\ref{tab:obs_CMS} compare our predictions with the LHCb and CMS data in their respective $q^2$ bins and angular conventions, where theoretical uncertainties and experimental statistical and systematic uncertainties have been added in quadrature. For asymmetric uncertainties, we take the side pointing towards the central values. The quoted deviations are from individual Gaussian estimates, and correlations among observables and bins are not taken into account. The complete results for the angular observables involved in $B_u^+$, $B_d^0$ and $B_s^0$ meson decays are collected in Tables~\ref{tab:obs_bu},~\ref{tab:obs_bd} and~\ref{tab:obs_bs}, respectively, of Appendix~\ref{sec:D}.
\begin{table}[htbp]
    \centering
    \renewcommand{\arraystretch}{1.3}
    \resizebox{\textwidth}{!}{
    \begin{tabular}{lcclcc}
    \toprule
    $q^2\in[1.1,2.5]$ & This work & LHCb
    & $q^2\in[2.5,4.0]$ & This work & LHCb \\
    \midrule
    $F_L$
    & $\phantom{\pm}0.876\pm0.013$
    & $\cdots$
    & $F_L$
    & $\phantom{\pm}0.900\pm0.011$
    & $\cdots$ \\
    $A_{\rm FB}$
    & $-0.083\pm0.008$
    & $-0.196\pm0.028\pm0.007$
    & $A_{\rm FB}$
    & $-0.014\pm0.007$
    & $-0.118^{+0.025}_{-0.026}{}^{+0.005}_{-0.006}$ \\
    $P_1$
    & $-0.001\pm0.060$
    & $-0.266^{+0.203}_{-0.202}{}^{+0.043}_{-0.044}$
    & $P_1$
    & $\phantom{\pm}0.002\pm0.057$
    & $\phantom{\pm}0.473\pm0.252\pm0.031$ \\
    $P_2$
    & $-0.445\pm0.002$
    & $-0.348\pm0.054{}^{+0.027}_{-0.026}$
    & $P_2$
    & $-0.092\pm0.050$
    & $-0.307^{+0.076}_{-0.077}{}^{+0.020}_{-0.026}$ \\
    $P_3$
    & $(0.056\pm0.883)\times10^{-3}$
    & $\phantom{\pm}0.081\pm0.081\pm0.007$
    & $P_3$
    & $(0.067\pm1.200)\times10^{-3}$
    & $\phantom{\pm}0.027^{+0.153}_{-0.158}{}^{+0.039}_{-0.050}$ \\
    $P'_4$
    & $\phantom{\pm}0.007\pm0.028$
    & $-0.005\pm0.081\pm0.014$
    & $P'_4$
    & $-0.321\pm0.033$
    & $-0.432^{+0.122}_{-0.117}{}^{+0.019}_{-0.018}$ \\
    $P'_5$
    & $\phantom{\pm}0.089\pm0.057$
    & $\phantom{\pm}0.441\pm0.074\pm0.007$
    & $P'_5$
    & $-0.595\pm0.069$
    & $-0.209\pm0.091\pm0.016$ \\
    $P'_6$
    & $-0.034\pm0.001$
    & $-0.212\pm0.078\pm0.005$
    & $P'_6$
    & $-0.026\pm0.002$
    & $-0.232\pm0.095\pm0.006$ \\
    $P'_8$
    & $(-1.155\pm0.035)\times10^{-2}$
    & $-0.083\pm0.086\pm0.006$
    & $P'_8$
    & $(-0.875\pm0.051)\times10^{-2}$
    & $\phantom{\pm}0.026\pm0.102\pm0.004$ \\
    \midrule
    $q^2\in[4.0,6.0]$ & This work & LHCb
    & $q^2\in[6.0,8.0]$ & This work & LHCb \\
    \midrule
    $F_L$
    & $\phantom{\pm}0.846\pm0.020$
    & $\cdots$
    & $F_L$
    & $\phantom{\pm}0.769\pm0.033$
    & $\cdots$ \\
    $A_{\rm FB}$
    & $\phantom{\pm}0.071\pm0.014$
    & $\phantom{\pm}0.034\pm0.019\pm0.003$
    & $A_{\rm FB}$
    & $\phantom{\pm}0.155\pm0.025$
    & $\phantom{\pm}0.144\pm0.018\pm0.002$ \\
    $P_1$
    & $\phantom{\pm}0.011\pm0.095$
    & $-0.173\pm0.149\pm0.013$
    & $P_1$
    & $\phantom{\pm}0.025\pm0.117$
    & $-0.368^{+0.131}_{-0.115}{}^{+0.025}_{-0.019}$ \\
    $P_2$
    & $\phantom{\pm}0.307\pm0.028$
    & $\phantom{\pm}0.073\pm0.041\pm0.008$
    & $P_2$
    & $\phantom{\pm}0.448\pm0.011$
    & $\phantom{\pm}0.244\pm0.030\pm0.004$ \\
    $P_3$
    & $(0.039\pm0.859)\times10^{-3}$
    & $\phantom{\pm}0.125^{+0.085}_{-0.089}{}^{+0.008}_{-0.014}$
    & $P_3$
    & $(-0.028\pm0.863)\times10^{-3}$
    & $-0.123\pm0.066\pm0.007$ \\
    $P'_4$
    & $-0.445\pm0.029$
    & $-0.449\pm0.080\pm0.007$
    & $P'_4$
    & $-0.477\pm0.031$
    & $-0.489\pm0.054\pm0.005$ \\
    $P'_5$
    & $-0.888\pm0.059$
    & $-0.479\pm0.073\pm0.007$
    & $P'_5$
    & $-0.983\pm0.061$
    & $-0.586\pm0.055\pm0.006$ \\
    $P'_6$
    & $-0.015\pm0.001$
    & $-0.198\pm0.075\pm0.005$
    & $P'_6$
    & $-0.008\pm0.001$
    & $-0.150\pm0.061\pm0.003$ \\
    $P'_8$
    & $(-0.515\pm0.046)\times10^{-2}$
    & $-0.028\pm0.078\pm0.001$
    & $P'_8$
    & $(0.363\pm0.048)\times10^{-2}$
    & $-0.139\pm0.066{}^{+0.008}_{-0.007}$ \\
    \bottomrule
    \end{tabular}
    }
    \caption{Comparison of the predicted CP-averaged angular observables with the LHCb data~\cite{LHCb:2025mqb} for $B\to K^{*}(\to K\pi)\mu^+\mu^-$ in various $q^2$ bins.}
    \label{tab:obs_LHCb}
\end{table}
\begin{table}[htbp]
    \centering
    \renewcommand{\arraystretch}{1.3}
    \resizebox{\textwidth}{!}{
    \begin{tabular}{lcclcc}
    \toprule
    $q^2\in[1.1,2.0]$ & This work & CMS
    & $q^2\in[2.0,4.3]$ & This work & CMS \\
    \midrule
    $F_L$
    & $\phantom{\pm}0.861\pm0.014$
    & $\phantom{\pm}0.709^{+0.073}_{-0.054}\pm0.021$
    & $F_L$
    & $\phantom{\pm}0.899\pm0.011$
    & $\phantom{\pm}0.810^{+0.036}_{-0.030}\pm0.016$ \\
    $A_{\rm FB}$
    & $-0.093\pm0.009$
    & $\cdots$
    & $A_{\rm FB}$
    & $-0.018\pm0.007$
    & $\cdots$ \\
    $P_1$
    & $-0.002\pm0.066$
    & $\phantom{\pm}0.09^{+0.23}_{-0.20}\pm0.04$
    & $P_1$
    & $\phantom{\pm}0.003\pm0.054$
    & $-0.29^{+0.19}_{-0.21}\pm0.05$ \\
    $P_2$
    & $-0.445\pm0.010$
    & $-0.37^{+0.17}_{-0.13}\pm0.10$
    & $P_2$
    & $-0.120\pm0.048$
    & $-0.244^{+0.094}_{-0.077}\pm0.039$ \\
    $P_3$
    & $(0.050\pm0.774)\times10^{-3}$
    & $-0.05^{+0.21}_{-0.22}\pm0.04$
    & $P_3$
    & $(0.065\pm1.160)\times10^{-3}$
    & $-0.19^{+0.20}_{-0.22}\pm0.09$ \\
    $P'_4$
    & $\phantom{\pm}0.134\pm0.049$
    & $-0.44^{+0.29}_{-0.32}\pm0.11$
    & $P'_4$
    & $-0.588\pm0.066$
    & $-0.43^{+0.16}_{-0.19}\pm0.08$ \\
    $P'_5$
    & $\phantom{\pm}0.212\pm0.050$
    & $\phantom{\pm}0.36^{+0.17}_{-0.13}\pm0.03$
    & $P'_5$
    & $-0.540\pm0.069$
    & $-0.14^{+0.10}_{-0.09}\pm0.04$ \\
    $P'_6$
    & $\phantom{\pm}0.034\pm0.001$
    & $0.000^{+0.094}_{-0.097}\pm0.021$
    & $P'_6$
    & $\phantom{\pm}0.027\pm0.001$
    & $\phantom{\pm}0.108^{+0.075}_{-0.071}\pm0.018$ \\
    $P'_8$
    & $(2.360\pm0.072)\times10^{-2}$
    & $\phantom{\pm}0.16\pm0.37\pm0.11$
    & $P'_8$
    & $(1.790\pm0.098)\times10^{-2}$
    & $\phantom{\pm}0.73^{+0.18}_{-0.19}\pm0.06$ \\
    \midrule
    $q^2\in[4.3,6.0]$ & This work & CMS
    & $q^2\in[6.0,8.68]$ & This work & CMS \\
    \midrule
    $F_L$
    & $\phantom{\pm}0.841\pm0.021$
    & $\phantom{\pm}0.714^{+0.032}_{-0.030}\pm0.012$
    & $F_L$
    & $\phantom{\pm}0.757\pm0.036$
    & $\phantom{\pm}0.627\pm0.016\pm0.011$ \\
    $A_{\rm FB}$
    & $\phantom{\pm}0.078\pm0.015$
    & $\cdots$
    & $A_{\rm FB}$
    & $\phantom{\pm}0.165\pm0.026$
    & $\cdots$ \\
    $P_1$
    & $\phantom{\pm}0.012\pm0.097$
    & $-0.30^{+0.15}_{-0.17}\pm0.04$
    & $P_1$
    & $\phantom{\pm}0.028\pm0.121$
    & $-0.06\pm0.10\pm0.05$ \\
    $P_2$
    & $\phantom{\pm}0.325\pm0.027$
    & $\phantom{\pm}0.121^{+0.080}_{-0.076}\pm0.030$
    & $P_2$
    & $\phantom{\pm}0.453\pm0.010$
    & $\phantom{\pm}0.188^{+0.039}_{-0.040}\pm0.014$ \\
    $P_3$
    & $(0.038\pm0.839)\times10^{-3}$
    & $-0.03\pm0.14\pm0.08$
    & $P_3$
    & $(-0.038\pm1.210)\times10^{-3}$
    & $\phantom{\pm}0.099^{+0.092}_{-0.090}\pm0.014$ \\
    $P'_4$
    & $-0.901\pm0.058$
    & $-0.72^{+0.15}_{-0.16}\pm0.07$
    & $P'_4$
    & $-0.955\pm0.064$
    & $-0.95\pm0.10\pm0.06$ \\
    $P'_5$
    & $-0.902\pm0.059$
    & $-0.44\pm0.10\pm0.03$
    & $P'_5$
    & $-0.984\pm0.062$
    & $-0.495\pm0.067\pm0.023$ \\
    $P'_6$
    & $\phantom{\pm}0.014\pm0.001$
    & $\phantom{\pm}0.129^{+0.074}_{-0.071}\pm0.011$
    & $P'_6$
    & $\phantom{\pm}0.008\pm0.001$
    & $\phantom{\pm}0.010\pm0.052\pm0.016$ \\
    $P'_8$
    & $(0.994\pm0.091)\times10^{-2}$
    & $-0.01\pm0.22\pm0.04$
    & $P'_8$
    & $(-0.987\pm0.138)\times10^{-2}$
    & $\phantom{\pm}0.06\pm0.14\pm0.04$ \\
    \bottomrule
    \end{tabular}
    }
    \caption{Comparison of the predicted CP-averaged angular observables with the CMS data~\cite{CMS:2024atz} for $B\to K^{*}(\to K\pi)\mu^+\mu^-$ in various $q^2$ bins.}
    \label{tab:obs_CMS}
\end{table}

The predicted longitudinal polarization fractions first increase and then decrease with $q^2$ and remain above the CMS central values in all four bins. The differences reach $3.2\sigma$ in both $[4.3,6.0]\,{\rm GeV}^2$ and $[6.0,8.68]\,{\rm GeV}^2$. Both $A_{\rm FB}$ and $P_2$ flip sign between the second and third bins, consistent with the sign pattern observed by the LHCb. Nevertheless, the predicted forward-backward asymmetries $A_{\rm FB}$ are less negative than the LHCb measurements in the two lowest bins, with $3.8\sigma$ and $3.9\sigma$ deviations. For $P_2$, the largest differences occur in the highest bins, reaching $6.3\sigma$ from the LHCb data and $6.2\sigma$ from the CMS ones. The comparison with the LHCb data in $[4.0,6.0]\,{\rm GeV}^2$ exhibits a $4.7\sigma$ deviation. The above comparisons are related through $A_{\rm FB}=\frac{3}{2}(1-F_L)P_2$ in the massless-lepton limit with the conventional definitions for integrated angular coefficients.

For $P'_5$, all experimental central values lie above our predictions;  the deviations are $4.3\sigma$ and $4.8\sigma$ ($3.9\sigma$ and $5.2\sigma$) in the last two LHCb (CMS) bins. In particular, we predict $P'_5=-0.983\pm0.061$ ($P'_5=-0.984\pm0.062$) for the highest bin, compared with $-0.586\pm0.055\pm0.006$ ($-0.495\pm0.067\pm0.023$) from the LHCb (CMS). Despite the distinct bin boundaries, both measurements favor a smaller magnitude of $P'_5$. By contrast, the predicted observables $P'_4$ coincide with the data within $1.9\sigma$ throughout the considered region.

The results for $P_1$ and $P_3$ are close to zero, with all deviations below $2.3\sigma$ and $1.9\sigma$, respectively. For $P'_6$, the LHCb central values are systematically more negative than our predictions, making $2.2$--$2.4\sigma$ deviations, whereas the CMS comparisons exhibit deviations of $1.6\sigma$ at most. A localized difference appears in the CMS measurement of $P'_8$ in $[2.0,4.3]\,{\rm GeV}^2$, whose result $0.73^{+0.18}_{-0.19}\pm0.06$ differs from our prediction of $0.01790\pm0.00098$ by $3.6\sigma$.  The predictions match the CMS data  within $0.5\sigma$ in the remaining bins. The major differences from the CMS measurements therefore concern the highest-bin $P_2$, $P'_5$ and  polarization fraction, with additional localized discrepancies.
\section{Conclusion}\label{sec:sec5}
We have investigated six four-body semileptonic decay channels, $B\to P_1P_2\ell^+\ell^-$ with $\ell=e,\mu$, in the PQCD factorization approach. The $P$-wave $\pi\pi$, $K\pi$, and $K\bar{K}$ systems are described by two-meson DAs, which incorporate the dominant $\rho$, $K^*$, and $\phi$ contributions in the corresponding time-like form factors. This framework allows us to calculate the transition form factors at large recoil with finite resonance widths being embedded in the dependence on the meson-pair invariant masses.

A central ingredient of the study is a joint parametrization of the transition form factors in terms of the dilepton invariant mass squared $q^2$ and the two-meson invariant mass $\omega_1$, which combines the first-order BCL expansion and the appropriate resonance line shapes. We then fit the parametrization to the PQCD outcomes at low $q^2$ on a two-dimensional kinematic grid and extrapolate the form factors to higher $q^2$. The correlations between the fitted parameters are kept in the uncertainty propagation. The determined parametrization serves as the form-factor inputs necessary for evaluating observables over the allowed $q^2$ range within the selected hadronic invariant-mass windows.

Using these form factors, we have derived differential and integrated branching fractions, lepton-flavor ratios, direct CP asymmetries, and angular observables. The predicted $B_d^0\to\pi^+\pi^-\mu^+\mu^-$ branching fraction is consistent with the LHCb measurement when the same kinematic selections are applied. The three-body branching fractions extracted from the four-body predictions under the narrow-width approximation reveal channel-dependent differences from the quoted experimental data. These comparisons motivate a closer examination of the approximation, which may break down for sufficiently broad intermediate resonances. In such cases, finite-width effects can be important in relating the four-body rates to the corresponding three-body ones, and should be assessed explicitly. Their contribution to the observed differences, however, demands further quantitative analysis.

The integrated lepton-flavor ratios lie in the range $R_{\mu/e}\simeq0.85$--$0.89$, when each lepton mode is integrated from its own physical threshold. The deviation from unity is driven predominantly by the virtual-photon enhancement at low $q^2$ and the distinct lepton thresholds. The ratios approach unity in common bins away from the thresholds. The direct CP asymmetries also demonstrate a clear flavor dependence: the $b\to d$ channels exhibit positive asymmetries at the percent level, whereas the $b\to s$ channels have small negative asymmetries of order $10^{-3}$.

The angular distributions impose additional challenges for our approach. Although several predicted observables agree reasonably well with the available data, sizeable differences are noticed in $P_2$, $P'_5$, and the longitudinal polarization fractions measured by the CMS. The largest deviations in individual bins reach $6.3\sigma$ for $P_2$ and $5.2\sigma$ for $P'_5$. These bin-by-bin discrepancies disclose tensions with the present predictions, but their physical interpretation requires a more complete inspection of hadronic uncertainties, possible finite-width effects, and experimental and theoretical correlations.

The explicit treatment of resonance line shapes permits the computation of observables for various hadronic invariant-mass windows within a common framework. Improved form-factor constraints beyond large recoil and a better understanding of non-resonant hadronic contributions would strengthen the reliability of these predictions. Future measurements of invariant-mass spectra and angular distributions at the LHCb and Belle II will further test our formalism.
\clearpage
\appendix
\section{Light-cone distribution amplitudes}\label{sec:A}
The $B$ meson wave function is parameterized as~\cite{Kurimoto:2001zj,Lu:2002ny,Li:2003yj,Xiao:2011tx,Li:2012md}
\begin{align}
    \Phi_B(x,b)=\frac{i}{\sqrt{2N_c}}(\slashed{p}_B+m_B)\gamma_5\phi_B(x,b),
    \label{B-DA}
\end{align}
with the impact parameter $b$ being conjugate to the parton transverse momentum $k_\mathrm{T}$, and $N_c$ being the number of colors. A model-independent determination of the $B$ meson DA from a Euclidean lattice was attempted very recently~\cite{Wang:2019msf,Han:2024fkr}. Here we employ the widely utilized Gaussian-like model
\begin{align}
    \phi_B(x,b)=N_Bx^2(1-x)^2
    \mathrm{exp}\left[-\frac{m_B^2x^2}{2\omega_{B}^2}-\frac{\omega_{B}^2b^2}{2}\right].
\end{align}
The coefficient $N_B$ is fixed by the normalization condition, which relates the integrated DA at zero transverse separation $b=0$ to the $B$ meson decay constant $f_B$,
\begin{align}
    \int_0^1\phi_B(x,b=0)dx=\frac{f_B}{2\sqrt{2N_c}}.
\end{align}
The shape parameter takes the values $\omega_B=0.40$ GeV for the $B_u^+$ and $B_d^0$ mesons and $\omega_{B_s}=0.48$ GeV for the $B^0_s$ meson~\cite{Hua:2020usv} with $10\%$ variation in the numerical analysis. 

The $B$ meson DAs have been decomposed according to definite twist and conformal spin assignments up to twist 6 in~\cite{Braun:2017liq}. We focus on the leading Lorentz structure in Eq.~(\ref{B-DA}), while other power-suppressed pieces are neglected within the current accuracy~\cite{Kurimoto:2001zj,Chen:2002pz}. It has been verified in the PQCD approach that the next-to-leading-power $B$ meson DA contributes about $17\%$ of the $B\to\pi$ transition form factors at large recoil~\cite{Yang:2020xal}, consistent with the naive estimate for power-suppressed effects, $\bar \Lambda/m_b\equiv (m_B-m_b)/m_b\sim 10\%$, $m_b$ being the $b$ quark mass. We will include the power-suppressed $B$ meson DAs, together with other subleading contributions~\cite{Li:2014xda,Li:2012nk}, for a complete investigation in the future, when aiming at precision better than $10\%$.

For the $P$-wave two-meson system in the final state, the DAs admit a decomposition with respect to polarizations. Up to twist-3, the transverse and longitudinal components are parametrized as~\cite{Wang:2016rlo,Rui:2018hls,Yan:2025ocu}
\begingroup
\footnotesize
\begin{align}
    \Phi_P^{T}(x,\zeta,\omega)=&\frac{1}{\sqrt{2N_c}}
    \left[\gamma_5\slashed{\epsilon}_{T}\slashed{p}\phi_P^T(x,\omega)
    +\omega\gamma_5\slashed{\epsilon}_{T}\phi_P^a(x,\omega)
    +i\omega\frac{\epsilon^{\mu\nu\rho\sigma}\gamma_{\mu}
    \epsilon_{T\nu}p_{\rho}n_{-\sigma}}{p\cdot n_-}
    \phi_P^v(x,\omega)\right]\sqrt{\zeta(1-\zeta)+\alpha},\notag\\
    \Phi_P^{L}(x,\zeta,\omega)=&\frac{1}{\sqrt{2N_c}}
    \left[\omega\slashed{\epsilon}_L\phi_P^0(x,\omega)+\omega\phi_P^s(x,\omega)
    +\frac{\slashed{p}_1\slashed{p}_2-\slashed{p}_2\slashed{p}_1}{\omega(2\zeta-1)}
    \phi_P^t(x,\omega)\right](2\zeta-1),
\end{align}
\endgroup
where $\zeta$ and $\alpha$ have been defined in Eqs.~(\ref{eq:fspmf}) and (\ref{eq:alphai}), respectively. The individual components are expanded in terms of the Gegenbauer polynomials as
\begin{align}
    \phi_{\pi\pi}^0(x,\omega^2)&=\frac{3F_{\pi\pi}^{\|}(\omega^2)}{\sqrt{2N_c}}
    x(1-x)\left[1+a^0_{2\rho}\frac{3}{2}(5t^2-1)\right],\notag\\
    \phi_{\pi\pi}^s(x,\omega^2)&=\frac{3F_{\pi\pi}^{\perp}(\omega^2)}{2\sqrt{2N_c}}
    t\left[1+a^s_{2\rho}(10x^2-10x+1)\right],\notag\\
    \phi_{\pi\pi}^t(x,\omega^2)&=\frac{3F_{\pi\pi}^{\perp}(\omega^2)}{2\sqrt{2N_c}}
    t^2\left[1+a^t_{2\rho}\frac{3}{2}(5t^2-1)\right],\notag\\ 
    \phi_{\pi\pi}^T(x,\omega^2)&=\frac{3F_{\pi\pi}^{\perp}(\omega^2)}{\sqrt{2N_c}}
    x(1-x)\left[1+a^{T}_{2\rho}\frac{3}{2}(5t^2-1)\right],\notag\\
    \phi_{\pi\pi}^a(x,\omega^2)&=\frac{3F_{\pi\pi}^{\|}(\omega^2)}{4\sqrt{2N_c}}
    t\left[1+a_{2\rho}^a(10x^2-10x+1)\right],\notag\\
    \phi_{\pi\pi}^v(x,\omega^2)&=\frac{3F_{\pi\pi}^{\|}(\omega^2)}{8\sqrt{2N_c}}
    \left[1+t^2+a^v_{2\rho}(3t^2-1)\right],\notag\\
    \phi_{K\pi}^0(x,\omega^2)&=\frac{3F_{K\pi}^{\|}(\omega^2)}{\sqrt{2N_c}}
    x(1-x)\left[1+a_{1K^*}^{||}3t+a_{2K^*}^{||}\frac{3}{2}(5t^2-1)\right],\notag\\
    \phi_{K\pi}^s(x,\omega^2)&=\frac{3F_{K\pi}^{\perp}(\omega^2)}{2\sqrt{2N_c}}t,\notag\\
    \phi_{K\pi}^t(x,\omega^2)&=\frac{3F_{K\pi}^{\perp}(\omega^2)}{2\sqrt{2N_c}}t^2,\notag\\
    \phi_{K\pi}^T(x,\omega^2)&=\frac{3F_{K\pi}^{\perp}(\omega^2)}{\sqrt{2N_c}}
    x(1-x)\left[1+a_{1K^*}^{\perp}3t+a_{2K^*}^{\perp}\frac{3}{2}(5 t^2-1)\right],\notag\\
    \phi_{K\pi}^a(x,\omega^2)&=\frac{3F_{K\pi}^{\|}(\omega^2)}{4\sqrt{2N_c}}t,\notag\\
    \phi_{K\pi}^v(x,\omega^2)&=\frac{3F_{K\pi}^{\|}(\omega^2)}{8\sqrt{2N_c}}(1+t^2),\notag\\
    \phi_{K\bar{K}}^0(x,\omega^2)&=\frac{3F_{K\bar{K}}^{\|}(\omega^2)}{\sqrt{2N_c}}
    x(1-x)\left[1+a^0_{2\phi}\frac{3}{2}(5t^2-1)\right],\notag\\ 
    \phi_{K\bar{K}}^s(x,\omega^2)&=\frac{3F_{K\bar{K}}^{\perp}(\omega^2)}{2\sqrt{2N_c}}t,\notag\\  
    \phi_{K\bar{K}}^t(x,\omega^2)&=\frac{3F_{K\bar{K}}^{\perp}(\omega^2)}{2\sqrt{2N_c}}t^2,\notag\\ 
    \phi_{K\bar{K}}^T(x,\omega^2)&=\frac{3F_{K\bar{K}}^{\perp}(\omega^2)}{\sqrt{2N_c}}
    x(1-x)\left[1+a^{T}_{2\phi}\frac{3}{2}(5t^2-1)\right],\notag\\
    \phi_{K\bar{K}}^a(x,\omega^2)&=\frac{3F_{K\bar{K}}^{\|}(\omega^2)}{4\sqrt{2N_c}}t,\notag\\
    \phi_{K\bar{K}}^v(x,\omega^2)&=\frac{3F_{K\bar{K}}^{\|}(\omega^2)}{8\sqrt{2N_c}}(1+t^2),
\end{align}
with $t=1-2x$. The Gegenbauer coefficients and normalization constants, extracted from experimental data and related phenomenological studies, take the values~\cite{Rui:2018hls,Yan:2025ocu}
\begin{align}
    a^0_{2\rho}&=0.16\pm0.10,\quad a^s_{2\rho}=-0.11\pm0.14,\quad a^t_{2\rho}=-0.21\pm0.04,\notag\\ 
    a_{2\rho}^{T}&=0.50\pm0.50,\quad a_{2\rho}^{a}=0.40\pm0.40,\quad a_{2\rho}^{v}=-0.50\pm 0.50,\notag\\
    a_{1K^*}^{||}&=0.45\pm0.11,\quad a_{2K^*}^{||}=-0.75\pm0.08,\quad a_{1K^*}^\perp=0.61\pm0.21,\notag\\ 
    a_{2K^*}^{\perp}&=0.45\pm0.06,\quad a^0_{2\phi}=-0.54\pm0.14,\quad a^T_{2\phi}=0.77\pm0.04.
\end{align}

The time-like form factors $F_{PP}(\omega^2)$ involve the strong interactions between the resonance and the final-state meson pair. For the relatively narrow resonances in the $K\pi$ and $K\bar{K}$ channels, we employ the relativistic Breit-Wigner (RBW) line shape~\cite{Li:2019pzx,Li:2019hnt}
\begin{align}\label{eq:bwshape}
    F^{\|}_{PP}(\omega^2)=N_{PP}\frac{m_R^2}{m^2_R-\omega^2-im_R\Gamma_R(\omega^2)},
\end{align}
with the pole mass $m_R$ and the width $\Gamma_R$. A phenomenological normalization factor $N_{PP}$ has been introduced to resolve the mismatch between the form-factor description of the $P$-wave resonance contribution and the corresponding strong coupling $g_{V\to P_1P_2}$~\cite{Yan:2025ocu}. The mass-dependent width is written as
\begin{align}
    \Gamma_R(\omega^2)=\Gamma_R\frac{m_R}{\omega}\frac{k(\omega)^3}{k(m_R)^3},
\end{align}
where $k(\omega)$, 
\begin{align}
    k(\omega)=\frac{\sqrt{\lambda(\omega^2,m_1^2,m_2^2)}}{2\omega},
\end{align}
is the magnitude of the momentum of the decay product measured in the resonance rest frame, and $k(m_R)$ is the value of $k(\omega)$ at $\omega=m_R$. 
For the $\pi\pi$ channel dominated by a broad $\rho(770)$ resonance, we adopt the Gounaris-Sakurai (GS) model~\cite{BaBar:2012bdw,Yan:2023yvx}, which accurately describes the $\pi\pi$ rescattering effects. Including the $\rho$-$\omega$ interference and excited state contributions, we have the form factor~\cite{BaBar:2012bdw,Li:2016tpn}
\begin{small}
\begin{eqnarray}\label{GS}
    F^\parallel_{\pi\pi}(\omega^2)=N_{\pi\pi}\left[{\mathrm{GS}}_\rho(\omega^2,m_{\rho},\Gamma_{\rho})
    \frac{1+c_{\omega}{\mathrm{BW}}_{\omega}(\omega^2,m_{\omega},\Gamma_{\omega})}{1+c_{\omega}}
    +\Sigma c_j{\mathrm{GS}}_j(\omega^2,m_j,\Gamma_j)\right]\left(1+\Sigma c_j\right)^{-1},\notag\\
\end{eqnarray}
\end{small}
where $m_{\rho,\omega,j}$ ($\Gamma_{\rho,\omega,j}$), $j=\rho^{\prime}(1450),\rho^{\prime \prime}(1700)$ and $\rho^{\prime\prime\prime}(2254)$, are the masses (decay widths) of the series of resonances, and $c_{\omega,j}$ are the associated weights. The function ${\mathrm{GS}}_\rho(s,m_{\rho},\Gamma_{\rho})$ reads
\begin{align}\label{eq:gsshape}
    {\rm GS}_\rho(\omega^2,m_{\rho},\Gamma_{\rho})=\frac{m_\rho^2\left[1+d(m_\rho)\Gamma_\rho/m_\rho\right]}
    {m_\rho^2-\omega^2+f(\omega^2,m_\rho,\Gamma_\rho)-im_\rho\Gamma(\omega^2,m_\rho,\Gamma_\rho)},
\end{align}
with the factors
\begin{align}
    \Gamma(s,m_\rho,\Gamma_\rho)&=\Gamma_\rho\frac{s}{m_\rho^2}
    \left[\frac{\beta_\pi(s)}{\beta_\pi(m_\rho^2)}\right]^3,\notag\\
    d(m)&=\frac{3}{\pi}\frac{m_\pi^2}{g^2(m^2)}\ln\left[\frac{m+2g(m^2)}{2m_\pi}\right]
    +\frac{m}{2\pi g(m^2)}-\frac{m_\pi^2m}{\pi g^3(m^2)},\notag\\
    f(s,m,\Gamma)&=\frac{\Gamma m^2}{g^3(m^2)}\left[g^2(s)\left(h(s)-h(m^2)\right)
    +(m^2-s)g^2(m^2)h'(m^2)\right],\notag\\
    g(s)&=\frac{1}{2}\sqrt{s}\beta_\pi(s),\notag\\
    h(s)&=\frac{2}{\pi}\frac{g(s)}{\sqrt{s}}\ln\left[\frac{\sqrt{s}+2g(s)}{2m_\pi}\right],\notag\\
    \beta_\pi(s)&=\sqrt{1-4m_\pi^2/s}.
\end{align}
For the poorly known form factor $F^{\perp}(\omega^2)$, we assume the simple relation $F^{\perp}(\omega^2)/F^{\parallel}(\omega^2)\approx f_R^T/f_R$~\cite{Wang:2016rlo}, in which $f_R$ and $f^T_R$ are the decay constants of the intermediate state $R$. 
At last, the normalization factors in Eq.~(\ref{eq:bwshape}) were estimated to be~\cite{Yan:2025ocu}
\begin{align}
    N_{\pi\pi}&=1.05\pm0.04,\quad N_{K\pi}=1.48\pm0.03,\quad N_{K\bar{K}}=1.22\pm0.03.
\end{align}
\section{PQCD factorization formulas}\label{sec:B}

The relevant PQCD factorization formulas are gathered below:
\begin{align}
    F_{\perp}(\omega_1^2,q^2)=&-4\pi m_B^2C_f
    \int_0^1dx_1dx_2\int_0^{1/\Lambda}b_1db_1b_2db_2\phi_B(x_1,b_1)\notag\\
    &\times\bigg\{\Big[\omega_1(x_2f^++2)\phi_P^a(x_2,\omega_1)
    +m_B(f^++f^--2x_2f^+f^-)\phi_P^T(x_2,\omega_1)\notag\\
    &-\omega_1x_2f^+\phi_P^v(x_2,\omega_1)\Big]
    \times\alpha_s(t_a)e^{-S_{ab}(t_a)}h(\alpha_e,\beta_a,b_1,b_2)S_t(x_2)\notag\\
    &+\omega_1\Big[(f^++f^--x_1)\phi_P^a(x_2,\omega_1)
    +(f^+-f^-+x_1)\phi_P^v(x_2,\omega_1)\Big]\notag\\
    &\times\alpha_s(t_b)e^{-S_{ab}(t_b)}h(\alpha_e,\beta_b,b_2,b_1)S_t(x_1)\bigg\},
\end{align}
\begin{align}
    F_{\parallel}(\omega_1^2,q^2)=&\ 4\pi m_B^2C_f
    \int_0^1dx_1dx_2\int_0^{1/\Lambda}b_1db_1b_2db_2\phi_B(x_1,b_1)\notag\\
    &\times\bigg\{\Big[\omega_1(x_2f^++2)\phi_P^v(x_2,\omega_1)
    +m_B\big(f^+-f^-+2x_2f^+f^-\big)\phi_P^T(x_2,\omega_1)\notag\\
    &-\omega_1x_2f^+\phi_P^a(x_2,\omega_1)\Big]
    \times\alpha_s(t_a)e^{-S_{ab}(t_a)}h(\alpha_e,\beta_a,b_1,b_2)S_t(x_2)\notag\\
    &-\omega_1\Big[(f^--f^+-x_1)\phi_P^a(x_2,\omega_1)
    -(f^++f^--x_1)\phi_P^v(x_2,\omega_1)\Big]\notag\\
    &\times\alpha_s(t_b)e^{-S_{ab}(t_b)}h(\alpha_e,\beta_b,b_2,b_1)S_t(x_1)\bigg\},
\end{align}
\begin{align}
    F_{0}(\omega_1^2,q^2)=&\ \frac{-16i\pi m_B^3C_f}{\sqrt{\lambda_Bq^2}}
    \int_0^1dx_1dx_2\int_0^{1/\Lambda}b_1db_1b_2db_2\phi_B(x_1,b_1)\notag\\
    &\times\bigg\{\Big[m_B\big(x_2f^+f^+f^-(q^2+q\cdot p)
    -(f^+-f^-+x_2f^+f^+)(q\cdot p)\big)\phi_P^0(x_2,\omega_1)\notag\\
    &-\omega_1\big((f^+-f^-+2x_2f^+f^-)(q^2+q\cdot p)
    -2x_2f^+(q\cdot p)\big)\phi_P^t(x_2,\omega_1)\notag\\
    &+\omega_1\big((f^++f^--2x_2f^-f^+)(q^2+q\cdot p)
    +(2x_2f^+-2)(q\cdot p)\big)\phi_P^s(x_2,\omega_1)\Big]\notag\\
    &\times\alpha_s(t_a)e^{-S_{ab}(t_a)}h(\alpha_e,\beta_a,b_1,b_2)S_t(x_2)\notag\\
    &-\Big[m_Bf^+\big((f^+f^--f^-f^--x_1f^+)(q^2+q\cdot p)
    +x_1(q\cdot p)\big)\phi_P^0(x_2,\omega_1)\notag\\
    &-2\omega_1\big((2f^+f^--x_1f^+)(q^2+q\cdot p)
    +(x_1-f^+-f^-)(q\cdot p)\big)\phi_P^s(x_2,\omega_1)\Big]\notag\\
    &\times\alpha_s(t_b)e^{-S_{ab}(t_b)}h(\alpha_e,\beta_b,b_2,b_1)S_t(x_1)\bigg\}
    \sqrt{1+4\alpha_1},
\end{align}
\begin{align}
    F_{t}(\omega_1^2,q^2)=&\ \frac{-8i\pi m_B^3C_f}{\sqrt{q^2}}
    \int_0^1dx_1dx_2\int_0^{1/\Lambda}b_1db_1b_2db_2\phi_B(x_1,b_1)\notag\\
    &\times\bigg\{\Big[m_B\big(f^--f^+-x_2f^+f^++x_2f^+f^+f^-\big)\phi_P^0(x_2,\omega_1)\notag\\
    &-\omega_1\big(2-f^--f^+-2x_2f^++2x_2f^+f^-\big)\phi_P^s(x_2,\omega_1)\notag\\
    &-\omega_1\big(f^+-f^--2x_2f^++2x_2f^+f^-\big)\phi_P^t(x_2,\omega_1)\Big]\notag\\
    &\times\alpha_s(t_a)e^{-S_{ab}(t_a)}h(\alpha_e,\beta_a,b_1,b_2)S_t(x_2)\notag\\
    &+\Big[m_Bf^+\big(x_1f^+-x_1+f^-f^--f^+f^-\big)\phi_P^0(x_2,\omega_1)\notag\\
    &+2\omega_1\big(x_1-x_1f^+-f^+-f^-+2f^+f^-\big)\phi_P^s(x_2,\omega_1)\Big]\notag\\
    &\times\alpha_s(t_b)e^{-S_{ab}(t_b)}h(\alpha_e,\beta_b,b_2,b_1)S_t(x_1)\bigg\}
    \sqrt{1+4\alpha_1},
\end{align}
\begin{align}
    F^T_{\perp}(\omega_1^2,q^2)=&-4\pi m_B^3C_f
    \int_0^1dx_1dx_2\int_0^{1/\Lambda}b_1db_1b_2db_2\phi_B(x_1,b_1)\notag\\
    &\times\bigg\{\Big[
    m_B\big(f^++f^-+x_2f^+f^+-2f^+f^--x_2f^+f^+f^-\big)\phi_P^T(x_2,\omega_1)\notag\\
    &+\omega_1\big(f^+-f^--2x_2f^++2x_2f^+f^-\big)\phi_P^v(x_2,\omega_1)\notag\\
    &+\omega_1\big(2-f^--f^+-2x_2f^++2x_2f^+f^-\big)\phi_P^a(x_2,\omega_1)\Big]\notag\\
    &\times\alpha_s(t_a)e^{-S_{ab}(t_a)}h(\alpha_e,\beta_a,b_1,b_2)S_t(x_2)\notag\\
    &-\omega_1\Big[\big(f^--f^++x_1f^+-x_1\big)\phi_P^v(x_2,\omega_1)\notag\\
    &+\big(x_1-f^+-f^--x_1f^++2f^+f^-\big)\phi_P^a(x_2,\omega_1)\Big]\notag\\
    &\times\alpha_s(t_b)e^{-S_{ab}(t_b)}h(\alpha_e,\beta_b,b_2,b_1)S_t(x_1)\bigg\},
\end{align}
\begin{align}
    F^T_{\parallel}(\omega_1^2,q^2)=&\ 4\pi m_B^3C_f
    \int_0^1dx_1dx_2\int_0^{1/\Lambda}b_1db_1b_2db_2\phi_B(x_1,b_1)\notag\\
    &\times\bigg\{\Big[m_B\big(f^--f^+-x_2f^+f^++x_2f^+f^+f^-\big)\phi_P^T(x_2,\omega_1)\notag\\
    &-\omega_1\big(f^+-f^--2x_2f^++2x_2f^+f^-\big)\phi_P^a(x_2,\omega_1)\notag\\
    &-\omega_1\big(2-f^--f^+-2x_2f^++2x_2f^+f^-\big)\phi_P^v(x_2,\omega_1)\Big]\notag\\
    &\times\alpha_s(t_a)e^{-S_{ab}(t_a)}h(\alpha_e,\beta_a,b_1,b_2)S_t(x_2)\notag\\
    &+\omega_1\Big[\big(f^--f^++x_1f^+-x_1\big)\phi_P^a(x_2,\omega_1)\notag\\
    &+\big(x_1-f^+-f^--x_1f^++2f^+f^-\big)\phi_P^v(x_2,\omega_1)\Big]\notag\\
    &\times\alpha_s(t_b)e^{-S_{ab}(t_b)}h(\alpha_e,\beta_b,b_2,b_1)S_t(x_1)\bigg\},
\end{align}
\begin{align}
    F^T_{0}(\omega_1^2,q^2)=&\ \frac{-8i\pi C_f(f^--f^+)m_B^4\sqrt{q^2}}{\sqrt{\lambda_B}}
    \int_0^1dx_1dx_2\int_0^{1/\Lambda}b_1db_1b_2db_2\phi_B(x_1,b_1)\notag\\
    &\times\bigg\{\Big[m_B\big(2x_2f^+f^--f^+-f^-\big)\phi_P^0(x_2,\omega_1)
    +\omega_1x_2f^+\phi_P^s(x_2,\omega_1)\notag\\
    &-\omega_1(2+x_2f^+)\phi_P^t(x_2,\omega_1)\Big]
    \times\alpha_s(t_a)e^{-S_{ab}(t_a)}h(\alpha_e,\beta_a,b_1,b_2)S_t(x_2)\notag\\
    &-\Big[m_Bf^+(2f^--x_1)\phi_P^0(x_2,\omega_1)
    +2\omega_1(f^+-f^-+x_1)\phi_P^s(x_2,\omega_1)\Big]\notag\\
    &\times\alpha_s(t_b)e^{-S_{ab}(t_b)}h(\alpha_e,\beta_b,b_2,b_1)S_t(x_1)\bigg\}
    \sqrt{1+4\alpha_1}.
\end{align}
The hard functions are obtained by Fourier transforming the propagator denominators in the decay amplitudes from the transverse-momentum space to the impact-parameter space,
\begin{align}
    h(\alpha,\beta,b_1,b_2)&=h_1(\alpha,b_1)\times h_2(\beta,b_1,b_2),\notag\\
    h_1(\alpha,b_1)&=
    \begin{cases}
        K_0(\sqrt{\alpha}b_1),  &\alpha>0\\
        \frac{i\pi}{2}H_0^{(1)}(\sqrt{|\alpha|}b_1),  &\alpha<0
    \end{cases},\notag\\
    h_2(\beta,b_1,b_2)&= 
    \begin{cases}
        \theta(b_1-b_2)I_0(\sqrt{\beta}b_2)K_0(\sqrt{\beta}b_1)
        +(b_1\leftrightarrow b_2),  &\beta>0\\
        \theta(b_1-b_2)J_0(\sqrt{|\beta|}b_2)\frac{i\pi}{2}H_0^{(1)}(\sqrt{|\beta|}b_1)
        +(b_1\leftrightarrow b_2),  &\beta<0
    \end{cases},
\end{align}
where $H_0^{(1)}(x)$ is the Hankel function of the first kind. The corresponding virtualities are defined as
\begin{align}
    \alpha_{e}=x_1x_2f^+m_B^2,\quad \beta_{a}=x_2f^+m_B^2,\quad \beta_{b}=(x_1-f^-)f^+m_B^2.
\end{align}
The hard scales $t_{a(b)}$ associated with the hard gluon exchanges are chosen as
\begin{align}
    t_{a(b)}=\max\left(\sqrt{|\alpha_e|},\sqrt{|\beta_{a(b)}|},1/b_1,1/b_2\right).
\end{align}
The Sudakov exponent $S_{ab}(t)$ which suppresses the long-distance contribution is given by~\cite{Li:1999kna}
\begin{align}
    S_{ab}(t)&=s\left(\frac{m_B}{\sqrt{2}}x_1,b_1\right)
    +s\left(\frac{m_B}{\sqrt{2}}f^+x_2,b_2\right)
    +s\left(\frac{m_B}{\sqrt{2}}f^+(1-x_2),b_2\right)\notag\\
    &+\frac{5}{3}\int_{1/b_1}^{t}\frac{d\mu}{\mu}\gamma_q(\mu)
    +2\int_{1/b_2}^{t}\frac{d\mu}{\mu}\gamma_q(\mu),
\end{align}
with the quark anomalous dimension $\gamma_q=-\alpha_s/\pi$. We  parameterize the threshold resummation factor $S_t(x)$ as~\cite{Kurimoto:2001zj}
\begin{align}
    S_t(x)=\frac{2^{1+2c}\Gamma(3/2+c)}{\sqrt{\pi}\Gamma(1+c)}[x(1-x)]^c,\label{st}
\end{align}
with the parameter $c=0.3$. It is worth mentioning that Refs.~\cite{Li:2009pr,Zhang:2020qaz} improved Eq.~(\ref{st}) by including the scale dependence of $c$.
\clearpage
\section{Fitted covariance matrices and behaviors of form factors}\label{sec:C}
The covariance matrices associated with the fits in this work and the dependencies of the resultant transition form factors on the lepton-pair invariant mass squared $q^2$ and on the meson-pair invariant mass $\omega_1$ are presented below:
\begin{table}[htbp]
    \centering
    \resizebox{\textwidth}{!}{%
    \begin{tabular}{@{}cccc|cccc@{}}
    \toprule
    $F_i$ & $C_{aa}^{(i)}$ & $C_{ac}^{(i)}$ & $C_{cc}^{(i)}$ & $F_i$ & $C_{aa}^{(i)}$ & $C_{ac}^{(i)}$ & $C_{cc}^{(i)}$ \\
    \midrule
    \multicolumn{4}{@{}c|}{$B_u^+ \to \pi^+\pi^0$} & \multicolumn{4}{c@{}}{$B_u^+ \to K^0\pi^+$}\\
    \midrule
    $F_\perp$ & $9.66\times 10^{-1}$ & $2.30\times 10^{-3}$ & $9.72\times 10^{-5}$ & $F_\perp$ & $9.36\times 10^{-1}$ & $6.83\times 10^{-4}$ & $4.68\times 10^{-6}$ \\
    $F_\parallel$ & $9.74\times 10^{-1}$ & $2.40\times 10^{-3}$ & $1.39\times 10^{-4}$ & $F_\parallel$ & $9.36\times 10^{-1}$ & $7.07\times 10^{-4}$ & $4.76\times 10^{-6}$ \\
    $F^\prime_0$ & $9.27\times 10^{-1}$ & $2.19\times 10^{-3}$ & $4.47\times 10^{-5}$ & $F^\prime_0$ & $9.49\times 10^{-1}$ & $6.01\times 10^{-4}$ & $4.99\times 10^{-6}$ \\
    $F^\prime_t$ & $9.30\times 10^{-1}$ & $2.13\times 10^{-3}$ & $4.61\times 10^{-5}$ & $F^\prime_t$ & $9.48\times 10^{-1}$ & $6.04\times 10^{-4}$ & $4.96\times 10^{-6}$ \\
    $F_\perp^T$ & $9.67\times 10^{-1}$ & $2.41\times 10^{-3}$ & $1.09\times 10^{-4}$ & $F_\perp^T$ & $9.33\times 10^{-1}$ & $6.68\times 10^{-4}$ & $4.48\times 10^{-6}$ \\
    $F_\parallel^T$ & $9.67\times 10^{-1}$ & $2.36\times 10^{-3}$ & $1.06\times 10^{-4}$ & $F_\parallel^T$ & $9.33\times 10^{-1}$ & $6.70\times 10^{-4}$ & $4.50\times 10^{-6}$ \\
    $F_0^{T\prime}$ & $9.23\times 10^{-1}$ & $2.31\times 10^{-3}$ & $4.76\times 10^{-5}$ & $F_0^{T\prime}$ & $9.43\times 10^{-1}$ & $6.11\times 10^{-4}$ & $4.82\times 10^{-6}$ \\
    \midrule
    \multicolumn{4}{@{}c|}{$B_d^0 \to \pi^+\pi^-$} & \multicolumn{4}{c@{}}{$B_d^0 \to K^+\pi^-$}\\
    \midrule
    $F_\perp$ & $9.66\times 10^{-1}$ & $2.40\times 10^{-3}$ & $1.03\times 10^{-4}$ & $F_\perp$ & $9.36\times 10^{-1}$ & $6.76\times 10^{-4}$ & $4.84\times 10^{-6}$ \\
    $F_\parallel$ & $9.69\times 10^{-1}$ & $1.87\times 10^{-3}$ & $1.09\times 10^{-4}$ & $F_\parallel$ & $9.35\times 10^{-1}$ & $7.08\times 10^{-4}$ & $4.76\times 10^{-6}$ \\
    $F^\prime_0$ & $9.26\times 10^{-1}$ & $2.17\times 10^{-3}$ & $4.30\times 10^{-5}$ & $F^\prime_0$ & $9.49\times 10^{-1}$ & $6.20\times 10^{-4}$ & $5.17\times 10^{-6}$ \\
    $F^\prime_t$ & $9.29\times 10^{-1}$ & $2.13\times 10^{-3}$ & $4.72\times 10^{-5}$ & $F^\prime_t$ & $9.49\times 10^{-1}$ & $6.23\times 10^{-4}$ & $5.14\times 10^{-6}$ \\
    $F_\perp^T$ & $9.67\times 10^{-1}$ & $2.37\times 10^{-3}$ & $1.07\times 10^{-4}$ & $F_\perp^T$ & $9.31\times 10^{-1}$ & $6.59\times 10^{-4}$ & $4.45\times 10^{-6}$ \\
    $F_\parallel^T$ & $9.67\times 10^{-1}$ & $2.42\times 10^{-3}$ & $1.07\times 10^{-4}$ & $F_\parallel^T$ & $9.32\times 10^{-1}$ & $6.75\times 10^{-4}$ & $4.47\times 10^{-6}$ \\
    $F_0^{T\prime}$ & $9.05\times 10^{-1}$ & $2.09\times 10^{-3}$ & $3.46\times 10^{-5}$ & $F_0^{T\prime}$ & $9.52\times 10^{-1}$ & $6.21\times 10^{-4}$ & $5.40\times 10^{-6}$ \\
    \midrule
    \multicolumn{4}{@{}c|}{$B_s^0 \to K^-\pi^+$} & \multicolumn{4}{c@{}}{$B_s^0 \to K^+K^-$}\\
    \midrule
    $F_\perp$ & $9.55\times 10^{-1}$ & $6.66\times 10^{-4}$ & $6.21\times 10^{-6}$ & $F_\perp$ & $9.46\times 10^{-1}$ & $4.99\times 10^{-5}$ & $2.96\times 10^{-8}$ \\
    $F_\parallel$ & $9.56\times 10^{-1}$ & $6.37\times 10^{-4}$ & $6.14\times 10^{-6}$ & $F_\parallel$ & $9.45\times 10^{-1}$ & $4.98\times 10^{-5}$ & $2.98\times 10^{-8}$ \\
    $F^\prime_0$ & $9.71\times 10^{-1}$ & $6.07\times 10^{-4}$ & $7.84\times 10^{-6}$ & $F^\prime_0$ & $9.64\times 10^{-1}$ & $4.82\times 10^{-5}$ & $4.04\times 10^{-8}$ \\
    $F^\prime_t$ & $9.72\times 10^{-1}$ & $5.99\times 10^{-4}$ & $7.85\times 10^{-6}$ & $F^\prime_t$ & $9.64\times 10^{-1}$ & $4.85\times 10^{-5}$ & $4.02\times 10^{-8}$ \\
    $F_\perp^T$ & $9.62\times 10^{-1}$ & $6.66\times 10^{-4}$ & $7.13\times 10^{-6}$ & $F_\perp^T$ & $9.45\times 10^{-1}$ & $4.96\times 10^{-5}$ & $2.94\times 10^{-8}$ \\
    $F_\parallel^T$ & $9.58\times 10^{-1}$ & $6.89\times 10^{-4}$ & $6.59\times 10^{-6}$ & $F_\parallel^T$ & $9.44\times 10^{-1}$ & $5.00\times 10^{-5}$ & $2.84\times 10^{-8}$ \\
    $F_0^{T\prime}$ & $9.73\times 10^{-1}$ & $5.85\times 10^{-4}$ & $7.47\times 10^{-6}$ & $F_0^{T\prime}$ & $9.64\times 10^{-1}$ & $4.83\times 10^{-5}$ & $4.23\times 10^{-8}$ \\
    \bottomrule
    \end{tabular}
    }
    \caption{Independent entries of the covariance matrices for the parameter pairs $(a_i,c_i)$. Different form factors and transition channels are treated as being statistically independent.}
    \label{tab:fit_cov}
\end{table}

\clearpage
\begin{figure}
    \centering
    \includegraphics[width=1\linewidth]{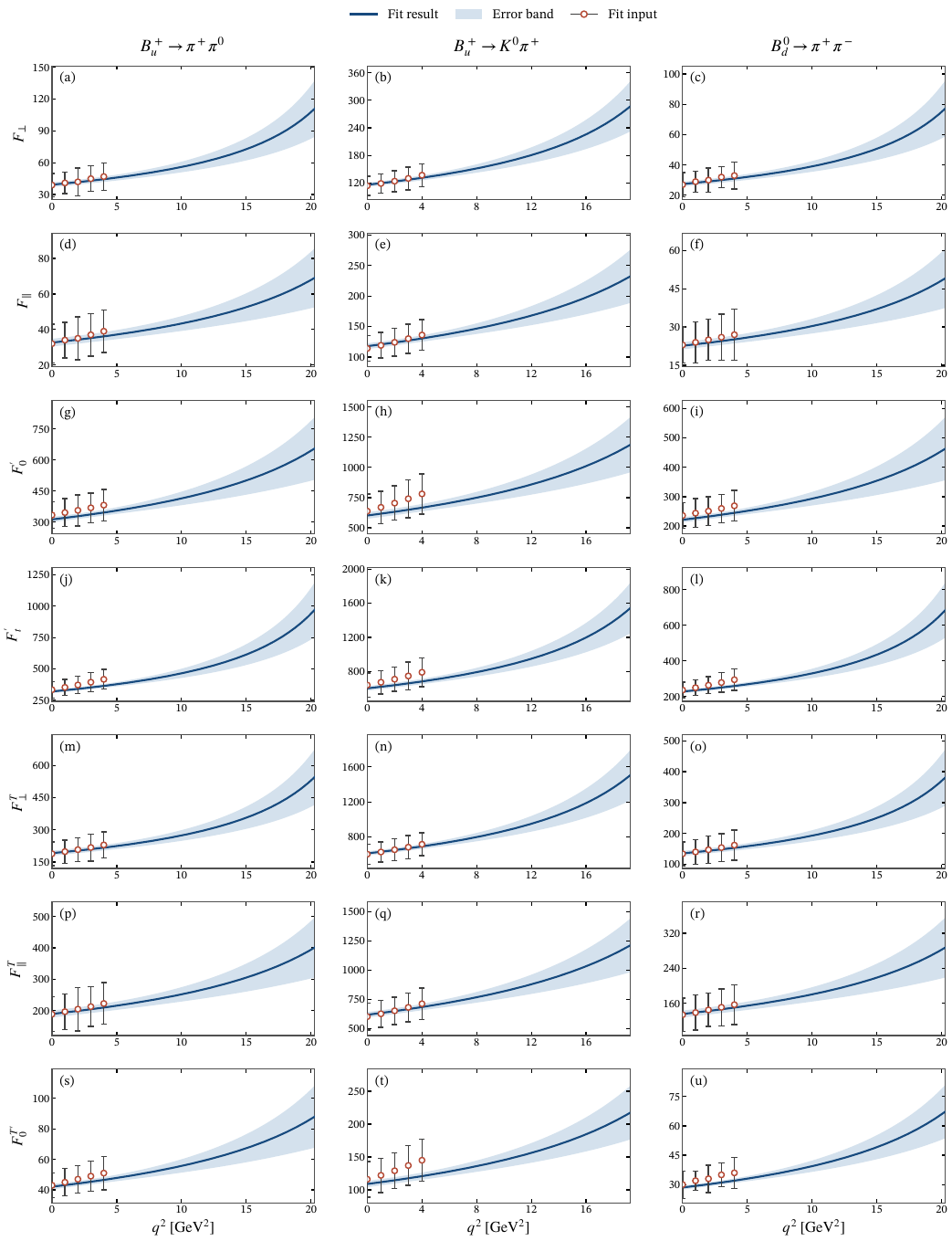}
    \caption{$q^2$ dependencies of the $B_u^+\to\pi^+\pi^0$, $B_u^+\to K^0\pi^+$ and $B_d^0\to\pi^+\pi^-$ transition form factors evaluated at the corresponding resonance masses $\omega_1=m_R$. The solid blue curves represent the fitted results, the shaded bands mark their uncertainties, and the red open circles with error bars denote the PQCD inputs.}
    \label{fig:fit_q2_wcenter_FCNC_1}
\end{figure}
\begin{figure}
    \centering
    \includegraphics[width=1\linewidth]{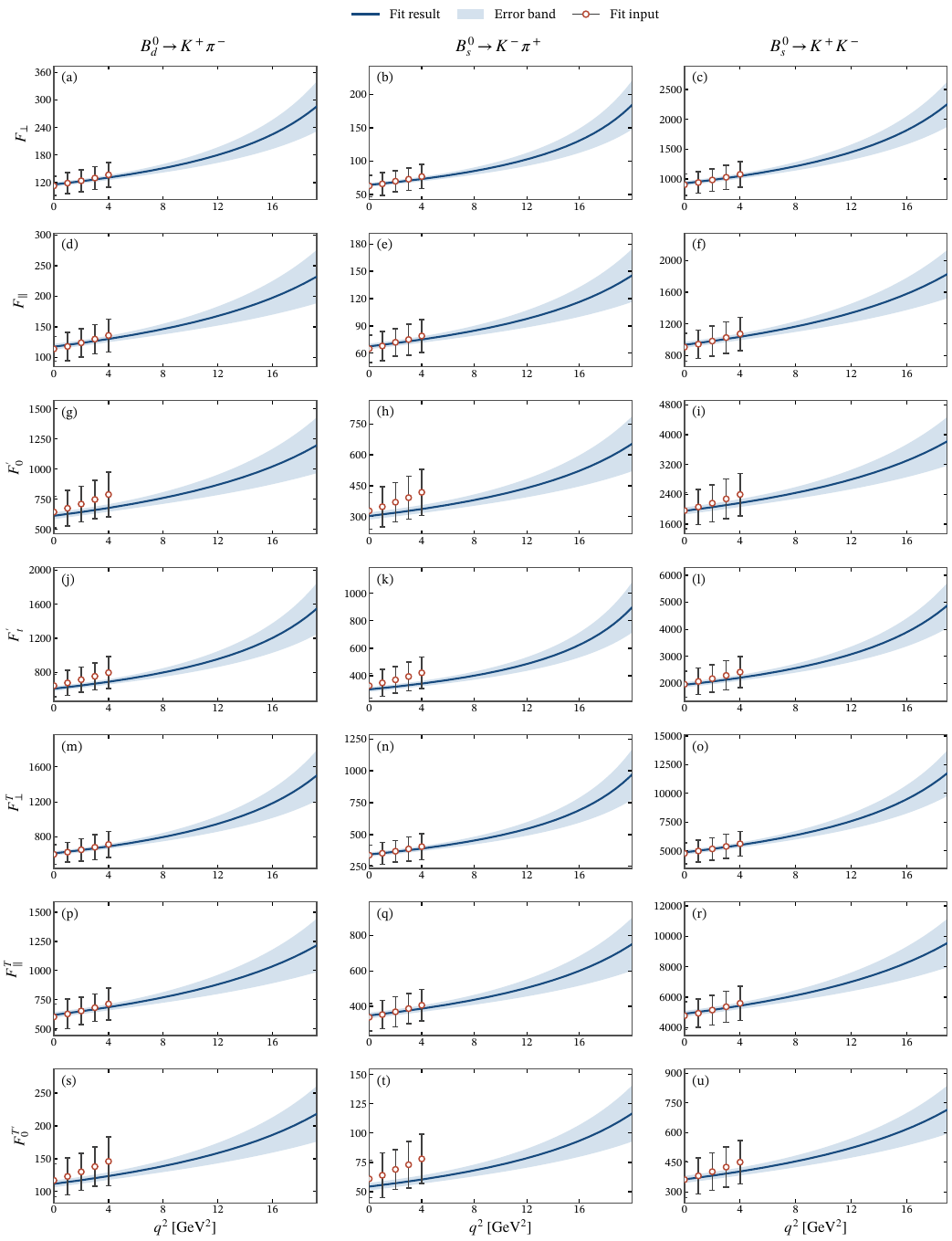}
    \caption{Similar to Figure~\ref{fig:fit_q2_wcenter_FCNC_1} but for the $B_d^0\to K^+\pi^-$, $B_s^0\to K^-\pi^+$ and $B_s^0\to K^+K^-$ transition form factors.
    }
    \label{fig:fit_q2_wcenter_FCNC_2}
\end{figure}
\begin{figure}
    \centering
    \includegraphics[width=1\linewidth]{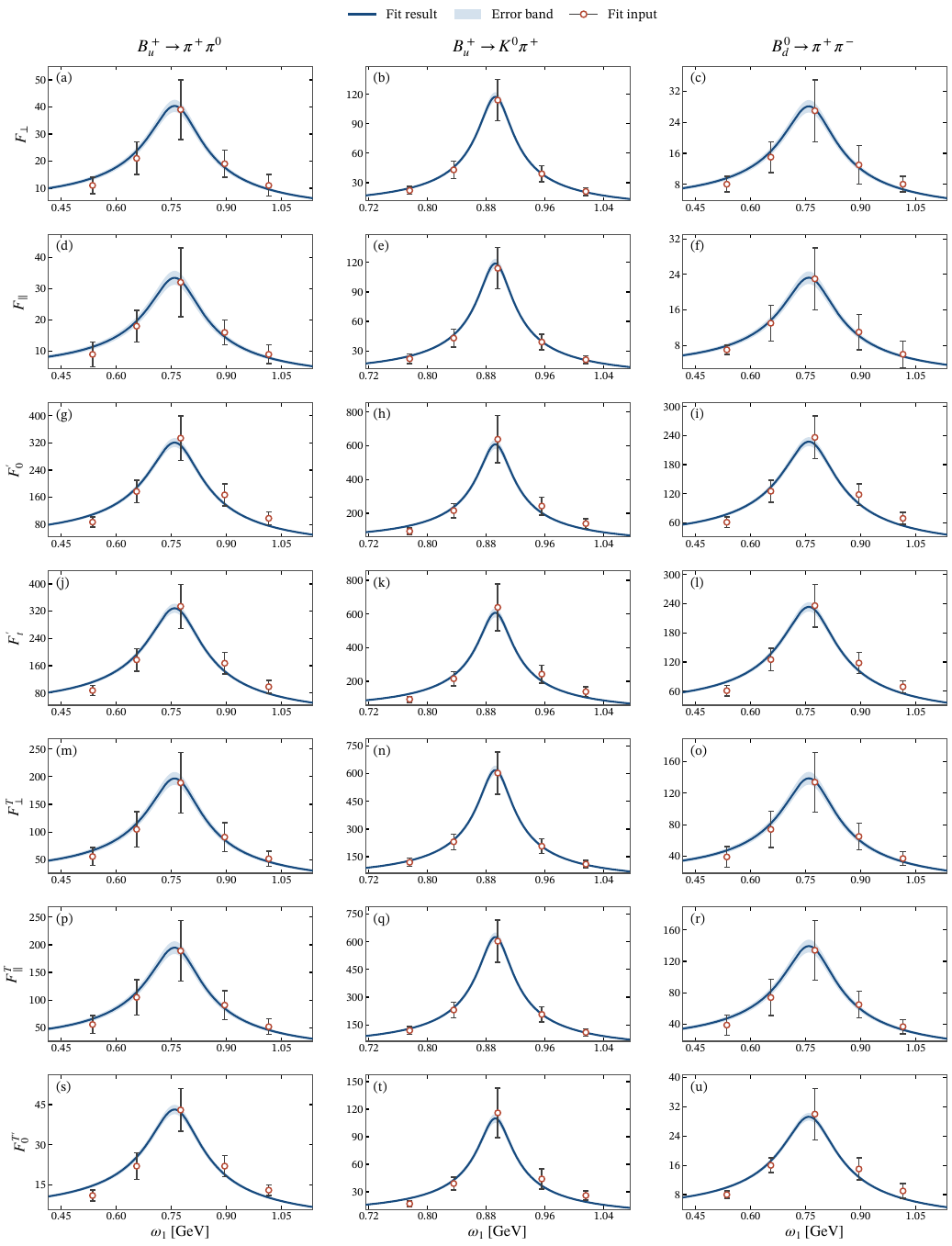}
    \caption{
    Dependencies of the $B_u^+\to\pi^+\pi^0$, $B_u^+\to K^0\pi^+$ and $B_d^0\to\pi^+\pi^-$ transition form factors on the meson-pair invariant mass $\omega_1$ at $q^2=0$. The plotting conventions are the same as in Figure~\ref{fig:fit_q2_wcenter_FCNC_1}.}
\label{fig:fit_w1_q2zero_FCNC_1}
\end{figure}
\begin{figure}
    \centering
    \includegraphics[width=1\linewidth]{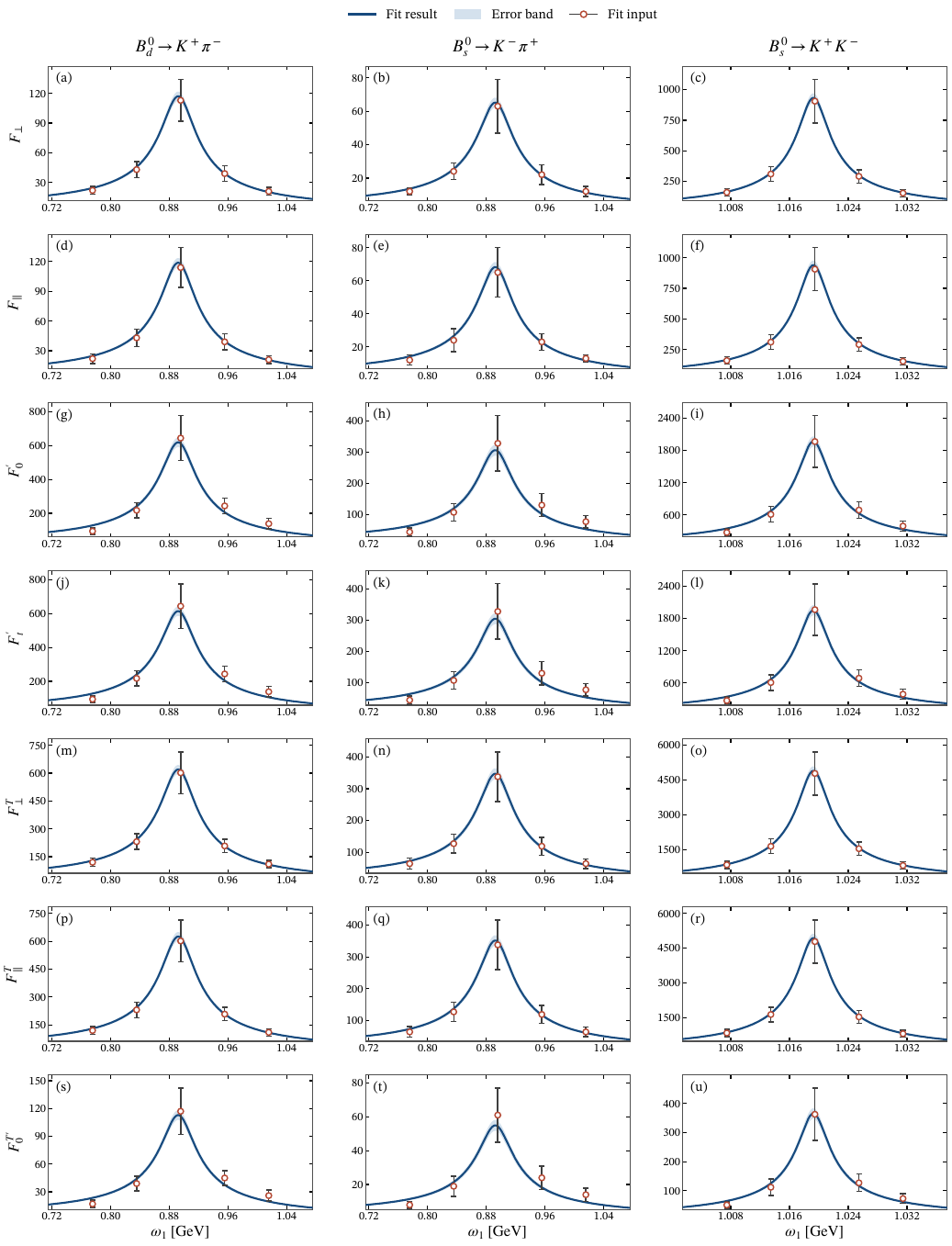}
    \caption{Similar to Figure~\ref{fig:fit_w1_q2zero_FCNC_1} but for the $B_d^0\to K^+\pi^-$, $B_s^0\to K^-\pi^+$ and $B_s^0\to K^+K^-$ transition form factors.
    }
    \label{fig:fit_w1_q2zero_FCNC_2}
\end{figure}
\begin{figure}
    \centering
    \includegraphics[width=0.95\linewidth]{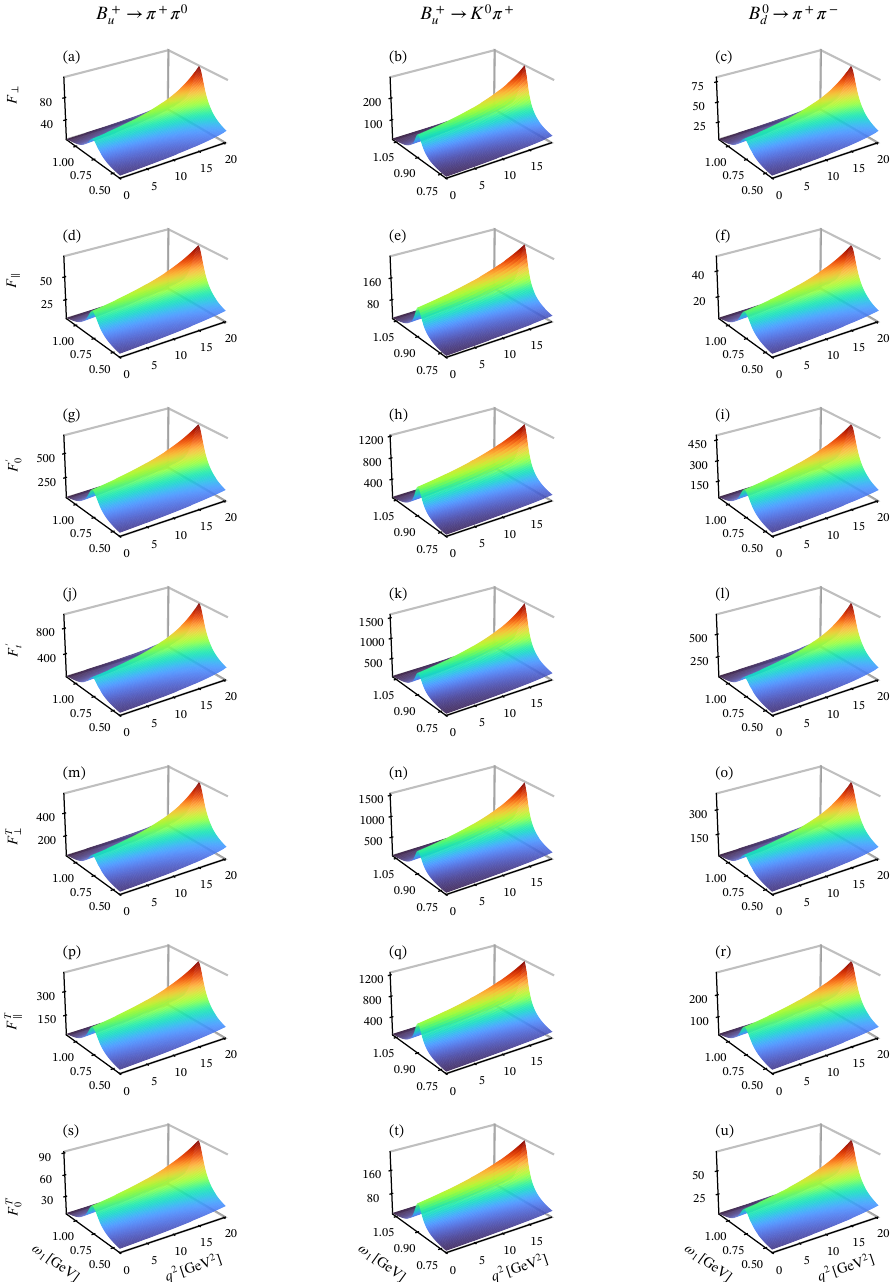}
    \caption{Dependencies of the fitted $B_u^+\to\pi^+\pi^0$, $B_u^+\to K^0\pi^+$, and $B_d^0\to\pi^+\pi^-$ transition form factors on $q^2$ and  $\omega_1$. Only the central values are displayed.}
    \label{fig:fit_surface_FCNC_1}
\end{figure}
\begin{figure}
    \centering
    \includegraphics[width=0.95\linewidth]{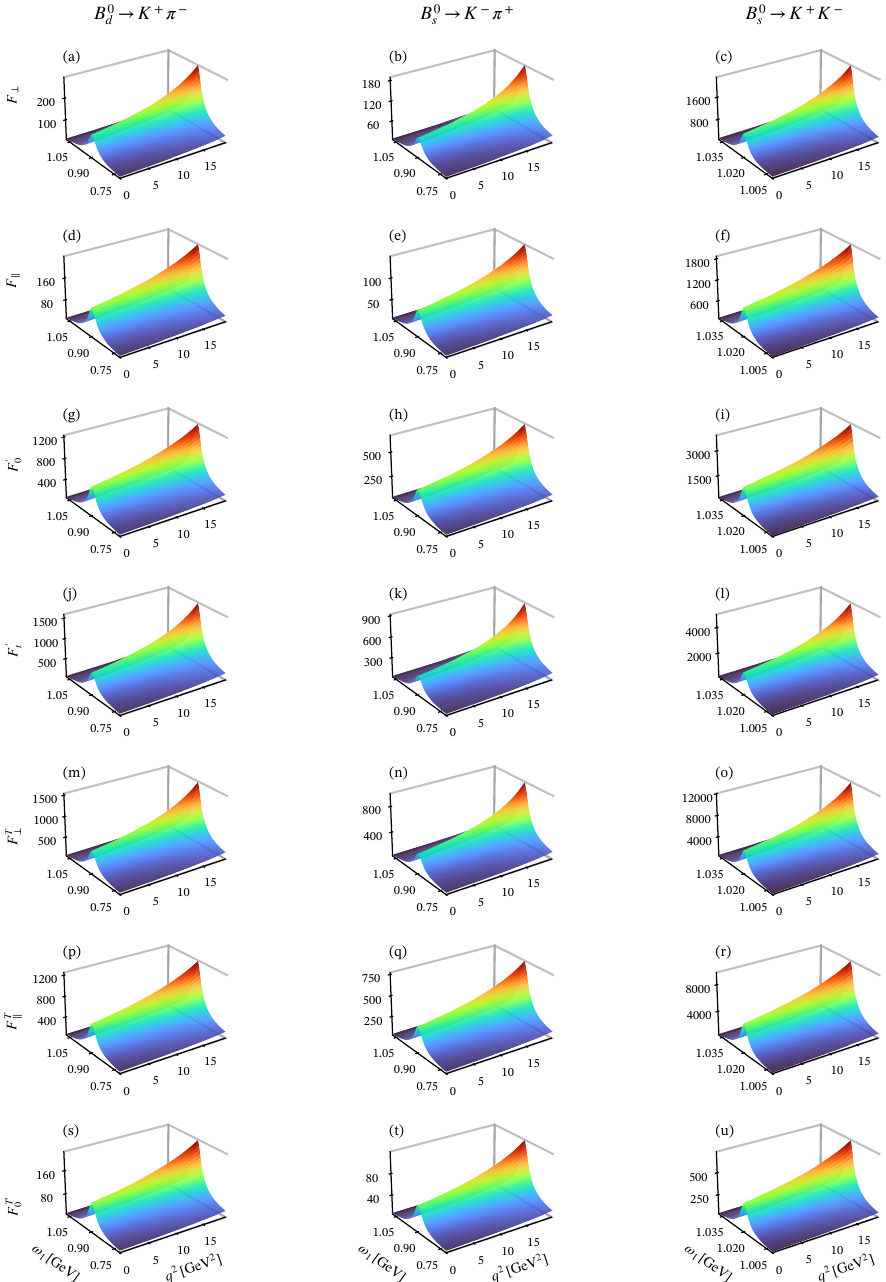}
    \caption{Similar to Figure~\ref{fig:fit_surface_FCNC_1} but for the $B_d^0\to K^+\pi^-$, $B_s^0\to K^-\pi^+$ and $B_s^0\to K^+K^-$ transition form factors.
    }
    \label{fig:fit_surface_FCNC_2}
\end{figure}
\clearpage
\section{Angular observables}\label{sec:D}
\begin{table}[htbp]
    \centering
    \scriptsize
    \renewcommand{\arraystretch}{1.1}
    \setlength{\tabcolsep}{3pt}
    \resizebox{\textwidth}{!}{
    \begin{tabular}{l*{6}{S[table-format=-1.3(3),separate-uncertainty=true,table-align-uncertainty=true,retain-zero-uncertainty=true]}}
    \toprule
    Observable & {$[q^2_{\min},4]$} & {$[4,8]$} & {$[8,12]$} & {$[12,16]$} & {$[16,q^2_{\max}]$} & {Total} \\
    \midrule
    \multicolumn{7}{c}{$B_u^+\to\pi^+\pi^0e^+e^-$}\\
    \midrule
    \quad $F_L$ & 0.488\pm0.031 & 0.848\pm0.025 & 0.724\pm0.054 & 0.611\pm0.092 & 0.508\pm0.141 & 0.616\pm0.063 \\
    \quad $A_{\mathrm{FB}}$ & -0.026\pm0.002 & 0.086\pm0.018 & 0.187\pm0.038 & 0.266\pm0.064 & 0.315\pm0.094 & 0.154\pm0.039 \\
    \quad $P_1$ & 0.013\pm0.083 & 0.261\pm0.130 & 0.283\pm0.166 & 0.323\pm0.217 & 0.396\pm0.288 & 0.226\pm0.155 \\
    \quad $P_2$ & -0.037\pm0.001 & 0.378\pm0.030 & 0.453\pm0.025 & 0.455\pm0.036 & 0.427\pm0.058 & 0.275\pm0.038 \\
    \quad $P_3(10^{-3})$ & -0.201\pm0.140 & 0.093\pm0.229 & 2.240\pm2.680 & 2.050\pm3.520 & 2.300\pm5.680 & 1.250\pm2.490 \\
    \quad $P_4^\prime$ & -0.101\pm0.027 & 0.777\pm0.084 & 0.828\pm0.100 & 0.816\pm0.133 & 0.773\pm0.186 & 0.526\pm0.094 \\
    \quad $P_5^\prime$ & -0.083\pm0.028 & 1.060\pm0.064 & 1.110\pm0.074 & 1.120\pm0.093 & 1.110\pm0.119 & 0.741\pm0.087 \\
    \quad $P_6^\prime(10^{-2})$ & -1.290\pm0.058 & -1.150\pm0.140 & -0.544\pm0.100 & -0.314\pm0.092 & -0.209\pm0.106 & -0.681\pm0.096 \\
    \quad $P_8^\prime(10^{-2})$ & -1.090\pm0.048 & -0.070\pm0.020 & 1.710\pm0.353 & 1.470\pm0.519 & 1.560\pm0.976 & 0.604\pm0.337 \\
    \midrule
    \multicolumn{7}{c}{$B_u^+\to\pi^+\pi^0\mu^+\mu^-$}\\
    \midrule
    \quad $F_L$ & 0.799\pm0.019 & 0.849\pm0.024 & 0.725\pm0.054 & 0.612\pm0.091 & 0.509\pm0.141 & 0.689\pm0.066 \\
    \quad $A_{\mathrm{FB}}$ & -0.039\pm0.004 & 0.086\pm0.018 & 0.187\pm0.038 & 0.265\pm0.064 & 0.314\pm0.093 & 0.173\pm0.044 \\
    \quad $P_1$ & 0.028\pm0.078 & 0.261\pm0.130 & 0.283\pm0.166 & 0.323\pm0.217 & 0.396\pm0.288 & 0.309\pm0.205 \\
    \quad $P_2$ & -0.168\pm0.008 & 0.378\pm0.030 & 0.453\pm0.025 & 0.455\pm0.036 & 0.427\pm0.058 & 0.383\pm0.038 \\
    \quad $P_3(10^{-3})$ & -0.973\pm0.676 & 0.096\pm0.232 & 2.240\pm2.680 & 2.050\pm3.520 & 2.300\pm5.680 & 1.730\pm3.440 \\
    \quad $P_4^\prime$ & -0.073\pm0.057 & 0.777\pm0.084 & 0.828\pm0.100 & 0.816\pm0.133 & 0.773\pm0.186 & 0.646\pm0.112 \\
    \quad $P_5^\prime$ & -0.019\pm0.059 & 1.060\pm0.064 & 1.110\pm0.074 & 1.120\pm0.093 & 1.110\pm0.119 & 0.902\pm0.085 \\
    \quad $P_6^\prime(10^{-2})$ & -2.380\pm0.105 & -1.150\pm0.140 & -0.544\pm0.100 & -0.314\pm0.092 & -0.209\pm0.106 & -0.712\pm0.125 \\
    \quad $P_8^\prime(10^{-2})$ & -1.970\pm0.091 & -0.067\pm0.020 & 1.710\pm0.353 & 1.470\pm0.519 & 1.560\pm0.977 & 0.803\pm0.416 \\
    \midrule
    \multicolumn{7}{c}{$B_u^+\to K^0\pi^+ e^+e^-$}\\
    \midrule
    \quad $F_L$ & 0.378\pm0.027 & 0.800\pm0.028 & 0.655\pm0.056 & 0.538\pm0.087 & 0.459\pm0.115 & 0.544\pm0.055 \\
    \quad $A_{\mathrm{FB}}$ & -0.031\pm0.002 & 0.119\pm0.020 & 0.244\pm0.041 & 0.332\pm0.064 & 0.373\pm0.082 & 0.176\pm0.035 \\
    \quad $P_1$ & -0.010\pm0.055 & 0.022\pm0.108 & 0.054\pm0.150 & 0.102\pm0.206 & 0.161\pm0.265 & 0.054\pm0.119 \\
    \quad $P_2$ & -0.036\pm0.001 & 0.398\pm0.018 & 0.473\pm0.007 & 0.479\pm0.011 & 0.459\pm0.021 & 0.265\pm0.029 \\
    \quad $P_3(10^{-3})$ & 0.002\pm0.076 & -0.004\pm0.259 & -0.041\pm2.350 & -0.044\pm3.210 & -0.063\pm5.330 & -0.025\pm1.890 \\
    \quad $P_4^\prime$ & -0.092\pm0.019 & 0.919\pm0.060 & 0.957\pm0.078 & 0.942\pm0.109 & 0.913\pm0.145 & 0.597\pm0.073 \\
    \quad $P_5^\prime$ & -0.117\pm0.020 & 0.937\pm0.059 & 0.998\pm0.073 & 1.020\pm0.097 & 1.010\pm0.120 & 0.629\pm0.073 \\
    \quad $P_6^\prime(10^{-2})$ & -1.380\pm0.043 & -1.100\pm0.114 & -0.480\pm0.090 & -0.249\pm0.090 & -0.154\pm0.105 & -0.706\pm0.081 \\
    \quad $P_8^\prime(10^{-2})$ & -0.768\pm0.024 & -0.013\pm0.022 & 1.560\pm0.304 & 1.240\pm0.469 & 1.300\pm0.882 & 0.509\pm0.266 \\
    \midrule
    \multicolumn{7}{c}{$B_u^+\to K^0\pi^+ \mu^+\mu^-$}\\
    \midrule
    \quad $F_L$ & 0.719\pm0.023 & 0.802\pm0.027 & 0.656\pm0.055 & 0.539\pm0.086 & 0.460\pm0.114 & 0.636\pm0.059 \\
    \quad $A_{\mathrm{FB}}$ & -0.054\pm0.005 & 0.118\pm0.020 & 0.244\pm0.041 & 0.332\pm0.063 & 0.372\pm0.081 & 0.207\pm0.041 \\
    \quad $P_1$ & -0.006\pm0.053 & 0.022\pm0.108 & 0.054\pm0.150 & 0.102\pm0.206 & 0.161\pm0.265 & 0.085\pm0.174 \\
    \quad $P_2$ & -0.169\pm0.006 & 0.398\pm0.018 & 0.473\pm0.007 & 0.479\pm0.011 & 0.459\pm0.021 & 0.395\pm0.020 \\
    \quad $P_3(10^{-3})$ & 0.011\pm0.386 & -0.004\pm0.262 & -0.041\pm2.350 & -0.044\pm3.210 & -0.063\pm5.330 & -0.037\pm2.800 \\
    \quad $P_4^\prime$ & -0.041\pm0.041 & 0.919\pm0.060 & 0.957\pm0.078 & 0.942\pm0.109 & 0.913\pm0.145 & 0.758\pm0.085 \\
    \quad $P_5^\prime$ & -0.090\pm0.042 & 0.937\pm0.059 & 0.998\pm0.073 & 1.020\pm0.097 & 1.010\pm0.120 & 0.799\pm0.079 \\
    \quad $P_6^\prime(10^{-2})$ & -2.550\pm0.081 & -1.100\pm0.114 & -0.480\pm0.090 & -0.249\pm0.090 & -0.154\pm0.105 & -0.750\pm0.109 \\
    \quad $P_8^\prime(10^{-2})$ & -1.450\pm0.047 & -0.011\pm0.023 & 1.560\pm0.304 & 1.240\pm0.469 & 1.300\pm0.882 & 0.685\pm0.336 \\
    \bottomrule
    \end{tabular}
    }
    \caption{Predictions for the longitudinal polarization fraction $F_L$, lepton forward–backward asymmetry $A_{\mathrm{FB}}$, and optimized angular observables $P_{1,2,3}$ and $P_{4,5,6,8}'$ in the $B_u^+$ meson decays in the designated $q^2$ bins in units of $\mathrm{GeV}^2$ with $q_{\min}^2=4m_\ell^2$. The hadronic invariant-mass windows are set to $0.30<m_{\pi\pi}<1.10~\mathrm{GeV}$ and $0.75<m_{K\pi}<1.20~\mathrm{GeV}$.}
    \label{tab:obs_bu}
\end{table}
\begin{table}[htbp]
    \centering
    \scriptsize
    \renewcommand{\arraystretch}{1.1}
    \setlength{\tabcolsep}{3pt}
    \resizebox{\textwidth}{!}{
    \begin{tabular}{l*{6}{S[table-format=-1.3(3),separate-uncertainty=true,table-align-uncertainty=true,retain-zero-uncertainty=true]}}
    \toprule
    Observable & {$[q^2_{\min},4]$} & {$[4,8]$} & {$[8,12]$} & {$[12,16]$} & {$[16,q^2_{\max}]$} & {Total} \\
    \midrule
    \multicolumn{7}{c}{$B_d^0\to\pi^+\pi^-e^+e^-$}\\
    \midrule
    \quad $F_L$ & 0.489\pm0.030 & 0.854\pm0.024 & 0.731\pm0.053 & 0.618\pm0.091 & 0.514\pm0.141 & 0.621\pm0.062 \\
    \quad $A_{\mathrm{FB}}$ & -0.026\pm0.002 & 0.082\pm0.017 & 0.182\pm0.037 & 0.261\pm0.063 & 0.313\pm0.093 & 0.150\pm0.038 \\
    \quad $P_1$ & -0.001\pm0.082 & 0.262\pm0.127 & 0.281\pm0.164 & 0.315\pm0.216 & 0.383\pm0.289 & 0.213\pm0.153 \\
    \quad $P_2$ & -0.037\pm0.001 & 0.372\pm0.030 & 0.452\pm0.025 & 0.456\pm0.035 & 0.429\pm0.056 & 0.272\pm0.037 \\
    \quad $P_3(10^{-3})$ & -0.215\pm0.135 & 0.100\pm0.235 & 2.450\pm2.710 & 2.210\pm3.560 & 2.440\pm5.750 & 1.320\pm2.500 \\
    \quad $P_4^\prime$ & -0.109\pm0.025 & 0.770\pm0.082 & 0.828\pm0.098 & 0.820\pm0.131 & 0.782\pm0.184 & 0.520\pm0.092 \\
    \quad $P_5^\prime$ & -0.085\pm0.027 & 1.060\pm0.063 & 1.110\pm0.073 & 1.120\pm0.093 & 1.110\pm0.120 & 0.731\pm0.088 \\
    \quad $P_6^\prime(10^{-2})$ & -1.300\pm0.057 & -1.200\pm0.143 & -0.563\pm0.102 & -0.321\pm0.094 & -0.207\pm0.108 & -0.695\pm0.097 \\
    \quad $P_8^\prime(10^{-2})$ & -1.080\pm0.048 & -0.072\pm0.020 & 1.740\pm0.357 & 1.470\pm0.522 & 1.480\pm0.986 & 0.582\pm0.338 \\
    \midrule
    \multicolumn{7}{c}{$B_d^0\to\pi^+\pi^-\mu^+\mu^-$}\\
    \midrule
    \quad $F_L$ & 0.799\pm0.019 & 0.855\pm0.024 & 0.732\pm0.052 & 0.619\pm0.091 & 0.514\pm0.141 & 0.695\pm0.065 \\
    \quad $A_{\mathrm{FB}}$ & -0.039\pm0.004 & 0.081\pm0.017 & 0.181\pm0.037 & 0.261\pm0.063 & 0.312\pm0.093 & 0.169\pm0.043 \\
    \quad $P_1$ & 0.013\pm0.078 & 0.262\pm0.127 & 0.281\pm0.164 & 0.315\pm0.216 & 0.383\pm0.289 & 0.299\pm0.204 \\
    \quad $P_2$ & -0.170\pm0.007 & 0.372\pm0.030 & 0.452\pm0.025 & 0.456\pm0.035 & 0.429\pm0.056 & 0.382\pm0.037 \\
    \quad $P_3(10^{-3})$ & -1.040\pm0.652 & 0.103\pm0.237 & 2.450\pm2.710 & 2.210\pm3.560 & 2.440\pm5.750 & 1.850\pm3.480 \\
    \quad $P_4^\prime$ & -0.092\pm0.054 & 0.770\pm0.082 & 0.828\pm0.098 & 0.820\pm0.131 & 0.782\pm0.184 & 0.643\pm0.110 \\
    \quad $P_5^\prime$ & -0.026\pm0.059 & 1.060\pm0.063 & 1.110\pm0.073 & 1.120\pm0.093 & 1.110\pm0.120 & 0.896\pm0.085 \\
    \quad $P_6^\prime(10^{-2})$ & -2.410\pm0.103 & -1.190\pm0.143 & -0.563\pm0.102 & -0.321\pm0.094 & -0.207\pm0.108 & -0.730\pm0.127 \\
    \quad $P_8^\prime(10^{-2})$ & -1.960\pm0.091 & -0.069\pm0.020 & 1.740\pm0.357 & 1.470\pm0.523 & 1.480\pm0.986 & 0.781\pm0.419 \\
    \midrule
    \multicolumn{7}{c}{$B_d^0\to K^+\pi^- e^+e^-$}\\
    \midrule
    \quad $F_L$ & 0.380\pm0.027 & 0.803\pm0.027 & 0.658\pm0.055 & 0.540\pm0.087 & 0.461\pm0.115 & 0.546\pm0.055 \\
    \quad $A_{\mathrm{FB}}$ & -0.031\pm0.002 & 0.117\pm0.020 & 0.242\pm0.041 & 0.331\pm0.064 & 0.372\pm0.082 & 0.174\pm0.035 \\
    \quad $P_1$ & -0.008\pm0.055 & 0.020\pm0.109 & 0.052\pm0.150 & 0.100\pm0.206 & 0.160\pm0.265 & 0.053\pm0.119 \\
    \quad $P_2$ & -0.036\pm0.001 & 0.397\pm0.018 & 0.473\pm0.007 & 0.479\pm0.011 & 0.459\pm0.021 & 0.264\pm0.029 \\
    \quad $P_3(10^{-3})$ & 0.005\pm0.075 & -0.004\pm0.260 & -0.055\pm2.360 & -0.042\pm3.220 & -0.042\pm5.340 & -0.023\pm1.890 \\
    \quad $P_4^\prime$ & -0.093\pm0.019 & 0.920\pm0.060 & 0.958\pm0.078 & 0.942\pm0.109 & 0.913\pm0.145 & 0.596\pm0.073 \\
    \quad $P_5^\prime$ & -0.119\pm0.020 & 0.935\pm0.059 & 0.997\pm0.074 & 1.020\pm0.097 & 1.010\pm0.120 & 0.626\pm0.073 \\
    \quad $P_6^\prime(10^{-2})$ & -1.380\pm0.042 & -1.100\pm0.114 & -0.481\pm0.091 & -0.250\pm0.091 & -0.156\pm0.106 & -0.707\pm0.081 \\
    \quad $P_8^\prime(10^{-2})$ & -0.767\pm0.024 & -0.014\pm0.022 & 1.570\pm0.305 & 1.240\pm0.471 & 1.310\pm0.886 & 0.509\pm0.267 \\
    \midrule
    \multicolumn{7}{c}{$B_d^0\to K^+\pi^- \mu^+\mu^-$}\\
    \midrule
    \quad $F_L$ & 0.722\pm0.023 & 0.804\pm0.027 & 0.659\pm0.055 & 0.541\pm0.087 & 0.461\pm0.115 & 0.639\pm0.058 \\
    \quad $A_{\mathrm{FB}}$ & -0.054\pm0.005 & 0.117\pm0.020 & 0.241\pm0.041 & 0.330\pm0.064 & 0.371\pm0.082 & 0.205\pm0.041 \\
    \quad $P_1$ & -0.005\pm0.053 & 0.020\pm0.109 & 0.052\pm0.150 & 0.100\pm0.206 & 0.160\pm0.265 & 0.083\pm0.174 \\
    \quad $P_2$ & -0.170\pm0.006 & 0.397\pm0.018 & 0.473\pm0.007 & 0.479\pm0.011 & 0.459\pm0.021 & 0.394\pm0.020 \\
    \quad $P_3(10^{-3})$ & 0.023\pm0.385 & -0.004\pm0.262 & -0.055\pm2.360 & -0.042\pm3.220 & -0.042\pm5.340 & -0.034\pm2.810 \\
    \quad $P_4^\prime$ & -0.042\pm0.041 & 0.920\pm0.060 & 0.958\pm0.078 & 0.942\pm0.109 & 0.913\pm0.145 & 0.758\pm0.085 \\
    \quad $P_5^\prime$ & -0.094\pm0.042 & 0.936\pm0.059 & 0.997\pm0.074 & 1.020\pm0.097 & 1.010\pm0.120 & 0.797\pm0.079 \\
    \quad $P_6^\prime(10^{-2})$ & -2.550\pm0.080 & -1.100\pm0.114 & -0.481\pm0.091 & -0.250\pm0.091 & -0.156\pm0.106 & -0.752\pm0.110 \\
    \quad $P_8^\prime(10^{-2})$ & -1.460\pm0.047 & -0.011\pm0.023 & 1.570\pm0.305 & 1.240\pm0.471 & 1.310\pm0.886 & 0.685\pm0.337 \\
    \bottomrule
    \end{tabular}
    }
    \caption{Similar to Table~\ref{tab:obs_bu} but for the $B_d^0$ meson decays.
    }
    \label{tab:obs_bd}
\end{table}
\begin{table}[htbp]
    \centering
    \scriptsize
    \renewcommand{\arraystretch}{1.1}
    \setlength{\tabcolsep}{3pt}
    \resizebox{\textwidth}{!}{
    \begin{tabular}{l*{6}{S[table-format=-1.3(3),separate-uncertainty=true,table-align-uncertainty=true,retain-zero-uncertainty=true]}}
    \toprule
    Observable & {$[q^2_{\min},4]$} & {$[4,8]$} & {$[8,12]$} & {$[12,16]$} & {$[16,q^2_{\max}]$} & {Total} \\
    \midrule
    \multicolumn{7}{c}{$B_s^0\to K^-\pi^+ e^+e^-$}\\
    \midrule
    \quad $F_L$ & 0.342\pm0.032 & 0.758\pm0.035 & 0.597\pm0.062 & 0.474\pm0.088 & 0.386\pm0.112 & 0.479\pm0.061 \\
    \quad $A_{\mathrm{FB}}$ & -0.033\pm0.002 & 0.143\pm0.025 & 0.286\pm0.046 & 0.379\pm0.065 & 0.423\pm0.081 & 0.216\pm0.042 \\
    \quad $P_1$ & -0.012\pm0.068 & -0.014\pm0.114 & 0.024\pm0.153 & 0.080\pm0.207 & 0.160\pm0.269 & 0.051\pm0.134 \\
    \quad $P_2$ & -0.036\pm0.001 & 0.395\pm0.020 & 0.473\pm0.007 & 0.480\pm0.009 & 0.459\pm0.022 & 0.285\pm0.030 \\
    \quad $P_3(10^{-3})$ & 0.037\pm0.110 & -0.013\pm0.217 & -0.375\pm2.440 & -0.312\pm3.270 & -0.325\pm5.350 & -0.179\pm2.190 \\
    \quad $P_4^\prime$ & -0.064\pm0.022 & 0.937\pm0.062 & 0.973\pm0.079 & 0.953\pm0.108 & 0.913\pm0.147 & 0.631\pm0.078 \\
    \quad $P_5^\prime$ & -0.115\pm0.022 & 0.915\pm0.063 & 0.982\pm0.076 & 1.010\pm0.098 & 1.010\pm0.121 & 0.645\pm0.078 \\
    \quad $P_6^\prime(10^{-2})$ & -1.290\pm0.048 & -1.100\pm0.124 & -0.481\pm0.094 & -0.250\pm0.091 & -0.149\pm0.106 & -0.650\pm0.085 \\
    \quad $P_8^\prime(10^{-2})$ & -1.070\pm0.040 & -0.072\pm0.020 & 1.590\pm0.316 & 1.280\pm0.478 & 1.300\pm0.897 & 0.482\pm0.307 \\
    \midrule
    \multicolumn{7}{c}{$B_s^0\to K^-\pi^+ \mu^+\mu^-$}\\
    \midrule
    \quad $F_L$ & 0.685\pm0.030 & 0.760\pm0.035 & 0.598\pm0.062 & 0.475\pm0.088 & 0.387\pm0.112 & 0.563\pm0.068 \\
    \quad $A_{\mathrm{FB}}$ & -0.060\pm0.007 & 0.143\pm0.025 & 0.285\pm0.046 & 0.378\pm0.065 & 0.422\pm0.081 & 0.255\pm0.049 \\
    \quad $P_1$ & -0.009\pm0.064 & -0.014\pm0.114 & 0.024\pm0.153 & 0.080\pm0.207 & 0.160\pm0.269 & 0.076\pm0.186 \\
    \quad $P_2$ & -0.167\pm0.006 & 0.395\pm0.020 & 0.473\pm0.007 & 0.480\pm0.009 & 0.459\pm0.022 & 0.404\pm0.020 \\
    \quad $P_3(10^{-3})$ & 0.181\pm0.539 & -0.014\pm0.220 & -0.375\pm2.440 & -0.312\pm3.270 & -0.325\pm5.360 & -0.255\pm3.100 \\
    \quad $P_4^\prime$ & 0.009\pm0.047 & 0.937\pm0.062 & 0.973\pm0.079 & 0.953\pm0.108 & 0.913\pm0.147 & 0.777\pm0.090 \\
    \quad $P_5^\prime$ & -0.097\pm0.047 & 0.915\pm0.063 & 0.982\pm0.076 & 1.010\pm0.098 & 1.010\pm0.121 & 0.796\pm0.083 \\
    \quad $P_6^\prime(10^{-2})$ & -2.390\pm0.091 & -1.100\pm0.124 & -0.481\pm0.094 & -0.250\pm0.091 & -0.149\pm0.106 & -0.679\pm0.110 \\
    \quad $P_8^\prime(10^{-2})$ & -1.950\pm0.074 & -0.070\pm0.020 & 1.590\pm0.316 & 1.280\pm0.478 & 1.300\pm0.897 & 0.665\pm0.377 \\
    \midrule
    \multicolumn{7}{c}{$B_s^0\to K^+K^-   e^+e^-$}\\
    \midrule
    \quad $F_L$ & 0.400\pm0.029 & 0.819\pm0.026 & 0.681\pm0.051 & 0.565\pm0.081 & 0.485\pm0.105 & 0.571\pm0.051 \\
    \quad $A_{\mathrm{FB}}$ & -0.031\pm0.002 & 0.107\pm0.018 & 0.226\pm0.038 & 0.312\pm0.059 & 0.354\pm0.074 & 0.162\pm0.031 \\
    \quad $P_1$ & -0.006\pm0.056 & 0.029\pm0.105 & 0.061\pm0.142 & 0.109\pm0.192 & 0.165\pm0.239 & 0.057\pm0.108 \\
    \quad $P_2$ & -0.037\pm0.001 & 0.395\pm0.018 & 0.472\pm0.007 & 0.479\pm0.011 & 0.458\pm0.019 & 0.260\pm0.027 \\
    \quad $P_3(10^{-3})$ & -0.000\pm0.075 & 0.001\pm0.253 & 0.008\pm2.270 & 0.012\pm3.030 & 0.020\pm5.020 & 0.007\pm1.730 \\
    \quad $P_4^\prime$ & -0.095\pm0.019 & 0.913\pm0.058 & 0.952\pm0.074 & 0.936\pm0.102 & 0.909\pm0.131 & 0.587\pm0.067 \\
    \quad $P_5^\prime$ & -0.121\pm0.020 & 0.936\pm0.057 & 0.998\pm0.069 & 1.020\pm0.090 & 1.010\pm0.107 & 0.621\pm0.068 \\
    \quad $P_6^\prime(10^{-2})$ & -1.370\pm0.043 & -1.100\pm0.112 & -0.477\pm0.087 & -0.245\pm0.085 & -0.153\pm0.097 & -0.709\pm0.076 \\
    \quad $P_8^\prime(10^{-2})$ & -0.764\pm0.025 & -0.011\pm0.022 & 1.560\pm0.295 & 1.220\pm0.449 & 1.310\pm0.838 & 0.497\pm0.247 \\
    \midrule
    \multicolumn{7}{c}{$B_s^0\to K^+K^-   \mu^+\mu^-$}\\
    \midrule
    \quad $F_L$ & 0.737\pm0.023 & 0.820\pm0.025 & 0.682\pm0.051 & 0.566\pm0.080 & 0.486\pm0.105 & 0.663\pm0.053 \\
    \quad $A_{\mathrm{FB}}$ & -0.051\pm0.005 & 0.107\pm0.018 & 0.225\pm0.038 & 0.311\pm0.059 & 0.353\pm0.074 & 0.190\pm0.037 \\
    \quad $P_1$ & -0.002\pm0.054 & 0.029\pm0.105 & 0.061\pm0.142 & 0.109\pm0.192 & 0.165\pm0.239 & 0.089\pm0.159 \\
    \quad $P_2$ & -0.170\pm0.005 & 0.395\pm0.018 & 0.472\pm0.007 & 0.479\pm0.011 & 0.458\pm0.019 & 0.391\pm0.019 \\
    \quad $P_3(10^{-3})$ & -0.000\pm0.381 & 0.001\pm0.255 & 0.008\pm2.270 & 0.012\pm3.030 & 0.020\pm5.010 & 0.010\pm2.600 \\
    \quad $P_4^\prime$ & -0.048\pm0.041 & 0.913\pm0.058 & 0.952\pm0.074 & 0.936\pm0.102 & 0.909\pm0.131 & 0.751\pm0.079 \\
    \quad $P_5^\prime$ & -0.099\pm0.042 & 0.936\pm0.057 & 0.998\pm0.069 & 1.020\pm0.090 & 1.010\pm0.107 & 0.795\pm0.073 \\
    \quad $P_6^\prime(10^{-2})$ & -2.540\pm0.081 & -1.100\pm0.112 & -0.477\pm0.087 & -0.245\pm0.085 & -0.153\pm0.097 & -0.757\pm0.103 \\
    \quad $P_8^\prime(10^{-2})$ & -1.450\pm0.047 & -0.008\pm0.022 & 1.560\pm0.295 & 1.220\pm0.449 & 1.310\pm0.838 & 0.673\pm0.313 \\
    \bottomrule
    \end{tabular}
    }
    \caption{Similar to Table~\ref{tab:obs_bu} but for the $B_s^0$ meson decays.
    }
    \label{tab:obs_bs}
\end{table}
\clearpage
\acknowledgments
We thank S. Cheng, S.P. Jin and K.W. Chen for helpful discussions. This work is supported by the National Natural Science Foundation of China under Grant Nos. 12675119, 12675120, 12322503, 12675124, 12375088, 12335003, and 12405113. CQZ is supported by the Postgraduate Research \& Practice Innovation Program of Jiangsu Province under Grant No. KYCX25\_1937.
\bibliographystyle{JHEP}
\bibliography{ref}

@article{Yan:2025ocu,
    author = "Yan, Da-Cheng and Li, Hsiang-nan and Rui, Zhou and Xiao, Zhen-Jun and Li, Ya",
    title = "{Improved global determination of two-meson distribution amplitudes from multi-body B decays}",
    eprint = "2501.15150",
    archivePrefix = "arXiv",
    primaryClass = "hep-ph",
    doi = "10.1140/epjc/s10052-025-14130-z",
    journal = "Eur. Phys. J. C",
    volume = "85",
    number = "4",
    pages = "444",
    year = "2025"
}

@article{Rui:2021kbn,
    author = "Rui, Zhou and Li, Ya and Li, Hsiang-nan",
    title = "{Four-body decays $B_{(s)} \rightarrow (K\pi)_{S/P} (K\pi)_{S/P}$ in the perturbative QCD approach}",
    eprint = "2103.00642",
    archivePrefix = "arXiv",
    primaryClass = "hep-ph",
    doi = "10.1007/JHEP05(2021)082",
    journal = "JHEP",
    volume = "05",
    pages = "082",
    year = "2021"
}

@article{BaBar:2012bdw,
    author = "Lees, J. P. and others",
    collaboration = "B\textnormal{a}B\textnormal{ar}",
    title = "{Precise Measurement of the $e^+ e^- \to \pi^+\pi^- (\gamma)$ Cross Section with the Initial-State Radiation Method at BABAR}",
    eprint = "1205.2228",
    archivePrefix = "arXiv",
    primaryClass = "hep-ex",
    reportNumber = "BABAR-PUB-12-003",
    doi = "10.1103/PhysRevD.86.032013",
    journal = "Phys. Rev. D",
    volume = "86",
    pages = "032013",
    year = "2012"
}

@article{Buchalla:1995vs,
    author = "Buchalla, Gerhard and Buras, Andrzej J. and Lautenbacher, Markus E.",
    title = "{Weak Decays beyond Leading Logarithms}",
    eprint = "hep-ph/9512380",
    archivePrefix = "arXiv",
    reportNumber = "SLAC-PUB-7009, SLAC-PUB-95-7009, MPI-PH-95-104, TUM-T31-100-95, FERMILAB-PUB-95-305-T",
    doi = "10.1103/RevModPhys.68.1125",
    journal = "Rev. Mod. Phys.",
    volume = "68",
    pages = "1125--1144",
    year = "1996"
}

@article{Misiak:1999yg,
    author = "Misiak, Mikolaj and Urban, Jorg",
    title = "{QCD corrections to FCNC decays mediated by Z penguins and W boxes}",
    eprint = "hep-ph/9901278",
    archivePrefix = "arXiv",
    reportNumber = "TUM-HEP-336-98, IFT-14-98",
    doi = "10.1016/S0370-2693(99)00150-1",
    journal = "Phys. Lett. B",
    volume = "451",
    pages = "161--169",
    year = "1999"
}

@article{Descotes-Genon:2019bud,
    author = "Descotes-Genon, S{\'e}bastien and Khodjamirian, Alexander and Virto, Javier",
    title = "{Light-cone sum rules for $B\to K\pi$ form factors and applications to rare decays}",
    eprint = "1908.02267",
    archivePrefix = "arXiv",
    primaryClass = "hep-ph",
    reportNumber = "LPT-ORSAY/19-31, SI-HEP-2019-11, TUM-HEP-1161/18, MIT-CTP/5058,
  NIOBE-2019-01",
    doi = "10.1007/JHEP12(2019)083",
    journal = "JHEP",
    volume = "12",
    pages = "083",
    year = "2019"
}

@article{ParticleDataGroup:2024cfk,
    author = "Navas, S. and others",
    collaboration = "Particle Data Group",
    title = "{Review of particle physics}",
    doi = "10.1103/PhysRevD.110.030001",
    journal = "Phys. Rev. D",
    volume = "110",
    number = "3",
    pages = "030001",
    year = "2024"
}

@article{Gao:2019lta,
    author = {Gao, Jing and L{\"u}, Cai-Dian and Shen, Yue-Long and Wang, Yu-Ming and Wei, Yan-Bing},
    title = "{Precision calculations of $B \to V$ form factors from soft-collinear effective theory sum rules on the light-cone}",
    eprint = "1907.11092",
    archivePrefix = "arXiv",
    primaryClass = "hep-ph",
    doi = "10.1103/PhysRevD.101.074035",
    journal = "Phys. Rev. D",
    volume = "101",
    number = "7",
    pages = "074035",
    year = "2020"
}

@article{Wang:2012ab,
    author = "Wang, Wen-Fei and Xiao, Zhen-Jun",
    title = "{The semileptonic decays $B/B_s \to (\pi, K)(\ell^+\ell^-,\ell\nu,\nu\bar{\nu})$ in the perturbative QCD approach beyond the leading-order}",
    eprint = "1207.0265",
    archivePrefix = "arXiv",
    primaryClass = "hep-ph",
    doi = "10.1103/PhysRevD.86.114025",
    journal = "Phys. Rev. D",
    volume = "86",
    pages = "114025",
    year = "2012"
}

@article{Cheng:2017smj,
    author = "Cheng, Shan and Khodjamirian, Alexander and Virto, Javier",
    title = "{$B\to\pi\pi$ Form Factors from Light-Cone Sum Rules with $B$-meson Distribution Amplitudes}",
    eprint = "1701.01633",
    archivePrefix = "arXiv",
    primaryClass = "hep-ph",
    reportNumber = "SI-HEP-2016-09, QFET-2016-04, NIOBE-2017-01",
    doi = "10.1007/JHEP05(2017)157",
    journal = "JHEP",
    volume = "05",
    pages = "157",
    year = "2017"
}

@article{Cheng:2019hpq,
    author = "Cheng, Shan",
    title = "{Dipion light-cone distribution amplitudes and $B \to \pi\pi$ form factors}",
    eprint = "1901.06071",
    archivePrefix = "arXiv",
    primaryClass = "hep-ph",
    doi = "10.1103/PhysRevD.99.053005",
    journal = "Phys. Rev. D",
    volume = "99",
    number = "5",
    pages = "053005",
    year = "2019"
}

@article{Cheng:2017sfk,
    author = "Cheng, Shan and Khodjamirian, Alexander and Virto, Javier",
    title = "{Timelike-helicity $B\to \pi\pi$ form factor from light-cone sum rules with dipion distribution amplitudes}",
    eprint = "1709.00173",
    archivePrefix = "arXiv",
    primaryClass = "hep-ph",
    reportNumber = "SI-HEP-2017-02, QFET-2017-02, NIOBE-2017-2, TUM-HEP-1096-17, MIT-CTP-4919",
    doi = "10.1103/PhysRevD.96.051901",
    journal = "Phys. Rev. D",
    volume = "96",
    number = "5",
    pages = "051901",
    year = "2017"
}

@article{Keum:2000wi,
    author = "Keum, Y. Y. and Li, Hsiang-Nan and Sanda, A. I.",
    title = "{Penguin enhancement and $B \to K \pi$ decays in perturbative QCD}",
    eprint = "hep-ph/0004173",
    archivePrefix = "arXiv",
    reportNumber = "NCKU-HEP-00-01A, APCTP-00-05, DPNU-00-14",
    doi = "10.1103/PhysRevD.63.054008",
    journal = "Phys. Rev. D",
    volume = "63",
    pages = "054008",
    year = "2001"
}

@article{Keum:2000ph,
    author = "Keum, Yong-Yeon and Li, Hsiang-nan and Sanda, A. I.",
    title = "{Fat penguins and imaginary penguins in perturbative QCD}",
    eprint = "hep-ph/0004004",
    archivePrefix = "arXiv",
    reportNumber = "KEK-TH-642, NCKU-HEP-00-01, KIAS-P00014, DPNU-00-13",
    doi = "10.1016/S0370-2693(01)00247-7",
    journal = "Phys. Lett. B",
    volume = "504",
    pages = "6--14",
    year = "2001"
}

@article{Lu:2000em,
    author = "Lu, Cai-Dian and Ukai, Kazumasa and Yang, Mao-Zhi",
    title = "{Branching ratio and CP violation of $B \to \pi \pi$ decays in perturbative QCD approach}",
    eprint = "hep-ph/0004213",
    archivePrefix = "arXiv",
    reportNumber = "HUPD-9924, DPNU-00-15",
    doi = "10.1103/PhysRevD.63.074009",
    journal = "Phys. Rev. D",
    volume = "63",
    pages = "074009",
    year = "2001"
}

@article{LHCb:2020gog,
    author = "Aaij, Roel and others",
    collaboration = "{LHC\textnormal{b}}",
    title = "{Angular Analysis of the  $B^{+}\rightarrow K^{\ast+}\mu^{+}\mu^{-}$ Decay}",
    eprint = "2012.13241",
    archivePrefix = "arXiv",
    primaryClass = "hep-ex",
    reportNumber = "LHCb-PAPER-2020-041, CERN-EP-2020-239",
    doi = "10.1103/PhysRevLett.126.161802",
    journal = "Phys. Rev. Lett.",
    volume = "126",
    number = "16",
    pages = "161802",
    year = "2021"
}

@article{LHCb:2020lmf,
    author = "Aaij, Roel and others",
    collaboration = "LHC\textnormal{b}",
    title = "{Measurement of $CP$-Averaged Observables in the $B^{0}\rightarrow K^{*0}\mu^{+}\mu^{-}$ Decay}",
    eprint = "2003.04831",
    archivePrefix = "arXiv",
    primaryClass = "hep-ex",
    reportNumber = "LHCb-PAPER-2020-002, CERN-EP-2020-027",
    doi = "10.1103/PhysRevLett.125.011802",
    journal = "Phys. Rev. Lett.",
    volume = "125",
    number = "1",
    pages = "011802",
    year = "2020"
}

@article{LHCb:2021lvy,
    author = "Aaij, Roel and others",
    collaboration = "LHC\textnormal{b}",
    title = "{Tests of lepton universality using $B^0\to K^0_S \ell^+ \ell^-$ and $B^+\to K^{*+} \ell^+ \ell^-$ decays}",
    eprint = "2110.09501",
    archivePrefix = "arXiv",
    primaryClass = "hep-ex",
    reportNumber = "LHCb-PAPER-2021-038, CERN-EP-2021-208",
    doi = "10.1103/PhysRevLett.128.191802",
    journal = "Phys. Rev. Lett.",
    volume = "128",
    number = "19",
    pages = "191802",
    year = "2022"
}

@article{LHCb:2021zwz,
    author = "Aaij, Roel and others",
    collaboration = "LHC\textnormal{b}",
    title = "{Branching Fraction Measurements of the Rare $B^0_s\rightarrow\phi\mu^+\mu^-$ and $B^0_s\rightarrow f_2^\prime(1525)\mu^+\mu^-$ Decays}",
    eprint = "2105.14007",
    archivePrefix = "arXiv",
    primaryClass = "hep-ex",
    reportNumber = "LHCb-PAPER-2021-014, CERN-EP-2021-092",
    doi = "10.1103/PhysRevLett.127.151801",
    journal = "Phys. Rev. Lett.",
    volume = "127",
    number = "15",
    pages = "151801",
    year = "2021"
}

@article{LHCb:2024rto,
    author = "Aaij, Roel and others",
    collaboration = "LHC\textnormal{b}",
    title = "{Test of Lepton Flavor Universality with $B_s^0\to\phi\ell^+\ell^-$ Decays}",
    eprint = "2410.13748",
    archivePrefix = "arXiv",
    primaryClass = "hep-ex",
    reportNumber = "LHCb-PAPER-2024-032, CERN-EP-2024-255",
    doi = "10.1103/PhysRevLett.134.121803",
    journal = "Phys. Rev. Lett.",
    volume = "134",
    number = "12",
    pages = "121803",
    year = "2025"
}

@article{LHCb:2025mqb,
    author = "Aaij, Roel and others",
    collaboration = "LHC\textnormal{b}",
    title = "{Comprehensive Analysis of the $B^0\to K^{*0}\mu^+\mu^-$ Decay}",
    eprint = "2512.18053",
    archivePrefix = "arXiv",
    primaryClass = "hep-ex",
    reportNumber = "LHCb-PAPER-2025-041, CERN-EP-2025-278",
    doi = "10.1103/24g9-yn9d",
    journal = "Phys. Rev. Lett.",
    volume = "137",
    number = "2",
    pages = "021802",
    year = "2026"
}

@article{LHCb:2013ghj,
    author = "Aaij, R and others",
    collaboration = "LHC\textnormal{b}",
    title = "{Measurement of Form-Factor-Independent Observables in the Decay $B^{0} \to K^{*0} \mu^+ \mu^-$}",
    eprint = "1308.1707",
    archivePrefix = "arXiv",
    primaryClass = "hep-ex",
    reportNumber = "LHCB-PAPER-2013-037, CERN-PH-EP-2013-146",
    doi = "10.1103/PhysRevLett.111.191801",
    journal = "Phys. Rev. Lett.",
    volume = "111",
    pages = "191801",
    year = "2013"
}

@article{LHCb:2022qnv,
    author = "Aaij, R. and others",
    collaboration = "LHC\textnormal{b}",
    title = "{Test of lepton universality in $b \rightarrow s \ell^+ \ell^-$ decays}",
    eprint = "2212.09152",
    archivePrefix = "arXiv",
    primaryClass = "hep-ex",
    reportNumber = "LHCb-PAPER-2022-046, CERN-EP-2022-277",
    doi = "10.1103/PhysRevLett.131.051803",
    journal = "Phys. Rev. Lett.",
    volume = "131",
    number = "5",
    pages = "051803",
    year = "2023"
}

@article{LHCb:2014cxe,
    author = "Aaij, R. and others",
    collaboration = "{LHC\textnormal{b}}",
    title = "{Differential branching fractions and isospin asymmetries of $B \to K^{(*)} \mu^+ \mu^-$ decays}",
    eprint = "1403.8044",
    archivePrefix = "arXiv",
    primaryClass = "hep-ex",
    reportNumber = "LHCB-PAPER-2014-006, CERN-PH-EP-2014-055",
    doi = "10.1007/JHEP06(2014)133",
    journal = "JHEP",
    volume = "06",
    pages = "133",
    year = "2014"
}

@article{LHCb:2021xxq,
    author = "Aaij, Roel and others",
    collaboration = "LHC\textnormal{b}",
    title = "{Angular analysis of the rare decay $B_s^0\to\phi\mu^+\mu^-$}",
    eprint = "2107.13428",
    archivePrefix = "arXiv",
    primaryClass = "hep-ex",
    reportNumber = "LHCb-PAPER-2021-022, CERN-EP-2021-138",
    doi = "10.1007/JHEP11(2021)043",
    journal = "JHEP",
    volume = "11",
    pages = "043",
    year = "2021"
}

@article{LHCb:2018rym,
    author = "Aaij, Roel and others",
    collaboration = "LHC\textnormal{b}",
    title = "{Evidence for the decay $ {B}_s^0\to {\bar{K}}^{\ast 0}{\mu}^{+}{\mu}^{-} $}",
    eprint = "1804.07167",
    archivePrefix = "arXiv",
    primaryClass = "hep-ex",
    reportNumber = "LHCb-PAPER-2018-004, CERN-EP-2018-059, LHCB-PAPER-2018-004",
    doi = "10.1007/JHEP07(2018)020",
    journal = "JHEP",
    volume = "07",
    pages = "020",
    year = "2018"
}

@article{LHCb:2014yov,
    author = "Aaij, Roel and others",
    collaboration = "LHC\textnormal{b}",
    title = "{Study of the rare $B_s^0$ and $B^0$ decays into the $\pi^+\pi^-\mu^+\mu^-$ final state}",
    eprint = "1412.6433",
    archivePrefix = "arXiv",
    primaryClass = "hep-ex",
    reportNumber = "CERN-PH-EP-2014-296, LHCB-PAPER-2014-063",
    doi = "10.1016/j.physletb.2015.02.010",
    journal = "Phys. Lett. B",
    volume = "743",
    pages = "46--55",
    year = "2015"
}

@article{Jin:2020jtu,
    author = "Jin, Su-Ping and Hu, Xue-Qing and Xiao, Zhen-Jun",
    title = "{Study of $B_s\to K^{(*)}\ell^+ \ell^-$ decays in the PQCD factorization approach with lattice QCD input}",
    eprint = "2003.12226",
    archivePrefix = "arXiv",
    primaryClass = "hep-ph",
    doi = "10.1103/PhysRevD.102.013001",
    journal = "Phys. Rev. D",
    volume = "102",
    number = "1",
    pages = "013001",
    year = "2020"
}

@article{Issadykov:2022imz,
    author = "Issadykov, A.",
    title = "{$B_{s}^{0} \to \bar {K}{\text{*}}{{(892)}^{0}}{{\ell }^{ + }}{{\ell }^{ - }}$ Decay in Covariant Confined Quark Model}",
    doi = "10.1134/S154747712205020X",
    journal = "Phys. Part. Nucl. Lett.",
    volume = "19",
    number = "5",
    pages = "460--462",
    year = "2022"
}

@article{Kindra:2018ayz,
    author = "Kindra, Bharti and Mahajan, Namit",
    title = "{Predictions of angular observables for $\bar{B}_s\to K^{\ast}\ell\ell$ and $\bar{B}\to \rho\ell\ell$ in the standard model}",
    eprint = "1803.05876",
    archivePrefix = "arXiv",
    primaryClass = "hep-ph",
    doi = "10.1103/PhysRevD.98.094012",
    journal = "Phys. Rev. D",
    volume = "98",
    number = "9",
    pages = "094012",
    year = "2018"
}

@article{Belle:2019oag,
    author = "Abdesselam, A. and others",
    collaboration = "B\textnormal{elle}",
    title = "{Test of Lepton-Flavor Universality in ${B\to K^\ast\ell^+\ell^-}$ Decays at Belle}",
    eprint = "1904.02440",
    archivePrefix = "arXiv",
    primaryClass = "hep-ex",
    reportNumber = "BELLE-CONF-1901, Belle Preprint 2020-14, KEK Preprint 2020-16",
    doi = "10.1103/PhysRevLett.126.161801",
    journal = "Phys. Rev. Lett.",
    volume = "126",
    number = "16",
    pages = "161801",
    year = "2021"
}

@article{LHCb:2016ykl,
    author = "Aaij, Roel and others",
    collaboration = "LHC\textnormal{b}",
    title = "{Measurements of the S-wave fraction in $B^{0}\rightarrow K^{+}\pi^{-}\mu^{+}\mu^{-}$ decays and the $B^{0}\rightarrow K^{\ast}(892)^{0}\mu^{+}\mu^{-}$ differential branching fraction}",
    eprint = "1606.04731",
    archivePrefix = "arXiv",
    primaryClass = "hep-ex",
    reportNumber = "CERN-EP-2016-141, LHCB-PAPER-2016-012",
    doi = "10.1007/JHEP11(2016)047",
    journal = "JHEP",
    volume = "11",
    pages = "047",
    year = "2016",
    note = "[Erratum: JHEP 04, 142 (2017)]"
}

@article{CMS:2015bcy,
    author = "Khachatryan, Vardan and others",
    collaboration = "CMS",
    title = "{Angular analysis of the decay $B^0 \to K^{*0} \mu^+ \mu^-$ from pp collisions at $\sqrt  s = 8$ TeV}",
    eprint = "1507.08126",
    archivePrefix = "arXiv",
    primaryClass = "hep-ex",
    reportNumber = "CMS-BPH-13-010, CERN-PH-EP-2015-178",
    doi = "10.1016/j.physletb.2015.12.020",
    journal = "Phys. Lett. B",
    volume = "753",
    pages = "424--448",
    year = "2016"
}

@article{LHCb:2017avl,
    author = "Aaij, R. and others",
    collaboration = "LHC\textnormal{b}",
    title = "{Test of lepton universality with $B^{0} \to K^{*0}\ell^{+}\ell^{-}$ decays}",
    eprint = "1705.05802",
    archivePrefix = "arXiv",
    primaryClass = "hep-ex",
    reportNumber = "LHCB-PAPER-2017-013, CERN-EP-2017-100",
    doi = "10.1007/JHEP08(2017)055",
    journal = "JHEP",
    volume = "08",
    pages = "055",
    year = "2017"
}

@article{Belle:2016fev,
    author = "Wehle, S. and others",
    collaboration = "B\textnormal{elle}",
    title = "{Lepton-Flavor-Dependent Angular Analysis of $B\to K^\ast \ell^+\ell^-$}",
    eprint = "1612.05014",
    archivePrefix = "arXiv",
    primaryClass = "hep-ex",
    reportNumber = "BELLE-PREPRINT-2016-15, KEK-PREPRINT-2016-54",
    doi = "10.1103/PhysRevLett.118.111801",
    journal = "Phys. Rev. Lett.",
    volume = "118",
    number = "11",
    pages = "111801",
    year = "2017"
}

@article{CMS:2024atz,
    author = "Hayrapetyan, Aram and others",
    collaboration = "CMS",
    title = "{Angular analysis of the $B^0\to K^*(892)^0\mu^+\mu^-$ decay in proton-proton collisions at $\sqrt{s}$ = 13 TeV}",
    eprint = "2411.11820",
    archivePrefix = "arXiv",
    primaryClass = "hep-ex",
    reportNumber = "CMS-BPH-21-002, CERN-EP-2024-268",
    doi = "10.1016/j.physletb.2025.139406",
    journal = "Phys. Lett. B",
    volume = "864",
    pages = "139406",
    year = "2025"
}

@article{CMS:2017rzx,
    author = "Sirunyan, Albert M and others",
    collaboration = "CMS",
    title = "{Measurement of angular parameters from the decay $\mathrm{B}^0 \to \mathrm{K}^{*0} \mu^+ \mu^-$ in proton-proton collisions at $\sqrt{s} = $ 8 TeV}",
    eprint = "1710.02846",
    archivePrefix = "arXiv",
    primaryClass = "hep-ex",
    reportNumber = "CMS-BPH-15-008, CERN-EP-2017-240",
    doi = "10.1016/j.physletb.2018.04.030",
    journal = "Phys. Lett. B",
    volume = "781",
    pages = "517--541",
    year = "2018"
}

@article{ATLAS:2018gqc,
    author = "Aaboud, Morad and others",
    collaboration = "ATLAS",
    title = "{Angular analysis of $B^0_d \rightarrow K^{*}\mu^+\mu^-$ decays in $pp$ collisions at $\sqrt{s}= 8$ TeV with the ATLAS detector}",
    eprint = "1805.04000",
    archivePrefix = "arXiv",
    primaryClass = "hep-ex",
    reportNumber = "CERN-EP-2017-161",
    doi = "10.1007/JHEP10(2018)047",
    journal = "JHEP",
    volume = "10",
    pages = "047",
    year = "2018"
}

@article{Li:2016tpn,
    author = "Li, Ya and Ma, Ai-Jun and Wang, Wen-Fei and Xiao, Zhen-Jun",
    title = "{Quasi-two-body decays $B_{(s)}\to P\rho\to P\pi\pi$ in perturbative QCD approach}",
    eprint = "1612.05934",
    archivePrefix = "arXiv",
    primaryClass = "hep-ph",
    doi = "10.1103/PhysRevD.95.056008",
    journal = "Phys. Rev. D",
    volume = "95",
    number = "5",
    pages = "056008",
    year = "2017"
}

@article{Li:2012nk,
    author = "Li, Hsiang-nan and Shen, Yue-Long and Wang, Yu-Ming",
    title = "{Next-to-leading-order corrections to $B \to \pi$ form factors in $k_T$ factorization}",
    eprint = "1201.5066",
    archivePrefix = "arXiv",
    primaryClass = "hep-ph",
    reportNumber = "SI-HEP-2012-02",
    doi = "10.1103/PhysRevD.85.074004",
    journal = "Phys. Rev. D",
    volume = "85",
    pages = "074004",
    year = "2012"
}

@article{Bharucha:2015bzk,
    author = "Bharucha, Aoife and Straub, David M. and Zwicky, Roman",
    title = "{$B\to V\ell^+\ell^-$ in the Standard Model from light-cone sum rules}",
    eprint = "1503.05534",
    archivePrefix = "arXiv",
    primaryClass = "hep-ph",
    reportNumber = "TUM-HEP-957-14, CP3-Origins-2015-010, DIAS-2015-10",
    doi = "10.1007/JHEP08(2016)098",
    journal = "JHEP",
    volume = "08",
    pages = "098",
    year = "2016"
}

@article{Li:2009pr,
    author = "Li, Hsiang-nan and Mishima, Satoshi",
    title = "{Pion transition form factor in $k_T$ factorization}",
    eprint = "0907.0166",
    archivePrefix = "arXiv",
    primaryClass = "hep-ph",
    reportNumber = "DESY-09-100",
    doi = "10.1103/PhysRevD.80.074024",
    journal = "Phys. Rev. D",
    volume = "80",
    pages = "074024",
    year = "2009"
}

@article{Zhang:2020qaz,
    author = "Zhang, Zhi-Qing and Li, Hsiang-nan",
    title = "{Next-to-leading-logarithm threshold resummation for exclusive B meson decays}",
    eprint = "2007.11173",
    archivePrefix = "arXiv",
    primaryClass = "hep-ph",
    doi = "10.1140/epjc/s10052-021-09376-2",
    journal = "Eur. Phys. J. C",
    volume = "81",
    number = "7",
    pages = "595",
    year = "2021"
}

@article{Kurimoto:2001zj,
    author = "Kurimoto, T. and Li, Hsiang-nan and Sanda, A. I.",
    title = "{Leading power contributions to $B\to\pi,\rho$ transition form-factors}",
    eprint = "hep-ph/0105003",
    archivePrefix = "arXiv",
    reportNumber = "NCKU-HEP-01-01, DPNU-00-13",
    doi = "10.1103/PhysRevD.65.014007",
    journal = "Phys. Rev. D",
    volume = "65",
    pages = "014007",
    year = "2002"
}

@article{Grozin:1983tt,
    author = "Grozin, A. G.",
    title = "{On wave functions of mesonic pairs and mesonic resonances}",
    journal = "Sov. J. Nucl. Phys.",
    volume = "38",
    pages = "289--292",
    year = "1983"
}

@article{Grozin:1986at,
    author = "Grozin, A. G.",
    title = "{One and two particle wave functions of multi-hadron systems}",
    doi = "10.1007/BF01037870",
    journal = "Theor. Math. Phys.",
    volume = "69",
    pages = "1109--1121",
    year = "1986"
}

@article{Muller:1994ses,
    author = {M{\"u}ller, Dieter and Robaschik, D. and Geyer, B. and Dittes, F. -M. and Ho{\v{r}}ej{\v{s}}i, J.},
    title = "{Wave functions, evolution equations and evolution kernels from light ray operators of QCD}",
    eprint = "hep-ph/9812448",
    archivePrefix = "arXiv",
    reportNumber = "NTZ-6-91, NTZ-91-6",
    doi = "10.1002/prop.2190420202",
    journal = "Fortsch. Phys.",
    volume = "42",
    pages = "101--141",
    year = "1994"
}

@article{Diehl:1998dk,
    author = "Diehl, M. and Gousset, T. and Pire, B. and Teryaev, O.",
    title = "{Probing partonic structure in $\gamma^*\gamma \to \pi \pi$ near threshold}",
    eprint = "hep-ph/9805380",
    archivePrefix = "arXiv",
    reportNumber = "DAPNIA-SPHN-98-34, CPHT-S612-0598",
    doi = "10.1103/PhysRevLett.81.1782",
    journal = "Phys. Rev. Lett.",
    volume = "81",
    pages = "1782--1785",
    year = "1998"
}

@article{Diehl:2000uv,
    author = "Diehl, M. and Gousset, T. and Pire, B.",
    title = "{Exclusive production of pion pairs in $\gamma^* \gamma$ collisions at large $Q^2$}",
    eprint = "hep-ph/0003233",
    archivePrefix = "arXiv",
    reportNumber = "SLAC-PUB-8406, CPHT-S001-0100",
    doi = "10.1103/PhysRevD.62.073014",
    journal = "Phys. Rev. D",
    volume = "62",
    pages = "073014",
    year = "2000"
}

@article{Pire:2002ut,
    author = "Pire, B. and Szymanowski, L.",
    title = "{Impact representation of generalized distribution amplitudes}",
    eprint = "hep-ph/0212296",
    archivePrefix = "arXiv",
    doi = "10.1016/S0370-2693(03)00134-5",
    journal = "Phys. Lett. B",
    volume = "556",
    pages = "129--134",
    year = "2003"
}

@article{Polyakov:1998ze,
    author = "Polyakov, Maxim V.",
    title = "{Hard exclusive electroproduction of two pions and their resonances}",
    eprint = "hep-ph/9809483",
    archivePrefix = "arXiv",
    reportNumber = "RUB-TPII-14-98",
    doi = "10.1016/S0550-3213(99)00314-4",
    journal = "Nucl. Phys. B",
    volume = "555",
    pages = "231",
    year = "1999"
}

@article{Lu:2002ny,
    author = "Lu, Cai-Dian and Yang, Mao-Zhi",
    title = "{B to light meson transition form-factors calculated in perturbative QCD approach}",
    eprint = "hep-ph/0212373",
    archivePrefix = "arXiv",
    reportNumber = "BIHEP-TH-2002-62",
    doi = "10.1140/epjc/s2003-01199-y",
    journal = "Eur. Phys. J. C",
    volume = "28",
    pages = "515--523",
    year = "2003"
}

@article{Li:2003yj,
    author = "Li, Hsiang-nan",
    title = "{QCD aspects of exclusive B meson decays}",
    eprint = "hep-ph/0303116",
    archivePrefix = "arXiv",
    reportNumber = "IPAS-03-01",
    doi = "10.1016/S0146-6410(03)90013-5",
    journal = "Prog. Part. Nucl. Phys.",
    volume = "51",
    pages = "85--171",
    year = "2003"
}

@article{Xiao:2011tx,
    author = "Xiao, Zhen-Jun and Wang, Wen-Fei and Fan, Ying-ying",
    title = "{Revisiting the pure annihilation decays $B_s\to \pi^+ \pi^-$ and $B^0 \to K^+ K^-$: the data and the pQCD predictions}",
    eprint = "1111.6264",
    archivePrefix = "arXiv",
    primaryClass = "hep-ph",
    doi = "10.1103/PhysRevD.85.094003",
    journal = "Phys. Rev. D",
    volume = "85",
    pages = "094003",
    year = "2012"
}

@article{Li:2012md,
    author = "Li, Hsiang-Nan and Shen, Yue-Long and Wang, Yu-Ming",
    title = "{Resummation of rapidity logarithms in $B$ meson wave functions}",
    eprint = "1210.2978",
    archivePrefix = "arXiv",
    primaryClass = "hep-ph",
    reportNumber = "SI-HEP-2012-18",
    doi = "10.1007/JHEP02(2013)008",
    journal = "JHEP",
    volume = "02",
    pages = "008",
    year = "2013"
}

@article{Hua:2020usv,
    author = "Hua, Jun and Li, Hsiang-nan and Lu, Cai-Dian and Wang, Wei and Xing, Zhi-Peng",
    title = "{Global analysis of hadronic two-body B decays in the perturbative QCD approach}",
    eprint = "2012.15074",
    archivePrefix = "arXiv",
    primaryClass = "hep-ph",
    doi = "10.1103/PhysRevD.104.016025",
    journal = "Phys. Rev. D",
    volume = "104",
    number = "1",
    pages = "016025",
    year = "2021"
}

@article{Wang:2016rlo,
    author = "Wang, Wen-Fei and Li, Hsiang-nan",
    title = "{Quasi-two-body decays $B\to K\rho\to K\pi\pi$ in perturbative QCD approach}",
    eprint = "1609.04614",
    archivePrefix = "arXiv",
    primaryClass = "hep-ph",
    doi = "10.1016/j.physletb.2016.10.026",
    journal = "Phys. Lett. B",
    volume = "763",
    pages = "29--39",
    year = "2016"
}

@article{Rui:2018hls,
    author = "Rui, Zhou and Li, Ya and Li, Hsiang-Nan",
    title = "{$P$-wave contributions to $B\to\psi\pi\pi$ decays in perturbative QCD approach}",
    eprint = "1809.04754",
    archivePrefix = "arXiv",
    primaryClass = "hep-ph",
    doi = "10.1103/PhysRevD.98.113003",
    journal = "Phys. Rev. D",
    volume = "98",
    number = "11",
    pages = "113003",
    year = "2018"
}

@article{Li:2019pzx,
    author = "Li, Ya and Rui, Zhou and Xiao, Zhen-Jun",
    title = "{$P$-wave contributions to $B_{(s)}\to\psi K\pi$ decays in perturbative QCD approach}",
    eprint = "1907.10422",
    archivePrefix = "arXiv",
    primaryClass = "hep-ph",
    doi = "10.1088/1674-1137/44/7/073102",
    journal = "Chin. Phys. C",
    volume = "44",
    number = "7",
    pages = "073102",
    year = "2020"
}

@article{Li:2019hnt,
    author = "Li, Ya and Yan, Da-Cheng and Rui, Zhou and Xiao, Zhen-Jun",
    title = "{$S$, $P$ and $D$-wave resonance contributions to $B_{(s)} \to \eta_c(1S,2S) K\pi$ decays in the perturbative QCD approach}",
    eprint = "1911.09348",
    archivePrefix = "arXiv",
    primaryClass = "hep-ph",
    doi = "10.1103/PhysRevD.101.016015",
    journal = "Phys. Rev. D",
    volume = "101",
    number = "1",
    pages = "016015",
    year = "2020"
}

@article{Yan:2023yvx,
    author = "Yan, Da-Cheng and Rui, Zhou and Yan, Yan and Li, Ya",
    title = "{Study of four-body decays $B_{(s)} \rightarrow (\pi \pi )(\pi \pi )$ in the perturbative QCD approach}",
    eprint = "2308.12543",
    archivePrefix = "arXiv",
    primaryClass = "hep-ph",
    doi = "10.1140/epjc/s10052-023-12152-z",
    journal = "Eur. Phys. J. C",
    volume = "83",
    number = "10",
    pages = "974",
    year = "2023"
}

@article{Li:1999kna,
    author = "Li, Hsiang-nan and Melic, Blazenka",
    title = "{Determination of heavy meson wave functions from B decays}",
    eprint = "hep-ph/9902205",
    archivePrefix = "arXiv",
    reportNumber = "NCKU-HEP-99-01, IRB-TH-1-99",
    doi = "10.1007/s100520050665",
    journal = "Eur. Phys. J. C",
    volume = "11",
    pages = "695--702",
    year = "1999"
}

@article{Khodjamirian:2010vf,
    author = "Khodjamirian, A. and Mannel, Th. and Pivovarov, A. A. and Wang, Y. -M.",
    title = "{Charm-loop effect in $B \to K^{(*)} \ell^{+} \ell^{-}$ and $B\to K^*\gamma$}",
    eprint = "1006.4945",
    archivePrefix = "arXiv",
    primaryClass = "hep-ph",
    reportNumber = "SI-HEP-2010-08",
    doi = "10.1007/JHEP09(2010)089",
    journal = "JHEP",
    volume = "09",
    pages = "089",
    year = "2010"
}

@article{Khodjamirian:2012rm,
    author = "Khodjamirian, A. and Mannel, Th. and Wang, Y. M.",
    title = "{$B \to K \ell^{+}\ell^{-}$ decay at large hadronic recoil}",
    eprint = "1211.0234",
    archivePrefix = "arXiv",
    primaryClass = "hep-ph",
    reportNumber = "SI-HEP-2012-10",
    doi = "10.1007/JHEP02(2013)010",
    journal = "JHEP",
    volume = "02",
    pages = "010",
    year = "2013"
}

@article{Bourrely:2008za,
    author = "Bourrely, Claude and Caprini, Irinel and Lellouch, Laurent",
    title = "{Model-independent description of $B\to\pi\ell\nu$ decays and a determination of $|V_{ub}|$}",
    eprint = "0807.2722",
    archivePrefix = "arXiv",
    primaryClass = "hep-ph",
    reportNumber = "CPT-P36-2007",
    doi = "10.1103/PhysRevD.82.099902",
    journal = "Phys. Rev. D",
    volume = "79",
    pages = "013008",
    year = "2009",
    note = "[Erratum: Phys.Rev.D 82, 099902 (2010)]"
}

@article{LHCb:2015wdu,
    author = "Aaij, Roel and others",
    collaboration = "LHC\textnormal{b}",
    title = "{Angular analysis and differential branching fraction of the decay $B^0_s\to\phi\mu^+\mu^-$}",
    eprint = "1506.08777",
    archivePrefix = "arXiv",
    primaryClass = "hep-ex",
    reportNumber = "CERN-PH-EP-2015-145, LHCB-PAPER-2015-023",
    doi = "10.1007/JHEP09(2015)179",
    journal = "JHEP",
    volume = "09",
    pages = "179",
    year = "2015"
}

@article{LHCb:2015svh,
    author = "Aaij, Roel and others",
    collaboration = "LHC\textnormal{b}",
    title = "{Angular analysis of the $B^{0} \to K^{*0} \mu^{+} \mu^{-}$ decay using 3 fb$^{-1}$ of integrated luminosity}",
    eprint = "1512.04442",
    archivePrefix = "arXiv",
    primaryClass = "hep-ex",
    reportNumber = "CERN-PH-EP-2015-314, LHCB-PAPER-2015-051",
    doi = "10.1007/JHEP02(2016)104",
    journal = "JHEP",
    volume = "02",
    pages = "104",
    year = "2016"
}

@article{CDF:2011grz,
    author = "Aaltonen, T. and others",
    collaboration = "CDF",
    title = "{Measurement of the Forward-Backward Asymmetry in the $B \to K^{(*)} \mu^+ \mu^-$ Decay and First Observation of the $B^0_s \to \phi \mu^+ \mu^-$ Decay}",
    eprint = "1101.1028",
    archivePrefix = "arXiv",
    primaryClass = "hep-ex",
    reportNumber = "FERMILAB-PUB-11-005-E",
    doi = "10.1103/PhysRevLett.106.161801",
    journal = "Phys. Rev. Lett.",
    volume = "106",
    pages = "161801",
    year = "2011"
}

@article{Belle-II:2022fky,
    author = "Abudin{\'e}n, F. and others",
    collaboration = "B\textnormal{elle}-II",
    title = "{Measurement of the branching fraction for the decay $B \to K^{\ast}(892)\ell^+\ell^-$ at Belle II}",
    eprint = "2206.05946",
    archivePrefix = "arXiv",
    primaryClass = "hep-ex",
    reportNumber = "BELLE2-CONF-PH-2022-009",
    month = "6",
    year = "2022"
}

@article{BaBar:2012mrf,
    author = "Lees, J. P. and others",
    collaboration = "B\textnormal{a}B\textnormal{ar}",
    title = "{Measurement of Branching Fractions and Rate Asymmetries in the Rare Decays $B \to K^{(*)} \ell^+ \ell^-$}",
    eprint = "1204.3933",
    archivePrefix = "arXiv",
    primaryClass = "hep-ex",
    reportNumber = "SLAC-PUB-14957, BABAR-PUB-12-002",
    doi = "10.1103/PhysRevD.86.032012",
    journal = "Phys. Rev. D",
    volume = "86",
    pages = "032012",
    year = "2012"
}

@article{Wang:2015paa,
    author = "Wang, Wei and Zhu, Rui-Lin",
    title = "{To understand the rare decay $B_s\to\pi^+\pi^-\ell^+\ell^-$}",
    eprint = "1502.05104",
    archivePrefix = "arXiv",
    primaryClass = "hep-ph",
    doi = "10.1016/j.physletb.2015.03.011",
    journal = "Phys. Lett. B",
    volume = "743",
    pages = "467--471",
    year = "2015"
}

@article{Gao:2024vql,
    author = "Gao, Jing and Mei{\ss}ner, Ulf-G. and Shen, Yue-Long and Li, Dong-Hao",
    title = "{Precision calculations of $B\to K^*$ form factors from SCET sum rules beyond leading-power contributions}",
    eprint = "2412.13084",
    archivePrefix = "arXiv",
    primaryClass = "hep-ph",
    doi = "10.1103/yvjd-2ymn",
    journal = "Phys. Rev. D",
    volume = "112",
    number = "1",
    pages = "014032",
    year = "2025"
}

@article{Matias:2012xw,
    author = "Matias, Joaquim and Mescia, Federico and Ramon, Marc and Virto, Javier",
    title = "{Complete Anatomy of $\bar{B}_d \to \bar{K}^{* 0} (\to K \pi)\ell^+\ell^-$ and its angular distribution}",
    eprint = "1202.4266",
    archivePrefix = "arXiv",
    primaryClass = "hep-ph",
    reportNumber = "UAB-FT-706, ICCUB-12-076, ECM-UB-68",
    doi = "10.1007/JHEP04(2012)104",
    journal = "JHEP",
    volume = "04",
    pages = "104",
    year = "2012"
}

@article{Alguero:2021yus,
    author = "Alguer, Marcel and Cartelle, Paula Alvarez and Marshall, Alexander Mclean and Masjuan, Pere and Matias, Joaquim and McCann, Michael Andrew and Patel, Mitesh and Petridis, Konstantinos A. and Smith, Mark",
    title = "{A complete description of P- and S-wave contributions to the $B^0\to K^+\pi^-\ell^+\ell^-$ decay}",
    eprint = "2107.05301",
    archivePrefix = "arXiv",
    primaryClass = "hep-ph",
    doi = "10.1007/JHEP12(2021)085",
    journal = "JHEP",
    volume = "12",
    pages = "085",
    year = "2021"
}

@article{Horgan:2013pva,
    author = "Horgan, Ronald R. and Liu, Zhaofeng and Meinel, Stefan and Wingate, Matthew",
    title = "{Calculation of $B^0 \to K^{*0} \mu^+ \mu^-$ and $B_s^0 \to \phi \mu^+ \mu^-$ observables using form factors from lattice QCD}",
    eprint = "1310.3887",
    archivePrefix = "arXiv",
    primaryClass = "hep-ph",
    reportNumber = "DAMTP-2013-55, MIT-CTP-4508",
    doi = "10.1103/PhysRevLett.112.212003",
    journal = "Phys. Rev. Lett.",
    volume = "112",
    pages = "212003",
    year = "2014"
}

@article{Gubernari:2022hxn,
    author = "Gubernari, Nico and Reboud, M{\'e}ril and van Dyk, Danny and Virto, Javier",
    title = "{Improved theory predictions and global analysis of exclusive $b \to s\mu^+\mu^-$ processes}",
    eprint = "2206.03797",
    archivePrefix = "arXiv",
    primaryClass = "hep-ph",
    reportNumber = "SI-HEP-2022-12, P3H-22-059, TUM-HEP-1401/22, EOS-2022-02",
    doi = "10.1007/JHEP09(2022)133",
    journal = "JHEP",
    volume = "09",
    pages = "133",
    year = "2022"
}

@article{Descotes-Genon:2012isb,
    author = "Descotes-Genon, Sebastien and Matias, Joaquim and Ramon, Marc and Virto, Javier",
    title = "{Implications from clean observables for the binned analysis of $B \to K^*\mu^+\mu^-$ at large recoil}",
    eprint = "1207.2753",
    archivePrefix = "arXiv",
    primaryClass = "hep-ph",
    reportNumber = "UAB-FT-275, LPT-ORSAY-12-81, UAB-FT-710",
    doi = "10.1007/JHEP01(2013)048",
    journal = "JHEP",
    volume = "01",
    pages = "048",
    year = "2013"
}

@article{Gratrex:2015hna,
    author = "Gratrex, James and Hopfer, Markus and Zwicky, Roman",
    title = "{Generalised helicity formalism, higher moments and the $B \to K_{J_K}(\to K \pi) \bar{\ell}_1 \ell_2$ angular distributions}",
    eprint = "1506.03970",
    archivePrefix = "arXiv",
    primaryClass = "hep-ph",
    reportNumber = "CP3-ORIGINS-2015-017, DIAS-2015-17, CP3-Origins-2015-017 DNRF90, DIAS-2015-17",
    doi = "10.1103/PhysRevD.93.054008",
    journal = "Phys. Rev. D",
    volume = "93",
    number = "5",
    pages = "054008",
    year = "2016"
}

@article{Wang:2019msf,
    author = "Wang, Wei and Wang, Yu-Ming and Xu, Ji and Zhao, Shuai",
    title = "{$B$-meson light-cone distribution amplitude from Euclidean quantities}",
    eprint = "1908.09933",
    archivePrefix = "arXiv",
    primaryClass = "hep-ph",
    reportNumber = "JLAB-THY-19-3025",
    doi = "10.1103/PhysRevD.102.011502",
    journal = "Phys. Rev. D",
    volume = "102",
    number = "1",
    pages = "011502",
    year = "2020"
}

@article{Han:2024fkr,
    author = {Han, Xue-Ying and Hua, Jun and Ji, Xiangdong and L{\"u}, Cai-Dian and Wang, Wei and Xu, Ji and Zhang, Qi-An and Zhao, Shuai},
    title = "{Realistic method to access heavy meson light-cone distribution amplitudes from first-principle}",
    eprint = "2403.17492",
    archivePrefix = "arXiv",
    primaryClass = "hep-ph",
    doi = "10.1103/2t8s-w8t6",
    journal = "Phys. Rev. D",
    volume = "111",
    number = "11",
    pages = "L111503",
    year = "2025"
}

@article{Braun:2017liq,
    author = "Braun, V. M. and Ji, Yao and Manashov, A. N.",
    title = "{Higher-twist B-meson Distribution Amplitudes in HQET}",
    eprint = "1703.02446",
    archivePrefix = "arXiv",
    primaryClass = "hep-ph",
    reportNumber = "DESY-17-037",
    doi = "10.1007/JHEP05(2017)022",
    journal = "JHEP",
    volume = "05",
    pages = "022",
    year = "2017"
}

@article{Chen:2002pz,
    author = "Chen, Chuan-Hung and Keum, Yong-Yeon and Li, Hsiang-nan",
    title = "{Perturbative QCD analysis of $B\to \phi K^*$ decays}",
    eprint = "hep-ph/0204166",
    archivePrefix = "arXiv",
    doi = "10.1103/PhysRevD.66.054013",
    journal = "Phys. Rev. D",
    volume = "66",
    pages = "054013",
    year = "2002"
}

@article{Yang:2020xal,
    author = "Yang, Yueling and Lang, Lan and Zhao, Xule and Huang, Jinshu and Sun, Junfeng",
    title = "{Reinvestigating the $B$ ${\to}$ $PP$ decays by including the contributions from ${\phi}_{B2}$}",
    eprint = "2012.10581",
    archivePrefix = "arXiv",
    primaryClass = "hep-ph",
    doi = "10.1103/PhysRevD.103.056006",
    journal = "Phys. Rev. D",
    volume = "103",
    number = "5",
    pages = "056006",
    year = "2021"
}

@article{Li:2014xda,
    author = "Li, Hsiang-nan and Wang, Yu-Ming",
    title = "{Non-dipolar Wilson links for transverse-momentum-dependent wave functions}",
    eprint = "1410.7274",
    archivePrefix = "arXiv",
    primaryClass = "hep-ph",
    reportNumber = "SFB-CPP-14-82, TTK-14-31, TUM-HEP-964-14",
    doi = "10.1007/JHEP06(2015)013",
    journal = "JHEP",
    volume = "06",
    pages = "013",
    year = "2015"
}

@article{Ali:1999mm,
    author = "Ali, Ahmed and Ball, Patricia and Handoko, L. T. and Hiller, G.",
    title = "{A Comparative study of the decays $B \to$ ($K$, $K^{*)} \ell^+ \ell^-$ in standard model and supersymmetric theories}",
    eprint = "hep-ph/9910221",
    archivePrefix = "arXiv",
    reportNumber = "SLAC-PUB-8269, DESY-99-146, CERN-TH-99-298, LNF-99-026-P",
    doi = "10.1103/PhysRevD.61.074024",
    journal = "Phys. Rev. D",
    volume = "61",
    pages = "074024",
    year = "2000"
}

@article{Beneke:2001at,
    author = "Beneke, M. and Feldmann, T. and Seidel, D.",
    title = "{Systematic approach to exclusive $B \to  V l^+ l^-$, $V \gamma$ decays}",
    eprint = "hep-ph/0106067",
    archivePrefix = "arXiv",
    reportNumber = "PITHA-01-05",
    doi = "10.1016/S0550-3213(01)00366-2",
    journal = "Nucl. Phys. B",
    volume = "612",
    pages = "25--58",
    year = "2001"
}

@article{Chen:2001ri,
    author = "Chen, Chuan-Hung and Geng, Chao-Qiang",
    title = "{Exclusive decays of $B\to K^*\ell^+\ell^-$ in the PQCD}",
    eprint = "hep-ph/0103133",
    archivePrefix = "arXiv",
    doi = "10.1103/PhysRevD.63.114025",
    journal = "Phys. Rev. D",
    volume = "63",
    pages = "114025",
    year = "2001"
}

@article{Ali:2006ew,
    author = "Ali, A. and Kramer, G. and Zhu, Guo-huai",
    title = "{$B \to  K^+\ell^+\ell^-$ decay in soft-collinear effective theory}",
    eprint = "hep-ph/0601034",
    archivePrefix = "arXiv",
    reportNumber = "DESY-06-002",
    doi = "10.1140/epjc/s2006-02596-4",
    journal = "Eur. Phys. J. C",
    volume = "47",
    pages = "625--641",
    year = "2006"
}

@article{Bobeth:2008ij,
    author = "Bobeth, Christoph and Hiller, Gudrun and Piranishvili, Giorgi",
    title = "{CP Asymmetries in $\bar{B} \to \bar{K}^* (\to \bar{K} \pi) \bar{\ell} \ell$ and Untagged $\bar{B}_s$, $B_s \to \phi (\to K^{+} K^-) \bar{\ell} \ell$ Decays at NLO}",
    eprint = "0805.2525",
    archivePrefix = "arXiv",
    primaryClass = "hep-ph",
    reportNumber = "DO-TH-08-03",
    doi = "10.1088/1126-6708/2008/07/106",
    journal = "JHEP",
    volume = "07",
    pages = "106",
    year = "2008"
}

@article{Altmannshofer:2008dz,
    author = "Altmannshofer, Wolfgang and Ball, Patricia and Bharucha, Aoife and Buras, Andrzej J. and Straub, David M. and Wick, Michael",
    title = "{Symmetries and Asymmetries of $B \to K^{*} \mu^{+} \mu^{-}$ Decays in the Standard Model and Beyond}",
    eprint = "0811.1214",
    archivePrefix = "arXiv",
    primaryClass = "hep-ph",
    reportNumber = "IPPP-08-58, DCPT-08-116, TUM-HEP-696-08",
    doi = "10.1088/1126-6708/2009/01/019",
    journal = "JHEP",
    volume = "01",
    pages = "019",
    year = "2009"
}

@article{LHCb:2014vgu,
    author = "Aaij, Roel and others",
    collaboration = "LHCb",
    title = "{Test of lepton universality using $B^{+}\rightarrow K^{+}\ell^{+}\ell^{-}$ decays}",
    eprint = "1406.6482",
    archivePrefix = "arXiv",
    primaryClass = "hep-ex",
    reportNumber = "CERN-PH-EP-2014-140, LHCB-PAPER-2014-024",
    doi = "10.1103/PhysRevLett.113.151601",
    journal = "Phys. Rev. Lett.",
    volume = "113",
    pages = "151601",
    year = "2014"
}

@article{Chen:2001zc,
    author = "Chen, Chuan-Hung and Geng, C. Q.",
    title = "{Baryonic rare decays of $\Lambda_b\to\Lambda\ell^+\ell^-$}",
    eprint = "hep-ph/0106193",
    archivePrefix = "arXiv",
    doi = "10.1103/PhysRevD.64.074001",
    journal = "Phys. Rev. D",
    volume = "64",
    pages = "074001",
    year = "2001"
}

@article{Nayek:2018rcq,
    author = "Nayek, P. and Maji, P. and Sahoo, S.",
    title = "{Study of semileptonic decays $B \to \pi l^+ l^-$ and $B \to \rho l^+ l^-$ in nonuniversal Z' model}",
    eprint = "1811.09991",
    archivePrefix = "arXiv",
    primaryClass = "hep-ph",
    doi = "10.1103/PhysRevD.99.013005",
    journal = "Phys. Rev. D",
    volume = "99",
    number = "1",
    pages = "013005",
    year = "2019"
}

@article{Lim:1988yu,
    author = "Lim, C. S. and Morozumi, T. and Sanda, A. I.",
    title = "{A Prediction for $b\to s\ell^+\ell^-$ Including the Long Distance Effects}",
    reportNumber = "KEK-TH-214, KEK-Preprint-88-79, DOE/ER/40325-50",
    doi = "10.1016/0370-2693(89)91593-1",
    journal = "Phys. Lett. B",
    volume = "218",
    pages = "343--347",
    year = "1989"
}

@article{Ali:1991is,
    author = "Ali, Ahmed and Mannel, T. and Morozumi, T.",
    title = "{Forward backward asymmetry of dilepton angular distribution in the decay $b\to s\ell^+\ell^-$}",
    reportNumber = "DESY-91-097, RU-91-8-B",
    doi = "10.1016/0370-2693(91)90306-B",
    journal = "Phys. Lett. B",
    volume = "273",
    pages = "505--512",
    year = "1991"
}

@article{ODonnell:1991cdx,
    author = "O'Donnell, Patrick J. and Tung, Humphrey K. K.",
    title = "{Resonance contributions to the decay $b\to s\ell^+\ell^-$}",
    reportNumber = "UTPT-90-21",
    doi = "10.1103/PhysRevD.43.R2067",
    journal = "Phys. Rev. D",
    volume = "43",
    pages = "2067--2069",
    year = "1991"
}

@article{Grinstein:1988me,
    author = "Grinstein, Benjamin and Savage, Martin J. and Wise, Mark B.",
    title = "{$B\to X(s)e^+e^-$ in the Six Quark Model}",
    reportNumber = "LBL-25014, CALT-68-1489",
    doi = "10.1016/0550-3213(89)90078-3",
    journal = "Nucl. Phys. B",
    volume = "319",
    pages = "271--290",
    year = "1989"
}

@article{Buras:1994dj,
    author = "Buras, Andrzej J. and Munz, Manfred",
    title = "{Effective Hamiltonian for $B\to X(s)e^+e^-$ beyond leading logarithms in the NDR and HV schemes}",
    eprint = "hep-ph/9501281",
    archivePrefix = "arXiv",
    reportNumber = "MPI-PHT-94-96, TUM-T31-82-94",
    doi = "10.1103/PhysRevD.52.186",
    journal = "Phys. Rev. D",
    volume = "52",
    pages = "186--195",
    year = "1995"
}

@article{Du:2015tda,
    author = "Du, Daping and El-Khadra, A. X. and Gottlieb, Steven and Kronfeld, A. S. and Laiho, J. and Lunghi, E. and Van de Water, R. S. and Zhou, Ran",
    title = "{Phenomenology of semileptonic B-meson decays with form factors from lattice QCD}",
    eprint = "1510.02349",
    archivePrefix = "arXiv",
    primaryClass = "hep-ph",
    reportNumber = "FERMILAB-PUB-15-425-T, NSF-KITP-15-134",
    doi = "10.1103/PhysRevD.93.034005",
    journal = "Phys. Rev. D",
    volume = "93",
    number = "3",
    pages = "034005",
    year = "2016"
}

@article{LHCb:2013ywr,
    author = "Aaij, R and others",
    collaboration = "LHCb",
    title = "{Observation of a resonance in $B^+ \to K^+ \mu^+\mu^-$ decays at low recoil}",
    eprint = "1307.7595",
    archivePrefix = "arXiv",
    primaryClass = "hep-ex",
    reportNumber = "LHCB-PAPER-2013-039, CERN-PH-EP-2013-137",
    doi = "10.1103/PhysRevLett.111.112003",
    journal = "Phys. Rev. Lett.",
    volume = "111",
    number = "11",
    pages = "112003",
    year = "2013"
}

@article{Lu:1997bu,
    author = "Lu, Cai-Dian and Zhang, Da-Xin",
    title = "{Reexamination of long distance effects in $b \to s \ell^+\ell^-$}",
    eprint = "hep-ph/9702358",
    archivePrefix = "arXiv",
    doi = "10.1016/S0370-2693(97)00186-X",
    journal = "Phys. Lett. B",
    volume = "397",
    pages = "279--282",
    year = "1997"
}

@article{Sterman:1986fn,
    author = "Sterman, George F.",
    title = "{SOFT GLUON CORRECTIONS TO SHORT DISTANCE HADRONIC CROSS-SECTIONS}",
    reportNumber = "ITP-SB-86-52",
    doi = "10.1016/0370-2693(86)90581-2",
    journal = "Phys. Lett. B",
    volume = "179",
    pages = "281--286",
    year = "1986"
}

@article{Sterman:1986aj,
    author = "Sterman, George F.",
    title = "{Summation of Large Corrections to Short Distance Hadronic Cross-Sections}",
    reportNumber = "Print-86-0873 (IAS,PRINCETON)",
    doi = "10.1016/0550-3213(87)90258-6",
    journal = "Nucl. Phys. B",
    volume = "281",
    pages = "310--364",
    year = "1987"
}

@article{Li:2001ay,
    author = "Li, Hsiang-nan",
    title = "{Threshold resummation for exclusive B meson decays}",
    eprint = "hep-ph/0102013",
    archivePrefix = "arXiv",
    reportNumber = "NCKU-HEP-01-02",
    doi = "10.1103/PhysRevD.66.094010",
    journal = "Phys. Rev. D",
    volume = "66",
    pages = "094010",
    year = "2002"
}

@article{Pais:1968zza,
    author = "Pais, A. and Treiman, S. B.",
    title = "{Pion Phase-Shift Information from $K_{\ell 4}$ Decays}",
    doi = "10.1103/PhysRev.168.1858",
    journal = "Phys. Rev.",
    volume = "168",
    pages = "1858--1865",
    year = "1968"
}

@article{Cheng:1993ah,
    author = "Cheng, Hai-Yang and Cheung, Chi-Yee and Dimm, William and Lin, Guey-Lin and Lin, Y. C. and Yan, Tung-Mow and Yu, Hoi-Lai",
    title = "{Heavy quark and chiral symmetry predictions for semileptonic decays $\bar{B}\to D(D^*)\pi\ell\bar{\nu}$}",
    eprint = "hep-ph/9305340",
    archivePrefix = "arXiv",
    reportNumber = "CLNS-93-1204, IP-ASTP-15-93",
    doi = "10.1103/PhysRevD.48.3204",
    journal = "Phys. Rev. D",
    volume = "48",
    pages = "3204--3220",
    year = "1993"
}

@article{Geng:2012qn,
    author = "Geng, C. Q. and Hsiao, Y. K.",
    title = "{Rare $B^-\to\Lambda\bar{p}\nu\bar{\nu}$ decay}",
    eprint = "1204.4771",
    archivePrefix = "arXiv",
    primaryClass = "hep-ph",
    doi = "10.1103/PhysRevD.85.094019",
    journal = "Phys. Rev. D",
    volume = "85",
    pages = "094019",
    year = "2012"
}

@article{Cheng:2017qpv,
    author = "Cheng, Hai-Yang and Kang, Xian-Wei",
    title = "{The semileptonic baryonic decay $D_s^+\to p\bar p e^+ \nu_e$}",
    eprint = "1712.00566",
    archivePrefix = "arXiv",
    primaryClass = "hep-ph",
    doi = "10.1016/j.physletb.2018.02.060",
    journal = "Phys. Lett. B",
    volume = "780",
    pages = "100--105",
    year = "2018"
}

@article{Hsiao:2017nga,
    author = "Hsiao, Y. K. and Geng, C. Q.",
    title = "{Four-body baryonic decays of $B\to p \bar{p} \pi^+\pi^-(\pi^+K^-)$ and $\Lambda \bar{p} \pi^+\pi^-(K^+K^-)$}",
    eprint = "1704.02722",
    archivePrefix = "arXiv",
    primaryClass = "hep-ph",
    doi = "10.1016/j.physletb.2017.04.067",
    journal = "Phys. Lett. B",
    volume = "770",
    pages = "348--351",
    year = "2017"
}

@article{LHCb:2019hip,
    author = "Aaij, Roel and others",
    collaboration = "LHCb",
    title = "{Search for lepton-universality violation in $B^+\to K^+\ell^+\ell^-$ decays}",
    eprint = "1903.09252",
    archivePrefix = "arXiv",
    primaryClass = "hep-ex",
    reportNumber = "LHCb-PAPER-2019-009, CERN-EP-2019-043, LHCb-PAPER-2019-009 CERN-EP-2019-043",
    doi = "10.1103/PhysRevLett.122.191801",
    journal = "Phys. Rev. Lett.",
    volume = "122",
    number = "19",
    pages = "191801",
    year = "2019"
}

@article{LHCb:2021trn,
    author = "Aaij, Roel and others",
    collaboration = "LHCb",
    title = "{Test of lepton universality in beauty-quark decays}",
    eprint = "2103.11769",
    archivePrefix = "arXiv",
    primaryClass = "hep-ex",
    reportNumber = "LHCb-PAPER-2021-004, CERN-EP-2021-042",
    doi = "10.1038/s41567-023-02095-3",
    journal = "Nature Phys.",
    volume = "18",
    number = "3",
    pages = "277--282",
    year = "2022",
    note = "[Addendum: Nature Phys. 19, (2023)]"
}

@article{LHCb:2015tgy,
  author         = {Aaij, R. and others},
  collaboration   = {LHCb},
  title          = {{Differential branching fraction and angular analysis of $\Lambda_b^0 \to \Lambda \mu^+\mu^-$ decays}},
  eprint         = {1503.07138},
  archivePrefix   = {arXiv},
  primaryClass    = {hep-ex},
  doi            = {10.1007/JHEP06(2015)115},
  journal        = {JHEP},
  volume         = {06},
  pages          = {115},
  year           = {2015},
  note           = {Erratum: JHEP 09 (2018) 145, doi:10.1007/JHEP09(2018)145}
}

@article{ParticleDataGroup:2026mpi,
    author = "Takahashi, F. and others",
    collaboration = "Particle Data Group",
    title = "{Review of Particle Physics}",
    doi = "10.1142/s0217751x26300115",
    journal = "Int. J. Mod. Phys. A",
    volume = "41",
    number = "22",
    pages = "2630011",
    year = "2026"
}

@article{Rui:2025ajk,
    author = "Rui, Zhou and Zou, Zhi-Tian and Li, Ya and Li, Ying",
    title = "{Semileptonic neutral current decays of \(\Xi_{b}\) with dileptons or~dineutrinos in the final state}",
    eprint = "2512.19429",
    archivePrefix = "arXiv",
    primaryClass = "hep-ph",
    doi = "10.1103/s5wc-vdzh",
    journal = "Phys. Rev. D",
    volume = "113",
    number = "7",
    pages = "073003",
    year = "2026"
}

@article{Zou:2026angular,
    author = {Zou, Zhi-Tian and Li, Ying and Rui, Zhou},
    title = {{Angular analysis of $\Omega_b\to\Omega(\to\Lambda K)\ell^+\ell^-$ decays}},
    eprint = {2612.12338},
    archivePrefix = {arXiv},
    primaryClass = {hep-ph},
    year = {2026}
}
\end{document}